\documentclass{lmcs}
\usepackage{amsmath,amssymb,mathtools,enumitem}

\usepackage{stmaryrd}

\newcommand{\den}[1]{[\![#1]\!]}

\newcommand{\ok}{\mathsf{ok}}
\newcommand{\err}{\mathsf{err}}
\newcommand{\bind}{\mathsf{bind}}
\newcommand{\restore}{\mathsf{restore}}
\newcommand{\project}{\mathsf{project}}

\newcommand{\dom}{\operatorname{dom}}

\title[Semantics and Hoare Logic for Gas-Aware Recursive Smart Contracts]{Semantics and Hoare Logic for Gas-Aware Recursive Smart Contracts}

\author[X. Li]{Xiang Li}[a,b]
\address{School of Law and Intellectual Property,
Guangdong Polytechnic Normal University,
Guangzhou, China}
\address{School of Law,
Tsinghua University,
Beijing, China}
\email{lixiang2110001@163.com}

\author[X. Sun]{Xin Sun}[c,d]
\address{School of Philosophy,
The John Paul II Catholic University of Lublin,
Lublin, Poland}
\address{School of Mathematics and Statistics,
Taishan University, Taian, China}
\email{xin.sun.logic@gmail.com}
\thanks{Corresponding author: Xin Sun.}

\author[P. Kulicki]{Piotr Kulicki}[e]
\address{Faculty of Administration and Social Sciences,
Warsaw University of Technology,
Warsaw, Poland}
\email{piotr.w.kulicki@gmail.com}

\author[M. Sopek]{Mirek Sopek}[f]
\address{Quantum B Inc.,
Lublin, Poland}
\email{sopek@quantumb.io}

\begin{document}

\begin{abstract}
We develop denotational and operational semantics and a Hoare logic for a variant of TinySol, a core calculus for Solidity smart contracts. Both semantics track gas consumption and distinguish between normal and exceptional outcomes. Recursive methods are interpreted via the least fixed point of a Scott-continuous functional. A bounded-call correspondence theorem relates finite denotational approximations to operational call depth. The Hoare logic features separate normal and exceptional postconditions, and we prove its soundness and relative completeness using semantic weakest preconditions.

\end{abstract}

\maketitle
\section{Introduction}

Smart contracts are programs deployed on blockchain
platforms that specify and automate interactions between
participants.
Unlike conventional programs, smart contracts may directly
manage digital assets.
Errors in their implementation may therefore have
significant financial consequences.
Moreover, once a smart contract has been deployed,
its code is generally immutable and cannot be directly
modified, making it particularly difficult to correct
errors discovered after deployment.
These characteristics underscore the importance of rigorous semantic foundations
and formal verification before deployment.

The formal verification of smart contracts has received
considerable attention in recent years, leading to the
development of a variety of verification approaches.
Formal semantic frameworks have been developed to provide
rigorous foundations for reasoning about the execution
of smart contracts
\cite{hirai2017,grishchenko2018,hildenbrandt2018}.
Symbolic execution and static analysis have been employed
to detect security vulnerabilities
\cite{luu2016,tsankov2018,schneidewind2020},
while automated verification techniques have been
developed to establish safety and temporal properties
\cite{permenev2020,stephens2021}.
Deductive verification approaches, including Hoare-style
reasoning and weakest-precondition techniques, have also
been investigated for establishing the functional
correctness of smart contracts
\cite{nehai2019,hajdu2020,marmsoler2025}.

An important feature distinguishing smart-contract
execution from conventional program execution is the
explicit accounting of computational resources.
On blockchain platforms such as Ethereum, computation
is associated with a resource known as \emph{gas}.
A computation is executed with a finite gas budget,
and its execution may be interrupted when the available
gas is exhausted.
Consequently, the behaviour of a smart contract depends
not only on its initial state, but also
on the amount of gas available at the beginning of
execution.

A statement that terminates normally with sufficient gas may terminate exceptionally with a smaller budget. Loops and recursive method calls connect resource consumption to the structure and termination of computations. A semantic and verification framework should therefore account for state transformations, gas consumption, method invocation, and both normal and exceptional outcomes.

\paragraph{TinySol and gas-aware verification.}
 
TinySol was originally introduced by Bartoletti,
Galletta, and Murgia~\cite{bartoletti-tinysol}
as a minimal core calculus for Solidity smart
contracts.
Aceto et al.~\cite{aceto-flow2024,aceto-flow}
subsequently reformulated its syntax to emphasize
its object-oriented nature and developed a new
big-step operational semantics. 
TinySol was further extended with exceptions
and a gas mechanism in~\cite{aceto-gas},
where a small-step operational semantics and
a type system for preventing out-of-gas
exceptions were developed.
These developments have established TinySol
as a useful foundational language for the
semantic study and static analysis of smart
contracts.

 The main objective of this paper is to further develop the semantic and deductive foundations of TinySol. While previous work on TinySol has primarily focused on operational semantics, we investigate its   denotational semantics and Hoare logic.

\paragraph{Contributions.}

 The main contributions of this paper are threefold.

\begin{enumerate}[label=(\arabic*)]

    \item \textbf{Denotational semantics for TinySol.}
   We develop a  gas-aware  denotational semantics for a variant of TinySol supporting ordinary calls, delegate calls, and mutually recursive methods.  

    \item \textbf{Operational and denotational correspondence.}
   We develop a   big-step operational semantics and establish an exact correspondence between finite denotational approximations and operational call depth.  

    \item \textbf{Hoare logic for TinySol.}
   We develop a gas-aware Hoare logic with separate normal and exceptional postconditions and a call rule based on sound method summaries. We establish soundness and relative completeness, treating recursive method behaviour at the semantic level.

\end{enumerate}

Taken together, these results provide a unified
framework connecting the operational behaviour,
denotational interpretation, and deductive
verification of gas-aware recursive smart
contracts. To the best of our knowledge, this is the first work to develop a   denotational semantics and a sound and relatively complete Hoare logic for TinySol.

\paragraph{Related work.}

Several Hoare-style approaches to the formal verification of smart contracts have been developed. Han et al.~\cite{han-atomicity} introduce a core Solidity-like language supporting reentrant calls, ether transfers, and exception handling, and develop a sound Hoare-style program logic for verifying safety properties, particularly atomicity requirements concerning state updates and function calls. While their work focuses on the specification and verification of atomicity properties and does not establish relative completeness, our work investigates the semantic and deductive foundations of TinySol, with explicit attention to gas consumption and recursive method calls.

Ribeiro et al.~\cite{ribeiro2020} develop SOLI, a formalization of a fragment of Solidity in Isabelle/HOL, together with a big-step operational semantics and a Hoare logic. They establish soundness and relative completeness of their proof system using weakest preconditions. Their language supports different forms of contract calls, exceptions, and state reversion, but does not explicitly model gas consumption. In contrast, gas plays a central role in both our semantics and our Hoare logic.

More closely related to our work is SSCalc, developed by Marmsoler and Thornton~\cite{marmsoler2025}, a deductive verification framework based on a gas-aware denotational semantics of Solidity formalized in Isabelle/HOL. Their approach exploits gas-bounded termination to define program denotations by recursive functions without resorting to domain theory. They develop a mechanically verified sound calculus and establish a methodology for verifying contract invariants. Although gas also permits a direct well-founded semantic construction, our finite semantic approximations distinguish incomplete semantic information from observable failures and admit an exact characterization by operational call depth.

Among the aforementioned approaches, Ribeiro et al. establish relative completeness but do not explicitly account for gas consumption, whereas Marmsoler and Thornton develop a gas-aware verification calculus and establish its soundness but not its relative completeness. Our work combines explicit gas accounting with a relatively complete Hoare logic for TinySol. The completeness result relies on the expressibility of exact method outcomes; recursive method specifications are not derived from method bodies by a recursion rule.

\paragraph{Organization of the paper.}

The remainder of the paper is organized as follows.
Section~2 introduces the syntax and underlying
semantic model of TinySol.
Section~3 develops the  denotational
semantics.
Section~4 presents the operational semantics
and establishes bounded-call correspondence
and operational adequacy.
Section~5 introduces the gas-aware Hoare logic
and establishes its soundness and relative
completeness, and illustrates the logic with a recursive payment example.
Section~6 concludes the paper and discusses
directions for future work. The appendices
recall the basic notions from domain theory
and many-sorted first-order logic needed
for the paper.

\section{Syntax and semantic model of TinySol}\label{sec:syntax}

This section builds on the syntax and semantic environments of Aceto et al.\ \cite{aceto-flow}. Inspired by the gas and exception extension~\cite{aceto-gas}, we specify our checked entry operations, source-level gas model and outcome domains in a self-contained form. 

\subsection{Syntax}\label{subsec:syntax}

Let $\mathsf{VNames}$, $\mathsf{FNames}$,
$\mathsf{MNames}$, and $\mathsf{ANames}$
denote the sets of variable names, field names,
method names, and addresses, respectively. We assume that $\mathsf{ANames}\ne\varnothing$, as required by the nonempty address sort of the assertion language.
We use $x,y$ to range over variable names,
$p$ over field names, $f$ over method names,
and $X,Y,A$ over addresses.
Let $\mathbb B=\{\mathsf{tt},\mathsf{ff}\}$
be the set of Boolean values.
The set of values is defined as
$
\mathsf{Val}
=
\mathbb Z\uplus\mathbb B\uplus\mathsf{ANames},
$
where $\uplus$ denotes disjoint union.
We use $v$ to range over $\mathsf{Val}$ and $z$ to range over $\mathbb Z$. The distinguished `magic' variables are
$\mathsf{MVar}=\{\mathsf{this},\mathsf{sender},\mathsf{value}\}$.
We require $\mathsf{VNames}\cap\mathsf{MVar}=\varnothing$; the special field $\mathsf{balance}$ is distinct from ordinary field names. For the arithmetization in Section~5.4 only, we assume that the name sets and primitive operator symbols admit effective injective natural-number codes with decidable images, and that operator arities and partial evaluations are computable, including detection of undefinedness.
The notation $\widetilde a$ denotes a finite, possibly empty sequence and $\epsilon$ denotes the empty sequence.

\begin{defi}[TinySol syntax]\label{def:syntax}

The following abstract syntax of TinySol is based on \cite{aceto-flow}:
\begin{align*}
DF &::= \epsilon \mid \mathsf{field}\ p:=v;\,DF,\\
DM &::= \epsilon \mid f(\widetilde x)\{S\}\,DM,\\
DC &::= \epsilon \mid
  \mathsf{contract}\ X\{\mathsf{field}\ \mathsf{balance}:=z;\,DF\;
    \mathsf{send}()\{\mathsf{skip}\}\,DM\}\,DC,\\
\mathit{mv} &::= \mathsf{this}\mid\mathsf{sender}\mid\mathsf{value},\\
e &::= v\mid x\mid \mathit{mv}\mid e.\mathsf{balance}\mid e.p
       \mid\mathsf{op}(\widetilde e),\\
 L &::= x\mid\mathsf{this}.p,\\
S &::= \mathsf{skip}\mid\mathsf{throw}
       \mid L:=e \mid \mathsf{var}\ x:=e\ \mathsf{in}\ S
       \mid S;S\\
  &\quad\mid \mathsf{if}\ e\ \mathsf{then}\ S\ \mathsf{else}\ S
       \mid \mathsf{while}\ e\ \mathsf{do}\ S \  \mid e.f(\widetilde e)\$e
       \mid\mathsf{dcall}\ e.f(\widetilde e).
\end{align*}
\end{defi}

\noindent
Write $\mathsf{Exp}$ and $\mathsf{Stm}$ for the sets generated by $e$ and $S$, respectively.

\textbf{Declarations}. The nonterminals \(DF\), \(DM\), and \(DC\) represent sequences of field declarations, method declarations, and contract declarations, respectively.   A field declaration \(\mathsf{field}\ p:=v\) initializes a  field \(p\) with the value \(v \in \mathsf{Val} \), whereas a method declaration \(f(\widetilde{x})\{S\}\) associates a method name $f$ and a sequence of formal parameters $\widetilde{x}$ with a body $S$. A contract declaration specifies an address \(X\), an initial balance \(z \in  \mathbb Z \), its   fields, a distinguished \(\mathsf{send}()\) method, and its other methods.

\textbf{Expressions}.   The magic variables   \(\mathsf{this}\), \(\mathsf{sender}\), and \(\mathsf{value}\) record the current execution context: the executing contract address, the sender address, and the currency value associated with the current invocation. Expressions may consist of values, variables, fields, or applications of primitive operators. In particular, \(e.p\) and \(e.\mathsf{balance}\) read a field and the balance of the contract whose address is obtained by evaluating \(e\).     
The expression $\mathsf{op}(\widetilde e)$ denotes
the application of a primitive operator
$\mathsf{op}$ to a finite sequence of expressions
$\widetilde e=(e_1,\ldots,e_k)$, where $k$ is
the arity of $\mathsf{op}$. Examples include
arithmetic operations, Boolean operations,
and comparisons.

\textbf{Statements.} The nonterminal \(L\) specifies assignable locations, namely ordinary variables \(x\) and ordinary fields \(\mathsf{this}.p\). Thus \(L:=e\) updates either an ordinary variable or an ordinary field. Direct assignment to the distinguished balance field is excluded by the grammar. The statement \(\mathsf{skip}\) terminates without modifying the state, whereas \(\mathsf{throw}\) represents abnormal termination. A local declaration \(\mathsf{var}\ x:=e\ \mathsf{in}\ S\) introduces a binding for \(x\) during the execution of \(S\), which is removed when its scope ends.
 Sequential composition \(S_1;S_2\) executes \(S_1\) followed by \(S_2\), provided the first statement terminates normally. A conditional selects a branch according to the Boolean value of its guard. A while statement repeatedly executes its body while the guard evaluates to true.   
 
 TinySol distinguishes ordinary calls from delegate calls.  
An ordinary call $e_1.f(\widetilde e)\$e_2$
invokes method $f$ of the contract whose address is given by
$e_1$, passing the values of $\widetilde e$ as arguments and
transferring the amount specified by $e_2$ from the calling
contract to the callee before executing the method body.
For example, $B.f(3,5)\$10$ invokes method $f$ of contract
$B$ with arguments $3$ and $5$, transferring $10$ units
of currency to $B$.
In particular, $B.\mathtt{send}()\$10$ represents a pure
currency transfer of $10$ units to contract $B$, since
the body of the distinguished method $\mathtt{send}$
is $\mathtt{skip}$.
A delegate call $\mathsf{dcall}\ e.f(\widetilde e)$
allows the calling contract to execute code defined in another
contract.
The method $f$ is selected from the contract whose address
is given by $e$, but its body is executed in the context
of the calling contract, preserving the values of
$\mathsf{this}$, $\mathsf{sender}$, and $\mathsf{value}$.
Unlike an ordinary call, a delegate call does not perform
a currency transfer.
For example, if contract $A$ executes
$\mathsf{dcall}\ B.f(3)$ and the body of $f$ is
$\mathsf{this}.p:=x$, where $x$ is its formal parameter,
then the field $p$ of contract $A$, rather than that of
contract $B$, is updated to $3$, provided $A$ declares $p$; otherwise the assignment fails.

\subsection{Semantic environments}\label{subsec:binding}
\begin{defi}[Semantic environments \cite{aceto-flow}]\label{def:environments}
The semantic model uses finite partial maps of the following types:
\begin{align*}
\mathsf{Env}_V
  &:\mathsf{VNames}\cup\mathsf{MVar}\rightharpoonup\mathsf{Val},\\
\mathsf{Env}_F
  &:\mathsf{FNames}\cup\{\mathsf{balance}\}
       \rightharpoonup\mathsf{Val},\\
\mathsf{Env}_S
  &:\mathsf{ANames}\rightharpoonup\mathsf{Env}_F,\\
\mathsf{Env}_M
  &:\mathsf{MNames}\rightharpoonup
       (\mathsf{VNames}^{*}\times \mathsf{Stm}),\\
\mathsf{Env}_T
  &:\mathsf{ANames}\rightharpoonup\mathsf{Env}_M.
\end{align*}

 \noindent
A variable environment $\rho\in\mathsf{Env}_V$ records ordinary
and magic variable bindings. $F\in \mathsf{Env}_F$ is a field environment. $\sigma \in \mathsf{Env}_S$ is a global state.  $M\in \mathsf{Env}_M$ is a method environment.
 $T\in\mathsf{Env}_T$ is a method table.    
\end{defi}
The update $\rho[x\mapsto v]$ overwrites or inserts
one binding; nested updates are evaluated from left to right. The same update notation and conventions apply to all other types of environments. 
We illustrate the five environment types using three addresses
$A,B,C$, ordinary fields $p,q$, and method names $f,g$.
All maps below are finite; omitted keys are undefined.

\begin{exa}[Variable environment]
 
A possible variable environment is
\[
\rho=\{\mathsf{this}\mapsto B,\;
        \mathsf{sender}\mapsto A,\;
        \mathsf{value}\mapsto 3,\;
        x\mapsto 2\}.
\]
Thus $\rho(x)=2$ and $\rho(\mathsf{this})=B$, whereas
$y\notin\dom(\rho)$.  The update $\rho[x\mapsto 5]$
changes   the binding of $x$.   \hfill $\square$

\end{exa}

\begin{exa}[Field environment and global state]
 
Let
\[
F_A=\{\mathsf{balance}\mapsto10\},\qquad
F_B=\{\mathsf{balance}\mapsto5,\ p\mapsto0\},\qquad
F_C=\{\mathsf{balance}\mapsto0,\ q\mapsto7\}.
\]
These are field environments in $\mathsf{Env}_F$.  The global
state $\sigma=\{A\mapsto F_A,B\mapsto F_B,C\mapsto F_C\}$
belongs to $\mathsf{Env}_S$.  Hence
$\sigma(B)(p)=0$ and $\sigma(A)(\mathsf{balance})=10$.
Updating $B.p$ to $4$ yields
$\sigma[B\mapsto F_B[p\mapsto4]]$ and leaves the other
contracts' fields unchanged.  \hfill $\square$

\end{exa}

\begin{exa}[Method table]
Consider two contracts deployed at distinct addresses
$B$ and $C$, respectively:
\[
\begin{array}{l@{\qquad}l}
\begin{array}{l}
\mathsf{contract}\ B\ \{\\
\quad \mathsf{field}\ \mathsf{balance}:=0;\\
\quad \mathsf{field}\ p:=0;\\
\quad \mathsf{send}()\{\mathsf{skip}\}\\
\quad f(x)\{\mathsf{skip}\}\\
\}
\end{array}
&
\begin{array}{l}
\mathsf{contract}\ C\ \{\\
\quad \mathsf{field}\ \mathsf{balance}:=0;\\
\quad \mathsf{field}\ q:=0;\\
\quad \mathsf{send}()\{\mathsf{skip}\}\\
\quad g()\{\mathsf{this}.q:=7\}\\
\}
\end{array}
\end{array}
\]
Both contracts have initial balance $0$.
Contract $B$ declares a field $p$, initially set to $0$,
and a method $f$ with one formal parameter $x$.
Contract $C$ declares a field $q$, initially set to $0$,
and a method $g$ with no parameters. 
Their method environments are
\[
\begin{aligned}
M_B&=\{f\mapsto([x],\mathsf{skip}),\ \mathsf{send}\mapsto([],\mathsf{skip})\},\\
M_C&=\{g\mapsto([],\mathsf{this}.q:=7),\ \mathsf{send}\mapsto([],\mathsf{skip})\}.
\end{aligned}
\]
The corresponding method table is
$T=\{B\mapsto M_B,C\mapsto M_C\}$.
Consequently $T(B)(f)=([x],\mathsf{skip})$,   while
$T(C)(g)$ identifies the method body
$\mathsf{this}.q:=7$ declared at address $C$. \hfill $\square$

\end{exa}

\subsubsection*{Expression evaluation}
\label{subsec:expressions}

We now give a precise definition of expression evaluation and
assignment updates.  
Expression evaluation returns a distinguished runtime-error tag when an underlying operation is undefined. 
Each $k$-ary primitive operator $\mathsf{op}$ is equipped
with a   partial function
$
\mathsf{op}^{\sharp}:
\mathsf{Val}^{k}\rightharpoonup\mathsf{Val}.
$
The domain of $\mathsf{op}^{\sharp}$ specifies exactly
those argument tuples for which the operation is defined.
Thus type restrictions, division by zero, and other
operator-specific failure conditions are represented by
undefinedness of $\mathsf{op}^{\sharp}$.
Let
$
c=(\sigma,\rho) 
$
 be a configuration and $C= \mathsf{Env}_S \times \mathsf{Env}_V$ be the set of all configurations. We write
$
\rho(x)\downarrow
$
when     $\rho(x)$ is defined, and
$
\sigma(X)(p)\downarrow
$
when both $\sigma(X)$ and $\sigma(X)(p)$ are defined.
Let $\mathsf{rte}\notin\mathsf{Val}$ be a distinguished
runtime-error tag.

\begin{defi}[Expression evaluation]\label{def:eval}
 We define a function
$
\mathsf{eval}:
\mathsf{Exp}\times C
\longrightarrow
\mathsf{Val}\uplus\{\mathsf{rte}\}
$
by structural induction on expressions.

\emph{Constants.}
For every $v\in\mathsf{Val}$,
$
\mathsf{eval}(v,c)=v.
$

\emph{Variables.}
For every $z\in\mathsf{VNames}\cup\mathsf{MVar}$,
$
\mathsf{eval}(z,c)=
\begin{cases}
\rho(z),
& \text{if }\rho(z)\downarrow,\\
\mathsf{rte},
& \text{otherwise}.
\end{cases}
$

\emph{Fields.}
For every ordinary field $p$, and also for
$p=\mathsf{balance}$, define
\[
\mathsf{eval}(e.p,c)=
\begin{cases}
\sigma(X)(p),
&
\begin{gathered}
\mathsf{eval}(e,c)=X\in\mathsf{ANames},\\
\sigma(X)(p)\downarrow,
\end{gathered}
\\[2mm]
\mathsf{rte},
&\text{otherwise}.
\end{cases}
\]
Here the notation $e.p$ includes the distinguished
expression $e.\mathsf{balance}$ when
$p=\mathsf{balance}$.

\emph{Primitive operations.}
For a $k$-ary operator application, let
$
r_i=\mathsf{eval}(e_i,c)$ for all $
 1\leq i\leq k.
$
Then
\[
\mathsf{eval}
\bigl(\mathsf{op}(e_1,\ldots,e_k),c\bigr)
=
\begin{cases}
\mathsf{op}^{\sharp}(v_1,\ldots,v_k),
&
\begin{gathered}
r_i=v_i\in\mathsf{Val}
\quad(1\leq i\leq k),\\
(v_1,\ldots,v_k)
\in\operatorname{dom}(\mathsf{op}^{\sharp}),
\end{gathered}
\\[2mm]
\mathsf{rte},
&\text{otherwise}.
\end{cases}
\]

\end{defi}
In particular, a runtime error in any argument
propagates to the enclosing operator application.
If every argument evaluates successfully but the
operator is undefined on the resulting tuple,
the result is again $\mathsf{rte}$.

\subsection{Deployment data and well-formed configurations}

Fix a finite contract declaration $DC$. We assume that distinct contract
declarations have distinct addresses, that method names
are pairwise distinct within each contract, and that
ordinary field names are pairwise distinct within each
contract.  Moreover, the formal
parameters of every declared method are pairwise distinct
ordinary variable names.
Let
$
A^{DC}=\{X\in\mathsf{ANames}\mid
       X\text{ is declared in }DC\}
$
be the finite set of deployed addresses. For each
$X\in A^{DC}$, let $P_X\subseteq\mathsf{FNames}$
be the finite set of ordinary fields declared at $X$,
and let $M_X\subseteq\mathsf{MNames}$ be the finite
set of method names declared at $X$, including
the distinguished method $\mathsf{send}$.
The declaration $DC$ determines a pair
$
(T^{DC},\sigma^{DC})\in\mathsf{Env}_T\times\mathsf{Env}_S
$
as follows.

Let $
\operatorname{dom}(T^{DC})=A^{DC}$.
For each $X\in A^{DC}$, let $
\operatorname{dom}(T^{DC}(X))=M_X.
$ If the method $f$ declared at $X$ has
formal parameters $\widetilde{x}$ and body $B$,
then
$
T^{DC}(X)(f)=(\widetilde{x},B).
$ 
The method $\mathsf{send}$ is included with its
declared body $\mathsf{skip}$ and empty parameter
sequence.  
If the declaration
at $X$ contains
$
\mathsf{field}\ \mathsf{balance}:=z_X
$
and ordinary field declarations
$
\mathsf{field}\ p:=v_{X,p}$ for
 $ p\in P_X,
$
then
\[
\begin{aligned}
\operatorname{dom}(\sigma^{DC})&=A^{DC},\\
\operatorname{dom}(\sigma^{DC}(X))
  &=P_X\cup\{\mathsf{balance}\},\\
\sigma^{DC}(X)(\mathsf{balance})&=z_X\in\mathbb Z,\\
\sigma^{DC}(X)(p)&=v_{X,p}\in\mathsf{Val}
   \qquad(p\in P_X).
\end{aligned}
\]

\noindent
Let $\mathsf{MI}^{DC}
=\{(X,f)\mid X\in A^{DC},\ f\in M_X\}$  be the set of method identifiers. 
A method identifier  
$
m=(X,f)\in\mathsf{MI}^{DC} 
$ 
  identifies the method body stored in $T^{DC}(X)(f)$.

\begin{defi}[Admissible states and configurations]\label{def:config}
For a fixed contract declaration $DC$,
we restrict global states to the following
set:
\[
\begin{aligned}
\Sigma^{DC}=\{\sigma\in\mathsf{Env}_S\mid{}&
\operatorname{dom}(\sigma)=A^{DC},\\
&\forall X\in A^{DC},\ 
\operatorname{dom}(\sigma(X))
 =P_X\cup\{\mathsf{balance}\},\\
&\forall X\in A^{DC},\
\sigma(X)(\mathsf{balance})\in\mathbb Z,\\
&\forall X\in A^{DC},\ \forall p\in P_X,\
\sigma(X)(p)\in\mathsf{Val}\}.
\end{aligned}
\]
The admissible configuration space is
$
C^{DC}=\Sigma^{DC} \times\mathsf{Env}_V.
$
\end{defi}

Every state in $\Sigma^{DC}$ has exactly the same deployed
addresses and field domains as the initial state
$\sigma^{DC}$. The values of ordinary fields may change
arbitrarily within $\mathsf{Val}$, while balances
remain integer-valued.  
Expression evaluation restricts to this admissible configuration space. Invalid expression evaluations and updates are handled by $\mathsf{eval}$ and $\mathsf{upd}_a$, respectively; malformed invocation contexts are detected by the checked entry operations below.

\subsubsection{Checked entry operation}

  Before executing a method body, we need to determine whether the invocation is valid and, if so, construct the configuration in which the method body is to be executed. We capture these tasks by a checked entry operation, which either returns an error label or identifies the invoked method together with its initial configuration. Since ordinary calls and delegate calls differ in their treatment of currency transfers and execution contexts, we define their checked entry operations separately.

\leavevmode\par\noindent\textbf{Ordinary call.} 
Consider an ordinary call
$
K=e_1.f(e_1',\ldots,e_k')\$e_2
$.
We define the checked entry operation
$
\mathsf{check}_K:
C^{DC}\longrightarrow
\{\mathsf{rte},\mathsf{neg}\}
\uplus(\mathsf{MI}^{DC}\times C^{DC})
$
by the following  procedure.

\smallskip
\noindent
\textbf{Step 1: Evaluation of the invocation expressions.}
Fix a configuration
$
c=(\sigma,\rho) \in  C^{DC}.
$
Evaluate the receiver, actual arguments, and
transfer amount in 
$c$:
\[
\begin{aligned}
r_0&=\mathsf{eval}(e_1,c),\\
r_i&=\mathsf{eval}(e_i',c)
       \qquad(1\leq i\leq k),\\
r_{k+1}&=\mathsf{eval}(e_2,c).
\end{aligned}
\]
If any of these evaluations returns $\mathsf{rte}$,
then
$
\mathsf{check}_K(c)=\mathsf{rte}.
$
Otherwise, write
$
r_0=Y,\ 
(r_1,\ldots,r_k)=\vec v,\ 
r_{k+1}=z.
$

\smallskip
\noindent
\textbf{Step 2: Receiver and method lookup.}
Require that the receiver value $Y$ is a deployed
contract address:
$
Y\in A^{DC}.
$
Next require that the method $f$ is declared at $Y$:
$
f\in\operatorname{dom}(T^{DC}(Y)).
$
If either requirement fails, return $\mathsf{rte}$.
Otherwise, the   method table $T^{DC}$ determines a
unique pair
$
T^{DC}(Y)(f)=(\vec x,B),
$
where
$
\vec x=(x_1,\ldots,x_h)
$
is the sequence of formal parameters and $B$ is
the method body.
Require that  
$
k=h.
$
If this condition fails, return $\mathsf{rte}$.
Since formal parameters are pairwise distinct
ordinary variable names, the bindings
$
x_1\mapsto v_1,\ldots,x_k\mapsto v_k
$
determine a unique finite variable environment.

\smallskip
\noindent
\textbf{Step 3: Validation of the caller context.}
The address of the calling contract is obtained
from the distinguished variable $\mathsf{this}$.
Require
$
\mathsf{this}\in\operatorname{dom}(\rho),
\ 
X:=\rho(\mathsf{this})\in A^{DC}.
$
Furthermore, require that the remaining
magic variables are defined and have
the expected types:
$
\mathsf{sender}\in\operatorname{dom}(\rho),\ 
\rho(\mathsf{sender})\in\mathsf{ANames}, \ 
\mathsf{value}\in\operatorname{dom}(\rho),\ 
\rho(\mathsf{value})\in\mathbb Z.
$
If any of these requirements fails, return
$\mathsf{rte}$.

\smallskip
\noindent
\textbf{Step 4: Validation of the transfer amount
and balances.}
First require that the transfer amount is
integer-valued:
$
z\in\mathbb Z.
$
Also require that the caller and receiver balances
are defined and integer-valued:
$
b_X :=\sigma(X)(\mathsf{balance})\in\mathbb Z, \  
b_Y :=\sigma(Y)(\mathsf{balance})\in\mathbb Z.
$
Failure of any of these type or definedness checks
produces $\mathsf{rte}$.
After all preceding checks have succeeded, require
$
z\geq 0
\ \text{and}\ 
b_X\geq z.
$
If either condition fails, define
$
\mathsf{check}_K(c)=\mathsf{neg}.
$
Thus $\mathsf{neg}$ represents either a negative
transfer amount or insufficient funds.  

\smallskip
\noindent
\textbf{Step 5: Construction of the transferred state.}
If $X\neq Y$, define the transferred global state
$\sigma_{\mathrm{tr}}$ by
\[
\sigma_{\mathrm{tr}}(Z)(p)=
\begin{cases}
b_X-z,
  &Z=X,\ p=\mathsf{balance},\\
b_Y+z,
  &Z=Y,\ p=\mathsf{balance},\\
\sigma(Z)(p),
  &\text{otherwise}.
\end{cases}
\]
If $X=Y$, define
$
\sigma_{\mathrm{tr}}=\sigma.
$
In this case, the call transfers currency from a
contract to itself and therefore has no effect
on the global state. The nonnegative-amount and
sufficient-balance checks are nevertheless performed.
In either case,
$
\sigma_{\mathrm{tr}}\in \Sigma^{DC}.
$
Indeed, the transferred state has exactly the same
address and field domains as $\sigma$, and every
modified balance remains integer-valued.

\smallskip
\noindent
\textbf{Step 6: Construction of the callee environment.} Let
$
m=(Y,f)\in\mathsf{MI}^{DC} .
$
Define the variable environment of the invoked method by
$
\rho_m=
\{
\mathsf{this}\mapsto Y,\,
\mathsf{sender}\mapsto X,\,
\mathsf{value}\mapsto z,\,
x_1\mapsto v_1,\ldots,x_k\mapsto v_k
\}.
$
The environment $\rho_m$ contains precisely the
three distinguished variables and the formal
parameters of the invoked method.  
Let
$
c_m=(\sigma_{\mathrm{tr}},\rho_m).
$
The successful result of the checked entry
operation is
$
\mathsf{check}_K(c)=(m,c_m).
$

The preceding steps are performed in the specified
order. An error detected at an earlier step
takes precedence over any error that might be
detected at a later step.
  Hence, for every $c\in C^{DC}$,
exactly one of the following holds:
\[
\begin{aligned}
&\mathsf{check}_K(c)=\mathsf{rte},\\
&\mathsf{check}_K(c)=\mathsf{neg},\\
&\mathsf{check}_K(c)=(m,c_m)
   \quad\text{for a unique }(m,c_m).
\end{aligned}
\]
Therefore $\mathsf{check}_K$ is a well-defined
total deterministic function on $C^{DC}$.

\par\medskip\noindent\textbf{Delegate call.} 
Consider a delegate invocation
$K=\mathsf{dcall}\ e.f(\vec e)$
at a configuration $c=(\sigma,\rho)\in C^{DC}$,
where $\vec e=(e_1,\ldots,e_k)$.
First, evaluate the target expression and actual
arguments in the caller configuration:
$
\mathsf{eval}(e,c)=Y,\ 
\mathsf{eval}(e_i,c)=v_i
\quad(1\leq i\leq k).
$
If any evaluation fails, or if $Y$ is not a
deployed contract address, the entry check returns
$\mathsf{rte}$. Otherwise, look up the method
declaration
$
T^{DC}(Y)(f)=(\vec x,B),
\ 
\vec x=(x_1,\ldots,x_h).
$
An undefined method or an arity mismatch
$k\neq h$ also produces $\mathsf{rte}$.

Next, require that the three magic
variables are defined and have the expected types:
$
\begin{aligned}
\ \rho(\mathsf{this})\in A^{DC}, \ \rho(\mathsf{sender})\in\mathsf{ANames},\ 
 \rho(\mathsf{value})\in\mathbb Z.
\end{aligned}
$
Here each displayed lookup is required to be
defined. Failure of any of these conditions
produces $\mathsf{rte}$.
If all checks succeed, define $
m=(Y,f),$
\[
\rho_m=
\left\{
\begin{array}{l}
\mathsf{this}\mapsto\rho(\mathsf{this}),\\
\mathsf{sender}\mapsto\rho(\mathsf{sender}),\\
\mathsf{value}\mapsto\rho(\mathsf{value}),\\
x_1\mapsto v_1,\ldots,x_k\mapsto v_k
\end{array}
\right\},
\]
  
\noindent
and 
$
  c_m=(\sigma,\rho_m).
$
The successful entry check returns
$
\mathsf{check}_K(c)=(m,c_m).
$

Together with ordinary call entry, this defines
a deterministic total function
\[
\mathsf{check}_K:
C^{DC}\longrightarrow
\{\mathsf{rte},\mathsf{neg}\}
\uplus(\mathsf{MI}^{DC}\times C^{DC}).
\]

\subsection{Gas model}
\label{sec:gas-outcomes}

We now introduce the gas model and the semantic
domains used to describe the possible outcomes
of statement and method execution. The central
distinction is between an observable execution
failure and the
absence of information represented by the bottom
element of a recursive semantic approximation.

Let
$
G=\mathbb N 
$
be the set of gas budgets. A gas budget
$g\in G$ represents the amount of gas
remaining before the next statement is executed.
The execution of a statement is therefore
parameterized by a pair
$
(c,g)\in C^{DC}\times G
$.
Gas is a consumable execution resource.
Successful execution steps may decrease the
remaining budget, but no statement is allowed
to create additional gas. In particular, every
normal execution result with initial budget
$g$ and final budget $h$ must satisfy
$
0\leq h\leq g.
$
We adopt a source-level gas accounting scheme
rather than the instruction-level gas schedule
of the Ethereum Virtual Machine. The purpose
of this scheme is to make resource consumption
explicit and to provide a decreasing measure
for reasoning about loops and recursive calls. Exceptions propagate without catching or rollback; exceptional configurations are diagnostic snapshots, not committed blockchain states.

\subsubsection*{Normal and exceptional outcomes}

Let
$
L=\{\mathsf{rte},\mathsf{neg},
     \mathsf{oog},\mathsf{pge}\}
$
be the set of observable exception labels.
The labels $\mathsf{rte}$ and $\mathsf{neg}$ denote runtime errors and invalid transfers (negative amounts or insufficient funds); the other two labels are as follows:
\begin{description}

\item[$\mathsf{oog}$]
An out-of-gas error, indicating that execution
tries to proceed with no remaining gas.

\item[$\mathsf{pge}$]
An explicit program-generated exception,
produced by the statement $\mathsf{throw}$.
\end{description}
\noindent

\begin{defi}[Statement outcomes]\label{def:statement-outcomes}

The set of   statement outcomes is
the disjoint union
\[
\begin{aligned}
R^{DC}={}&
\{\mathsf{ok}(c,g)\mid c\in C^{DC},\ g\in G\} 
 \uplus
\{\mathsf{err}(\lambda,c,g)\mid
       \lambda\in L,\ c\in C^{DC},\ g\in G\}.
\end{aligned}
\]

\end{defi}

A normal outcome
$
\mathsf{ok}(c ,g)
$
means that the statement terminates successfully,
leaving configuration $c$ and remaining gas $g$.
An exceptional outcome
$
\mathsf{err}(\lambda,c ,g)
$
means that execution terminates abnormally
with exception label $\lambda$, while $c $ and
$g$ record the configuration and remaining
gas at the point where the exception is
observed.

\subsubsection*{Method outcomes}

A method invocation has a different normal
result type from an ordinary statement.
When a method returns successfully, its
variable environment is discarded and the
caller's variable environment is restored.
Consequently, the normal result of a method
body needs to retain only the final global
state and remaining gas.

\begin{defi}[Method outcomes]\label{def:method-outcomes}

The set of   method outcomes is
the disjoint union
\[
R^{DC}_M={} 
\{\mathsf{ok}_M(\sigma,g)\mid
       \sigma\in\Sigma^{DC},\ g\in G\} \uplus
\{\mathsf{err}(\lambda,c,g)\mid
       \lambda\in L,\ c\in C^{DC},\ g\in G\}.
\]

\end{defi}

Thus a normal method outcome has the form
$
\mathsf{ok}_M(\sigma ,g),
$
whereas an exceptional method outcome retains
the full configuration:
$
\mathsf{err}(\lambda,c ,g).
$
This asymmetry is intentional. On successful
return, the callee's local variables are not
visible to the caller. On exceptional
termination, however, the complete
configuration at the failure point is
preserved for diagnostic purposes.

\subsubsection*{Flat semantic domains}

To interpret recursive methods by finite
approximations, concrete outcomes must be
distinguished from undefined semantic
information.
\begin{defi}[Lifted outcome domains]\label{def:flat}
Let $\bot$ be a fresh element satisfying
$
\bot\notin R^{DC},\  \bot\notin R^{DC}_M.
$ 
Define the lifted outcome domains
$
R^{DC}_\bot=R^{DC}\uplus\{\bot\},
\ 
(R^{DC}_M)_\bot=R^{DC}_M\uplus\{\bot\}.
$
Equip $R^{DC}_\bot$ with the flat information
ordering $\sqsubseteq$ given by
$
r\sqsubseteq r'
\ \Longleftrightarrow\ 
r=\bot\ \text{or}\ r=r'.
$
The same definition applies to $(R^{DC}_M)_\bot$.

\end{defi}

Thus $\bot$ is the least element, while
distinct concrete outcomes are incomparable.
In particular, for concrete outcomes
$r,r'\in R^{DC}$,
$
r\sqsubseteq r'
\ \Longleftrightarrow\ 
r=r'.
$
Both lifted domains are pointed directed-complete
partial orders. Indeed, every nonempty directed
subset of a flat domain contains at most one
distinct concrete element. Its supremum is
that concrete element if one exists, and
$\bot$ otherwise.
The bottom element is an information-theoretic
notion, not an execution error.

\section{Denotational semantics}

To develop the denotational semantics, we need two semantic domains: one for the interpretation of statements and the other for the interpretation of method environments. The latter provides the mathematical foundation for the least-fixed-point construction of the semantics of recursive methods. Fix a contract declaration $DC$.
Set the statement domain
$
D^{DC}=(C^{DC}\times G\to R^{DC}_\bot).$ Since the result domain is a pointed dcpo, the function space $D^{DC}$ is a pointed dcpo under the pointwise ordering.  Let $  E^{DC} $ be the set of gas-bounded environments  $ \eta \in  \mathsf{MI}^{DC} \to(C^{DC}\times G\to(R^{DC}_M)_\bot) 
$ such that: if
$\eta(m)(c,g)=\ok_M(\sigma ,h)$ then $h\le g$. This restriction concerns only normal outcomes, since only these can trigger further execution. 
Equip $E^{DC}$ with the pointwise information ordering:
\[
\eta\sqsubseteq\eta'
\quad\Longleftrightarrow\quad
\forall m\in \mathsf{MI}^{DC},\
\forall(c,g)\in C^{DC}\times G,\
\eta(m)(c,g)\sqsubseteq\eta'(m)(c,g).
\]

\begin{lem}\label{lem:environment-dcpo}
The set $E^{DC}$ of gas-bounded method environments,
equipped with the pointwise information ordering, is a
pointed dcpo.
\end{lem}

\begin{proof}
 
The pointwise information ordering is a partial order because the result domain is partially ordered.
The constant-bottom environment $\bot_E$, defined by
$
\bot_E(m)(c,g)=\bot
$
for every $m\in  \mathsf{MI}^{DC}$ and $(c,g)\in C^{DC}\times G$,
satisfies the gas-boundedness condition vacuously.
Moreover, since $\bot$ is the least element of
$(R_M^{DC})_\bot$, we have
$\bot_E\sqsubseteq\eta$ for every $\eta\in E^{DC}$.
Thus $\bot_E$ is the least element of $E^{DC}$.

Let $\mathcal U\subseteq E^{DC}$ be a nonempty
directed set. At each coordinate $(m,c,g)$, the set of values $\{\eta(m)(c,g)\mid\eta\in\mathcal U\}$ is directed by the pointwise ordering. Since $(R_M^{DC})_\bot$ is a dcpo,
the pointwise supremum $\bar\eta$ is well-defined by
$
\bar\eta(m)(c,g)
=
\bigsqcup_{\eta\in\mathcal U}\eta(m)(c,g).
$
We show that $\bar\eta\in E^{DC}$.
Suppose that, for some $m$, $c$, and $g$,
$
\bar\eta(m)(c,g)=\mathsf{ok}_M(\sigma,h).
$ 
Since $(R_M^{DC})_\bot$ is a flat domain and
$\mathsf{ok}_M(\sigma,h)\neq\bot$, there exists
$\eta_0\in\mathcal U$ such that
$
\eta_0(m)(c,g)=\mathsf{ok}_M(\sigma,h).
$
By the gas-boundedness of $\eta_0$, we have $h\leq g$.
Consequently, $\bar\eta$ satisfies the gas-boundedness
condition and hence belongs to $E^{DC}$.

For each $\eta\in\mathcal U$ and each coordinate $(m,c,g)$,
$\eta(m)(c,g)\sqsubseteq\bar\eta(m)(c,g)$ by the upper-bound
property of the coordinate supremum. Hence $\eta\sqsubseteq\bar\eta$.
Conversely, if $\theta\in E^{DC}$ is any upper bound of $\mathcal U$,
then every coordinate $\theta(m)(c,g)$ bounds the corresponding
coordinate values of all members of $\mathcal U$. Therefore
$
\bar\eta(m)(c,g)=\bigsqcup_{\eta\in\mathcal U}\eta(m)(c,g)
\sqsubseteq\theta(m)(c,g).
$
Quantifying over the coordinates yields $\bar\eta\sqsubseteq\theta$,
which proves the least-upper-bound property in $E^{DC}$.
Therefore, every nonempty directed subset of $E^{DC}$
has a supremum in $E^{DC}$.
Together with the existence of the least element $\bot_E$,
this establishes that $E^{DC}$ is a pointed dcpo.
\end{proof}

\subsection{Statements other than method calls}

We now interpret statements relative to a given gas-bounded method environment. Before presenting the semantic equations, we introduce an auxiliary configuration-update function for assignments.

\begin{defi}[Assignment update]
For each assignment statement $a=L:=e$, we define
a partial configuration-update function
$
\mathsf{upd}_a:C^{DC}\rightharpoonup C^{DC}.
$
Let $c=(\sigma,\rho)\in C^{DC}$. The definition
distinguishes the following two cases.

\smallskip
\noindent
\emph{Variable assignment.}
Suppose $a=x:=e$, where $x$ is an ordinary
variable. If
$
x\in\operatorname{dom}(\rho)
\ \text{and}\ 
\mathsf{eval}(e,c)=v\in\mathsf{Val},
$
then
$
\mathsf{upd}_{x:=e}(\sigma,\rho)
=
(\sigma,\rho[x\mapsto v]).
$
Otherwise, $\mathsf{upd}_{x:=e}(c)$ is undefined.

\smallskip
\noindent
\emph{Field assignment.}
Suppose $a=\mathsf{this}.p:=e$, where $p$ is
an ordinary field name.
If
$
 \rho(\mathsf{this})=X\in\operatorname{dom}(\sigma), \ p\in\operatorname{dom}(\sigma(X)),\ \mathsf{eval}(e,c)=v\in\mathsf{Val},
$
then
$
\mathsf{upd}_{\mathsf{this}.p:=e}(\sigma,\rho)
=
(\sigma[X.p\mapsto v],\rho),
$
where $\sigma[X.p\mapsto v]$ denotes the
global state defined by
\[
(\sigma[X.p\mapsto v])(Y)(q)
=
\begin{cases}
v, & Y=X\text{ and }q=p,\\
\sigma(Y)(q), & \text{otherwise}.
\end{cases}
\]
Otherwise,
$\mathsf{upd}_{\mathsf{this}.p:=e}(c)$
is undefined.
 
 \end{defi}

\noindent
Throughout the paper, we write $\mathsf{upd}_a(c)\downarrow$
if $\mathsf{upd}_a(c)$ is defined, and
$\mathsf{upd}_a(c)\uparrow$ otherwise. Ordinary assignments update existing variable bindings rather than introduce new ones.  

 To define the denotational semantics of sequential composition, we   introduce an auxiliary operation on semantic outcomes. This operation ensures that the execution of the second statement proceeds only if the first statement terminates normally, while exceptional outcomes and undefinedness are propagated unchanged.

\begin{defi}[Strict sequencing]\label{def:bind}
For $r\in R^{DC}_\bot$ and
$\mathfrak  f:C^{DC}\times G\to R^{DC}_\bot$,
define
\[
\bind(r,\mathfrak f)=
\begin{cases}
\bot, & r=\bot,\\
\mathfrak f(c ,g ), & r=\ok(c ,g ),\\
r, & r=\err(\lambda,c ,g ).
\end{cases}
\]
\end{defi}

We are now ready to define the denotational semantics of TinySol statements. We begin with statements other than loops and method calls, whose semantics can be defined directly by structural induction.


\begin{defi}[Denotational semantics of non-loop, non-call statements]\label{def:basic-denotation}
Fix $\eta\in E^{DC}$. All statement clauses are subject to the overriding rule
\[\den S_\eta(c,0)=\err(\mathsf{oog},c,0).\tag{Z}\]
For $g>0$ the remaining clauses are as follows,  
\begin{align*}
\den{\mathsf{skip}}_\eta(c,g)&=\ok(c,g-1),\\
\den{\mathsf{throw}}_\eta(c,g)&=\err(\mathsf{pge},c,g),\\
\den a_\eta(c,g)&=\begin{cases}\ok(c',g-1)&\mathsf{upd}_a(c)=c',\\\err(\mathsf{rte},c,g)&\text{otherwise},\end{cases}\\
\den{S_1;S_2}_\eta(c,g)&=\bind(\den{S_1}_\eta(c,g),\den{S_2}_\eta),\\
\den{\mathsf{if}\ e\ \mathsf{then}\ S_{\mathsf{tt}}\ \mathsf{else}\ S_{\mathsf{ff}}}_\eta(c,g)&=\begin{cases}\den{S_b}_\eta(c,g-1)&\mathsf{eval}(e,c)=b\in\mathbb B,\\\err(\mathsf{rte},c,g)&\text{otherwise}.\end{cases}
\end{align*}

\noindent
For $ \mathsf{var}\ x:=e\ \mathsf{in}\ B$,
the declaration is admissible only if
$
x\notin\operatorname{dom}(\rho)$
  and $ 
\mathsf{eval}(e,c)=v\in\mathsf{Val}.
$
If either condition fails, the declaration
returns $\err(\mathsf{rte},c,g)$.
 Otherwise, with $c_x=(\sigma,\rho[x\mapsto v])$,
\[\den{ \mathsf{var}\ x:=e\ \mathsf{in}\ B }_\eta(c,g)=\mathsf{exit}_x(\den B_\eta(c_x,g-1)),\]
where $\mathsf{exit}_x$ removes $x$ from a normal result and leaves exceptional results and $\bot$ unchanged. 
More precisely, for each ordinary variable $x$, define the
scope-exit operation
$
\mathsf{exit}_x:R^{DC}_\bot\longrightarrow R^{DC}_\bot
$
by
\[
\mathsf{exit}_x(r)=
\begin{cases}
\bot,
  & r=\bot,\\[2mm]
\mathsf{ok}((\sigma,\rho\setminus\{x\}),h),
  & r=\mathsf{ok}((\sigma,\rho),h),\\[2mm]
r,
  & r=\mathsf{err}(\lambda,c,h).
\end{cases}
\]
Here $\rho\setminus\{x\}$ denotes the restriction
of $\rho$ to
$\operatorname{dom}(\rho)\setminus\{x\}$.
\end{defi}

New variable bindings are introduced and initialized through local variable declarations.

We now turn to while loops. Although TinySol allows unbounded iteration, the gas mechanism enables us to define the semantics of while loops by well-founded recursion on the available gas.

\begin{defi}[Denotational semantics of while loops]\label{def:while}
 
The denotation of a while loop is given by
$
\llbracket \mathsf{while}\ b\ \mathsf{do}\ B \rrbracket_\eta(c,g)
=
W_{\eta,b,B}(c,g),
$
where
$
W_{\eta,b,B}:C^{DC}\times G\longrightarrow R^{DC}_\bot
$
is defined by recursion on the gas budget $g$; its well-definedness is established in Lemma~\ref{lem:gasbound}.

\medskip
\noindent
\emph{Case 1: Zero gas.}
For every configuration $c\in C^{DC}$, define
$
W_{\eta,b,B}(c,0)
=
\err(\mathsf{oog},c,0).
$ 

\medskip
\noindent
\emph{Case 2: Positive gas.}
Let $g>0$. We first evaluate the guard
$b$ in the current configuration $c$.

If $\operatorname{eval}(b,c)\notin
\{\mathsf{tt},\mathsf{ff}\}$, define
$
W_{\eta,b,B}(c,g)
=
\err(\mathsf{rte},c,g).
$

If $\operatorname{eval}(b,c)=\mathsf{ff}$,
define
$
W_{\eta,b,B}(c,g)
=
\ok(c,g-1).
$

Finally, suppose
$\operatorname{eval}(b,c)=\mathsf{tt}$.
Let
$
r=\llbracket B\rrbracket_\eta(c,g-1).
$
The result of the loop is determined
by the following cases:
\[
W_{\eta,b,B}(c,g)=
\begin{cases}
\bot,
  & r=\bot,\\[2mm]
\err(\lambda,c',h),
  & r=\err(\lambda,c',h),\\[2mm]
W_{\eta,b,B}(c',h),
  & r=\ok(c',h).
\end{cases}
\tag{WHILE}
\]

\end{defi}
The first case means that the current
method approximation does not yet
determine the result of the body.
The second case propagates the
exceptional outcome unchanged.
In the third case, the body terminates
normally, producing a new configuration
$c'$ and remaining gas $h$.
The loop then starts another iteration
from $(c',h)$.

 \subsection{Method calls}

We now define the denotational semantics of
ordinary and delegate method calls.
Let $K$ be either an ordinary call
$
K=e_1.f(\widetilde e)\$e_2
$
or a delegate call
$
K=\mathsf{dcall}\ e.f(\widetilde e).
$
Fix a gas-bounded method environment
$\eta\in E^{DC}$, an initial configuration
$c=(\sigma,\rho)\in C^{DC}$, and an initial
gas budget $g\in G$.
The two forms of method calls share the
same denotational equation. Their
differences are captured by the checked entry 
  operation $\mathsf{check}_K$.

\medskip
\noindent
\emph{Case 1: Zero gas.}
If $g=0$, the overriding zero-gas rule
applies:
$
\den K_\eta(c,0)
=
\err(\mathsf{oog},c,0).
$

\medskip
\noindent
\emph{Case 2: Failed method entry.}
Suppose $g>0$ and
$
\mathsf{check}_K(c)=\lambda,
\ 
\lambda\in\{\mathsf{rte},\mathsf{neg}\}.
$
Then
\[
\den K_\eta(c,g)
=
\err(\lambda,c,g).
\]
 
\medskip
\noindent
\emph{Case 3: Successful method entry.}
Suppose $g>0$ and
$
\mathsf{check}_K(c)=(m,c_m).
$
  The method is 
evaluated under $\eta$ with initial
configuration $c_m$ and gas budget $g-1$:
$
r_m=\eta(m)(c_m,g-1)
\in (R^{DC}_M)_\bot.
$
The result $r_m$ is a method-level
outcome. To obtain the corresponding
statement-level outcome of the call,
we apply the restoration operation
$\restore_\rho$.
More precisely, define
$
\restore_\rho:(R^{DC}_M)_\bot\longrightarrow R^{DC}_\bot
$
by
\[
\restore_\rho(r)=
\begin{cases}
\bot,
  & r=\bot,\\[1mm]
\ok((\sigma,\rho),h),
  & r=\ok_M(\sigma,h),\\[1mm]
\err(\lambda,c,h),
  & r=\err(\lambda,c,h).
\end{cases}
\tag{RESTORE}
\]

Consequently,
\[
\den K_\eta(c,g)
=
\restore_\rho\bigl(
\eta(m)(c_m,g-1)
\bigr).
\tag{CALL}
\]

\begin{lem}[Gas preservation]
\label{lem:gasbound}
For every gas-bounded method environment $\eta\in E^{DC}$ and statement $S$, the semantic clauses define a unique function $\den S_\eta:C^{DC}\times G\to R^{DC}_\bot$. For every configuration $c$ and budget $g$, if
$\den S_\eta(c,g)=\ok(c',h)$, then $h\le g$.
\end{lem}

\begin{proof}
Fix an arbitrary gas-bounded method environment
$\eta\in E^{DC}$.
We establish simultaneously, by structural induction on $S$,
the following two properties:
\begin{enumerate}
    \item The semantic clauses define a unique function
   $
        \llbracket S\rrbracket_\eta:
        C^{DC}\times G\longrightarrow R^{DC}_\bot.
   $
    \item For every $c,c'\in C^{DC}$ and $g,h\in G$,
   $
        \llbracket S\rrbracket_\eta(c,g)=\ok(c',h)
        \ \Longrightarrow\  h\leq g.
    $
\end{enumerate}

For every statement $S$, if $g=0$, the overriding
zero-gas clause (Z) uniquely determines the outcome
$\err(\mathsf{oog},c,0)$.
Since this outcome is exceptional, the second property
holds vacuously.
Hence, in the following cases, we consider $g>0$.

\medskip
\noindent
\textbf{Case 1: $S=\textsf{skip}$.}
By the semantic definition,
$
    \llbracket\textsf{skip}\rrbracket_\eta(c,g)
    =\ok(c,g-1).
$
The outcome is uniquely determined, and its remaining
gas satisfies $g-1\leq g$.

\medskip
\noindent
\textbf{Case 2: $S=\textsf{throw}$.}
By the semantic definition,
$
    \llbracket\textsf{throw}\rrbracket_\eta(c,g)
    =\err(\mathsf{pge},c,g).
$
The outcome is uniquely determined.
Since it is exceptional, the normal gas bound holds
vacuously.

\medskip
\noindent
\textbf{Case 3: $S=a$, where $a$ is an assignment.}
By Definition~3.2, $\mathsf{upd}_a$ is a partial
function from $C^{DC}$ to $C^{DC}$.
If $\mathsf{upd}_a(c)$ is undefined, then
$
    \llbracket a\rrbracket_\eta(c,g)
    =\err(\mathsf{rte},c,g).
$
Otherwise, there exists a unique configuration
$c'\in C^{DC}$ such that $\mathsf{upd}_a(c)=c'$, and
$
    \llbracket a\rrbracket_\eta(c,g)
    =\ok(c',g-1).
$
Thus, in either case, the outcome is uniquely determined.
In the latter case, the remaining gas is $g-1\leq g$.

\medskip
\noindent
\textbf{Case 4: $S=S_1;S_2$.}
By the structural induction hypothesis, both
$\llbracket S_1\rrbracket_\eta$ and
$\llbracket S_2\rrbracket_\eta$ are well-defined functions
satisfying the normal gas bound.
Since $\mathsf{bind}$ is a total function on its
indicated domain, the equation
$
    \llbracket S_1;S_2\rrbracket_\eta(c,g)
    =
    \mathsf{bind}\bigl(
        \llbracket S_1\rrbracket_\eta(c,g),
        \llbracket S_2\rrbracket_\eta
    \bigr)
$
uniquely determines the composite outcome.
Suppose that
$
    \llbracket S_1;S_2\rrbracket_\eta(c,g)
    =\ok(c',h).
$
By the definition of $\mathsf{bind}$, there exist
$c_1\in C^{DC}$ and $g_1\in G$ such that
$
    \llbracket S_1\rrbracket_\eta(c,g)
    =\ok(c_1,g_1)
$
and
$
    \llbracket S_2\rrbracket_\eta(c_1,g_1)
    =\ok(c',h).
$
Applying the structural induction hypothesis to $S_1$
and $S_2$, respectively, yields
$
    g_1\leq g
    \ \text{and}\ 
    h\leq g_1.
$
Consequently, $h\leq g_1\leq g$, as required.

\medskip
\noindent
\textbf{Case 5:
$S=\textsf{if }e\textsf{ then }S_t
\textsf{ else }S_f$.}
By the structural induction hypothesis, the denotations
of both branches are well-defined and satisfy the
normal gas bound.
Since expression evaluation is deterministic and total
into $\mathsf{Val}\uplus\{\mathsf{rte}\}$,
the evaluation of $e$ uniquely determines either
a selected branch or a runtime error.
If the guard does not evaluate to a Boolean value,
the conditional produces the exceptional outcome
$\err(\mathsf{rte},c,g)$.
Otherwise, let $S_i$ be the uniquely selected branch,
where $i\in\{t,f\}$.
Then
$
    \llbracket S\rrbracket_\eta(c,g)
    =
    \llbracket S_i\rrbracket_\eta(c,g-1).
$
The right-hand side is uniquely determined by the
structural induction hypothesis.
Moreover, if
$\llbracket S\rrbracket_\eta(c,g)=\ok(c',h)$,
then
$
    \llbracket S_i\rrbracket_\eta(c,g-1)
    =\ok(c',h).
$
By the structural induction hypothesis applied to $S_i$,
we obtain $h\leq g-1\leq g$.

\medskip
\noindent
\textbf{Case 6:
$S=\textsf{var }x:=e\textsf{ in }B$.}
Write $c=(\sigma,\rho)$.
By the structural induction hypothesis,
$\llbracket B\rrbracket_\eta$ is well-defined and
satisfies the normal gas bound.
If $x\in\operatorname{dom}(\rho)$ or the evaluation
of $e$ returns $\mathsf{rte}$, then the declaration
uniquely produces $\err(\mathsf{rte},c,g)$.
Otherwise, let $\mathsf{eval}(e,c)=v\in\mathsf{Val}$.
The extended configuration
$
    c_x=(\sigma,\rho[x\mapsto v])
$
is uniquely determined and belongs to $C^{DC}$.
By the semantic definition,
$
    \llbracket S\rrbracket_\eta(c,g)
    =
    \mathsf{exit}_x
    \bigl(\llbracket B\rrbracket_\eta(c_x,g-1)\bigr).
$
Since the body denotation is well-defined and
$\mathsf{exit}_x$ is a total function on
$R^{DC}_\bot$, the declaration denotation is
well-defined.
Suppose that
$
    \llbracket S\rrbracket_\eta(c,g)=\ok(c',h).
$
By the definition of $\mathsf{exit}_x$, the body
must produce a normal outcome
$
    \llbracket B\rrbracket_\eta(c_x,g-1)
    =\ok(d,h)
$
for some $d\in C^{DC}$.
Since scope exit does not change the remaining gas,
the structural induction hypothesis applied to $B$
gives
$
    h\leq g-1\leq g.
$

\medskip
\noindent
\textbf{Case 7:
$S=\textsf{while }b\textsf{ do }B$.}
By the structural induction hypothesis, the body
denotation
$
    \llbracket B\rrbracket_\eta:
    C^{DC}\times G\longrightarrow R^{DC}_\bot
$
is well-defined and satisfies
\begin{equation}
    \llbracket B\rrbracket_\eta(d,k)=\ok(d',j)
    \quad\Longrightarrow\quad j\leq k
    \label{eq:gas-preservation-body}
\end{equation}
for all $d,d'\in C^{DC}$ and $k,j\in G$.

We first establish the well-definedness of the loop
denotation $W_{\eta,b,B}$.
At zero gas, its outcome is explicitly defined.
At positive gas, an invalid or false guard also
determines an outcome directly.
If the guard evaluates to true, the body denotation
uniquely determines
$
    r=\llbracket B\rrbracket_\eta(c,g-1).
$
If $r=\bot$ or $r$ is exceptional, the loop outcome
is again determined directly.
The only case involving a recursive invocation of
$W_{\eta,b,B}$ is
$
    r=\ok(c_1,g_1).
$
By \eqref{eq:gas-preservation-body},
$
    g_1\leq g-1<g.
$
Hence every recursive invocation of $W_{\eta,b,B}$
is made at a strictly smaller gas budget.
Since the strict ordering on $\mathbb N$ is
well-founded, the clauses of Definition~\ref{def:while} define
a unique function
$
    W_{\eta,b,B}:
    C^{DC}\times G\longrightarrow R^{DC}_\bot.
$

We next establish the normal gas bound for this
function by strong induction on $g$.
More precisely, the subsidiary induction predicate is
\[
    H(g):\quad
    \forall c,c'\in C^{DC}\;\forall h\in G,\quad
    W_{\eta,b,B}(c,g)=\ok(c',h)
    \Longrightarrow h\leq g.
\]

For $g=0$, the loop produces an out-of-gas exception,
so $H(0)$ holds vacuously.
Now let $g>0$ and assume that $H(k)$ holds for every
$k<g$.
Suppose that
$
    W_{\eta,b,B}(c,g)=\ok(c',h).
$
There are two possible cases.

\smallskip
\noindent
\emph{Subcase 7.1: The guard evaluates to false.}
By Definition~\ref{def:while},
$
    W_{\eta,b,B}(c,g)=\ok(c,g-1).
$
Thus $h=g-1\leq g$.

\smallskip
\noindent
\emph{Subcase 7.2: The guard evaluates to true.}
Since the loop produces a normal outcome, its body
must also produce a normal outcome.
Hence there exist $c_1\in C^{DC}$ and $g_1\in G$
such that
$
    \llbracket B\rrbracket_\eta(c,g-1)
    =\ok(c_1,g_1)
$
and
$
    W_{\eta,b,B}(c_1,g_1)=\ok(c',h).
$
By the structural induction hypothesis for $B$,
$
    g_1\leq g-1<g.
$
Therefore the subsidiary induction hypothesis
$H(g_1)$ is applicable and yields $h\leq g_1$.
Combining these inequalities, we obtain
$
    h\leq g_1\leq g-1<g.
$

An invalid guard, an exceptional body outcome,
or a bottom body outcome cannot produce a normal
loop outcome.
This exhausts all possible cases and establishes
$H(g)$.
By strong induction, the normal gas bound holds
for every $g\in G$.

\medskip
\noindent
\textbf{Case 8: $S=K$, where $K$ is a method call.}
This case covers both ordinary calls and delegate calls.
Write $c=(\sigma,\rho)$.
Since $\mathsf{check}_K$ is a total deterministic
function, its result is either an error label
$\lambda\in\{\mathsf{rte},\mathsf{neg}\}$ or a uniquely
determined pair $(m,c_m)$.
In the former case,
$
    \llbracket K\rrbracket_\eta(c,g)
    =\err(\lambda,c,g),
$
which is uniquely determined and satisfies the normal
gas bound vacuously.
In the latter case,
$
    \llbracket K\rrbracket_\eta(c,g)
    =
    \mathsf{restore}_\rho
    \bigl(\eta(m)(c_m,g-1)\bigr).
$
Since $\eta$ is a given method environment and
$\mathsf{restore}_\rho$ is a total function on the
lifted method outcome domain, the call outcome is
uniquely determined.
Suppose that
$
    \llbracket K\rrbracket_\eta(c,g)=\ok(c',h).
$
By the definition of $\mathsf{restore}_\rho$,
there exists $\sigma'\in\Sigma^{DC}$ such that
$
    \eta(m)(c_m,g-1)=\ok_M(\sigma',h).
$
Since $\eta\in E^{DC}$ is gas-bounded, we have
$
    h\leq g-1.
$
The restoration operation does not change the
remaining gas. Consequently, $h\leq g$.

\medskip
All statement constructors have been considered.
By structural induction, both properties hold for
every statement $S$.
Since $\eta\in E^{DC}$ was arbitrary, the desired
result follows.
\end{proof}

\subsection{Fixed-point semantics of recursive methods}

The denotation $\llbracket S\rrbracket_\eta$ depends on the method environment $\eta\in E^{DC}$. Because method bodies may contain direct and mutually recursive calls, their interpretations may depend on one another. We construct a method environment that agrees with the denotations of all method bodies by a least-fixed-point construction.

\begin{defi}[Statement interpretation functional]\label{def:statement-functional}
For every statement $S$, define the mapping
$
\Phi_S:E^{DC}\longrightarrow D^{DC}
$
by
$
\Phi_S(\eta)=\llbracket S\rrbracket_\eta.
$
More explicitly, for every $\eta\in E^{DC}$,
$c\in C^{DC}$, and $g\in G$,
$
\Phi_S(\eta)(c,g)
=
\llbracket S\rrbracket_\eta(c,g).
$
\end{defi}

Thus, $\Phi_S$ describes how the denotational semantics
of $S$ depends on the semantic interpretations assigned
to the methods that may be invoked during its execution.
Intuitively, if a method environment is replaced by a
more informative one, the interpretation of $S$ should
also become more informative. Moreover, the interpretation
of $S$ under the supremum of a directed family of method
environments should agree with the supremum of its
interpretations under the individual environments.
These two properties are captured by the Scott
continuity of $\Phi_S$, which will be established below.

Recall that the execution of a method body is interpreted
as the execution of a statement. Its denotation therefore
takes values in the statement outcome domain
$R^{DC}_\bot$. On the other hand, a method environment
assigns to each method a function taking values in the
method outcome domain $(R_M^{DC})_\bot$.
To relate these two domains, we define the projection
operation
$
\mathsf{project}:
R^{DC}_\bot\longrightarrow (R_M^{DC})_\bot
$
as follows:
\[
\mathsf{project}(r)=
\begin{cases}
\bot,
    & r=\bot,\\
\mathsf{ok}_M(\sigma,h),
    & r=\mathsf{ok}((\sigma,\rho),h),\\
\mathsf{err}(\lambda,c,h),
    & r=\mathsf{err}(\lambda,c,h).
\end{cases}
\]

\begin{defi}[Method environment functional]\label{def:functional}
For every method identifier $m=(Y,f)\in \mathsf{MI}^{DC}$,
let $B_m$ denote the body of the corresponding method.
More precisely, if
$
T^{DC}(Y)(f)=(\widetilde{x},B),
$
then $B_m=B$.
We define the method environment functional
$
\mathcal F:E^{DC}\longrightarrow E^{DC}
$
by
$
\mathcal F(\eta)(m)(c,g)
=
\mathsf{project}
\bigl(\llbracket B_m\rrbracket_\eta(c,g)\bigr)
$
for every $\eta\in E^{DC}$,  
$c\in C^{DC}$, and $g\in G$.
\end{defi}

Given a method environment $\eta$, the functional $\mathcal F$
constructs a new method environment by interpreting
each method body under $\eta$ and projecting the
resulting statement outcomes to method outcomes.
In particular, every method call occurring in $B_m$
is interpreted using the method interpretations
provided by $\eta$.
The functional $\mathcal F$ is well-defined   on
$E^{DC}$. Indeed, suppose that
$
\mathcal F(\eta)(m)(c,g)=\mathsf{ok}_M(\sigma',h).
$
By the definitions of $\mathcal F$ and $\mathsf{project}$,
there exists a variable environment $\rho'$ such that
$
\llbracket B_m\rrbracket_\eta(c,g)
=
\mathsf{ok}((\sigma',\rho'),h).
$
By the gas-preservation lemma, we have $h\leq g$.
Hence $\mathcal F(\eta)$ satisfies the defining gas-boundedness
condition of $E^{DC}$. It follows that
$
\mathcal F(\eta)\in E^{DC}
\ \text{for every }\eta\in E^{DC}.
$

A fixed point $\eta$ of $\mathcal F$ satisfies
$
\eta(m)(c,g)
=
\mathsf{project}
\bigl(\llbracket B_m\rrbracket_\eta(c,g)\bigr)
$
for every method identifier $m$, configuration $c$,
and gas budget $g$. Thus, at a fixed point, the
interpretation assigned to each method agrees with
the interpretation obtained by evaluating its body
under the same method environment.

\begin{defi}[Finite method approximations]\label{def:approximants}
To construct the intended recursive method environment,
we start from the least informative method environment
$\bot_E$ and repeatedly apply $\mathcal F$. Define the sequence
$(\eta_n)_{n\in\mathbb{N}}$ by
$
\eta_0=\bot_E,
\ 
\eta_{n+1}=\mathcal F(\eta_n).
$
Equivalently,
$
\eta_n=\mathcal F^n(\bot_E).
$
\end{defi}

The initial environment $\eta_0$ assigns $\bot$ to
every method invocation, regardless of its initial
configuration and gas budget. Each subsequent
environment $\eta_{n+1}$ is obtained by interpreting
all method bodies using the method interpretations
available at the preceding stage $\eta_n$.
Intuitively, these environments represent successive
finite approximations to the semantics of recursive
methods. Increasing the approximation index allows
the semantics to account for increasingly deep
nestings of method calls.
To justify this construction, we will establish that
$\mathcal F$ is Scott-continuous. Since $E^{DC}$ is a pointed
dcpo, Scott continuity of $\mathcal F$ will allow
us to apply Kleene's fixed-point theorem and obtain
the least fixed point of $\mathcal F$ as the supremum of the
above approximation sequence.

\begin{lem}[Scott continuity of the statement interpretation]
For every statement $S$, the map
$\Phi_S $  is Scott-continuous.
Consequently $\mathcal F $ is Scott-continuous.
\end{lem}

\begin{proof}
We first recall three elementary facts about Scott-continuous
functions.

First, every strict function between flat domains is
Scott-continuous. Indeed, such a function is monotone,
and every nonempty directed subset of a flat domain
contains its supremum. In particular, $\mathsf{exit}_x$,
$\mathsf{restore}_\rho$, and $\mathsf{project}$ are
Scott-continuous.

Second, since directed suprema in function spaces are
computed pointwise, evaluation at any fixed argument is
Scott-continuous. Moreover, a function into a pointwise
ordered function space is Scott-continuous whenever all
its coordinate functions are Scott-continuous.

Third, $\mathsf{bind}$ is Scott-continuous in both
arguments. For fixed $f$, the function
$\mathsf{bind}(-,f)$ is strict and hence Scott-continuous.
For fixed $r$, the function $\mathsf{bind}(r,-)$ is either
a constant function or evaluation at a fixed argument,
and is therefore Scott-continuous. Since separate Scott
continuity implies joint Scott continuity on a product
of dcpos, $\mathsf{bind}$ is Scott-continuous.

We now prove by structural induction on $S$ that
$\Phi_S$ is Scott-continuous. By the pointwise ordering
on $D^{DC}$, it suffices to show that
$\eta\mapsto\llbracket S\rrbracket_\eta(c,g)$ is
Scott-continuous for every $c$ and $g$.
The case $g=0$ is immediate from clause~(Z).
Hence assume $g>0$.

\smallskip
\noindent
\textit{Primitive statements.}
For $\mathsf{skip}$, $\mathsf{throw}$, and assignments,
the denotation is independent of $\eta$ and hence
Scott-continuous.

\smallskip
\noindent
\textit{Sequential composition.}
Suppose $S=S_1;S_2$.
By the induction hypotheses, both
$\eta\mapsto\llbracket S_1\rrbracket_\eta(c,g)$
and $\eta\mapsto\Phi_{S_2}(\eta)$ are Scott-continuous.
Since
$\llbracket S\rrbracket_\eta(c,g)
=\mathsf{bind}(\llbracket S_1\rrbracket_\eta(c,g),
\Phi_{S_2}(\eta))$,
the result follows from the Scott continuity of
$\mathsf{bind}$.

\smallskip
\noindent
\textit{Conditionals and local declarations.}
Guard evaluation and the admissibility of a local
declaration are independent of $\eta$.
For a conditional, the denotation is either constant
or given by the interpretation of the selected branch
at $(c,g-1)$, and is therefore Scott-continuous by the
induction hypothesis.
For an admissible local declaration, the denotation is
$\mathsf{exit}_x(\llbracket B\rrbracket_\eta(c_x,g-1))$,
where $c_x$ is independent of $\eta$.
The result follows from the induction hypothesis and
the Scott continuity of $\mathsf{exit}_x$.
An inadmissible declaration yields a constant outcome.

\smallskip
\noindent
\textit{While loops.}
Suppose $S=\mathsf{while}\ b\ \mathsf{do}\ B$.
By the structural induction hypothesis, $\Phi_B$ is
Scott-continuous.
We prove by strong induction on $g$, uniformly over
all configurations $c$, that
$\eta\mapsto W_{\eta,b,B}(c,g)$ is Scott-continuous.
The case $g=0$ is immediate.
For $g>0$, an invalid or false guard yields an outcome
independent of $\eta$.

Suppose that the guard evaluates to true.
For each $\eta$, define
\[
f_{\eta,g}(d,h)=
\begin{cases}
W_{\eta,b,B}(d,h),&h<g,\\
\bot,&h\geq g.
\end{cases}
\]
By the subsidiary induction hypothesis and the
pointwise ordering on $D^{DC}$, the map
$\eta\mapsto f_{\eta,g}$ is Scott-continuous.
By Lemma~\ref{lem:gasbound}, every normal outcome
$\llbracket B\rrbracket_\eta(c,g-1)
=\mathsf{ok}(d,h)$ satisfies $h\leq g-1<g$.
Consequently, the loop clause can be written as
\[
W_{\eta,b,B}(c,g)
=
\mathsf{bind}
(\llbracket B\rrbracket_\eta(c,g-1),f_{\eta,g}).
\]
The desired Scott continuity follows from the
structural induction hypothesis for $B$, the subsidiary
induction hypothesis, and the Scott continuity of
$\mathsf{bind}$.

\smallskip
\noindent
\textit{Method calls.}
Suppose $S=K$, where $K$ is either an ordinary call
or a delegate call.
Since $\mathsf{check}_K$ is independent of $\eta$,
a failed entry yields a constant outcome.
For a successful entry
$\mathsf{check}_K(c)=(m,c_m)$, writing $c=(\sigma,\rho)$,
we have
$\llbracket K\rrbracket_\eta(c,g)
=\mathsf{restore}_\rho(\eta(m)(c_m,g-1))$.
Since evaluation at $(m,c_m,g-1)$ and
$\mathsf{restore}_\rho$ are Scott-continuous, so is
the interpretation of $K$.

This completes the structural induction and establishes
the Scott continuity of $\Phi_S$ for every statement $S$.
Finally, for every $m$, $c$, and $g$,
$
{\mathcal F}(\eta)(m)(c,g)
=
\mathsf{project}(\Phi_{B_m}(\eta)(c,g)).
$
Since $\Phi_{B_m}$, evaluation at $(c,g)$, and
$\mathsf{project}$ are Scott-continuous, each coordinate
of ${\mathcal F}$ is Scott-continuous.
As directed suprema in $E^{DC}$ are computed pointwise,
${\mathcal F}$ is Scott-continuous.
\end{proof}

\begin{thm}[Least-fixed-point semantics]
The recursive method environment $\eta^*=\mu \mathcal F=\bigsqcup_{n\ge0}\eta_n$ exists, and $\den S_{\eta^*}=\bigsqcup_{n\ge0}\den S_{\eta_n}$ for every statement $S$.
\end{thm}
\begin{proof}
The preceding lemma establishes Scott continuity of the endomap $\mathcal F$
on the pointed dcpo $E^{DC}$. Define $\eta_0=\bot_E$ and
$\eta_{n+1}=\mathcal F(\eta_n)$. Since $\eta_0\sqsubseteq\eta_1$ and $\mathcal F$ is
monotone, induction yields $\eta_n\sqsubseteq\eta_{n+1}$ for every $n$.
Consequently $\eta^*=\bigsqcup_{n\ge0}\eta_n$ exists in $E^{DC}$, and
$
\mathcal F(\eta^*)=\bigsqcup_{n\ge0}\mathcal F(\eta_n)
=\bigsqcup_{n\ge0}\eta_{n+1}=\eta^*.
$
The last equality holds because deleting the least member of an
ascending chain does not change its supremum. If $\theta$ is any fixed
point of $\mathcal F$, then $\eta_0\sqsubseteq\theta$, and
$\eta_n\sqsubseteq\theta$ implies
$\eta_{n+1}=\mathcal F(\eta_n)\sqsubseteq \mathcal F(\theta)=\theta$.
Thus $\eta^*\sqsubseteq\theta$, proving minimality. Finally, Scott
continuity of the statement interpretation gives, pointwise,
$
\den S_{\eta^*}(c,g)=\bigsqcup_{n\ge0}\den S_{\eta_n}(c,g).
$
This is the claimed equality of functions.
\end{proof}

Having constructed the least-fixed-point method environment
$\eta^*=\mu F$, we can define the
denotational semantics of statements without referring to
an externally supplied method environment.

\begin{defi}[Closed denotational semantics]\label{def:closed-denotation}
 For every
statement $S$, we define its denotational semantics
$
\llbracket S\rrbracket:
C^{DC}\times G\longrightarrow R^{DC}_\bot
$
by
$
\llbracket S\rrbracket(c,g)
=
\llbracket S\rrbracket_{\eta^*}(c,g)
$
for every initial configuration $c\in C^{DC}$ and
gas budget $g\in G$.
\end{defi}

\noindent
This completes the construction of the denotational semantics.
Although the strict decrease of gas also permits a direct construction by
well-founded recursion on the budget, the fixed-point formulation gives a
compositional interpretation of mutually recursive methods and an ordered family of partial interpretations. Section~4 characterizes each finite approximation exactly by bounded operational call depth, rather than merely showing agreement of the final semantics. This correspondence is the principal reason for retaining the domain-theoretic construction despite the availability of direct recursion on gas.

\section{Operational semantics}

Fix the method table $T$ determined by the
contract declaration $DC$. We define a big-step
operational evaluation relation
$
T\vdash\langle S,c,g\rangle\Downarrow o,
$
where $S$ is a statement, $c\in C^{DC}$ is the
initial configuration, $g\in G$ is the initial
gas budget, and $o\in R^{DC} $ is an
execution outcome. 
Intuitively, the judgement
$
T\vdash\langle S,c,g\rangle\Downarrow o
$
means that, under the method table $T$, executing
the statement $S$ from the initial configuration $c$
with an initial gas budget $g$ produces the observable
outcome $o$.
There are two possible forms of the outcome $o$:
\begin{itemize}
    \item If $o=\mathsf{ok}(c',h)$, then the execution
    of $S$ terminates normally, producing the final
    configuration $c'$ with $h$ units of gas remaining.

    \item If $o=\mathsf{err}(\lambda,c',h)$, then the
    execution of $S$ terminates exceptionally with
    exception label $\lambda$, where $c'$ is the
    configuration at the point of failure and $h$
    is the amount of gas remaining at that point.
\end{itemize}

Unlike a small-step operational semantics, which
describes individual execution steps, the big-step
relation directly relates an initial execution
configuration and gas budget to the outcome of the
entire execution. Formally, the judgement
$T\vdash\langle S,c,g\rangle\Downarrow o$ holds if
and only if it admits a finite derivation using the
inference rules given below. 
For readability, we abbreviate this judgement
by $J(S,c,g,o)$ throughout this section
and the subsequent correspondence proofs. 
All rules except \textup{\textsc{Zero}} have the side condition $g>0$.
In the rules below $c=(\sigma,\rho)$, $\lambda\in L$, and $S_{\mathsf{tt}}=S_t$, $S_{\mathsf{ff}}=S_f$.
\begin{gather*}
\frac{}{J(S,c,0,\err(\mathsf{oog},c,0))}\;\textup{\textsc{Zero}}
\qquad
\frac{g>0}{J(\mathsf{skip},c,g,\ok(c,g-1))}\;\textup{\textsc{Skip}}\\[1ex]
\frac{g>0}{J(\mathsf{throw},c,g,\err(\mathsf{pge},c,g))}\;\textup{\textsc{Throw}}\\[1ex]
\frac{g>0\quad\mathsf{upd}_a(c)=c'}{J(a,c,g,\ok(c',g-1))}\;\textup{\textsc{Assign}}
\qquad
\frac{g>0\quad\mathsf{upd}_a(c)\uparrow}{J(a,c,g,\err(\mathsf{rte},c,g))}\;\textup{\textsc{AssignErr}}\\[1ex]
\frac{g>0\quad J(S_1,c,g,\ok(c_1,h))\quad J(S_2,c_1,h,o)}{J(S_1;S_2,c,g,o)}\;\textup{\textsc{SeqN}}\\[1ex]
\frac{g>0\quad J(S_1,c,g,\err(\lambda,c_1,h))}{J(S_1;S_2,c,g,\err(\lambda,c_1,h))}\;\textup{\textsc{SeqE}}\\[1ex]
\frac{g>0\quad\mathsf{eval}(e,c)=b\in\mathbb B\quad J(S_b,c,g-1,o)}{J(\mathsf{if}\ e\ \mathsf{then}\ S_t\ \mathsf{else}\ S_f,c,g,o)}\;\textup{\textsc{If}}\\[1ex]
\frac{g>0\quad\mathsf{eval}(e,c)\notin\mathbb B}{J(\mathsf{if}\ e\ \mathsf{then}\ S_t\ \mathsf{else}\ S_f,c,g,\err(\mathsf{rte},c,g))}\;\textup{\textsc{IfErr}}.
\end{gather*}
For declarations let $\mathsf{fresh}_x(c,e,c_x)$ mean
$x\notin\operatorname{dom}(\rho)$ and $\mathsf{eval}(e,c)=v\in\mathsf{Val}$ and
$c_x=(\sigma,\rho[x\mapsto v])$.  
\begin{gather*}
\frac{g>0\quad\mathsf{fresh}_x(c,e,c_x)\quad J(B,c_x,g-1,\ok((\sigma',\rho'),h))}
{J(\mathsf{var}\ x:=e\ \mathsf{in}\ B,c,g,\ok((\sigma',\rho'\setminus\{x\}),h))}\;\textup{\textsc{VarN}}\\[1ex]
\frac{g>0\quad\mathsf{fresh}_x(c,e,c_x)\quad J(B,c_x,g-1,\err(\lambda,c',h))}
{J(\mathsf{var}\ x:=e\ \mathsf{in}\ B,c,g,\err(\lambda,c',h))}\;\textup{\textsc{VarE}}\\[1ex]
\frac{g>0\quad\neg\exists c_x\;\mathsf{fresh}_x(c,e,c_x)}
{J(\mathsf{var}\ x:=e\ \mathsf{in}\ B,c,g,\err(\mathsf{rte},c,g))}\;\textup{\textsc{VarErr}}.
\end{gather*}
For $W=\mathsf{while}\ b\ \mathsf{do}\ B$:
\begin{gather*}
\frac{g>0\quad\mathsf{eval}(b,c)=\mathsf{ff}}{J(W,c,g,\ok(c,g-1))}\;\textup{\textsc{WhileF}}\\[1ex]
\frac{g>0\quad\mathsf{eval}(b,c)=\mathsf{tt}\quad J(B,c,g-1,\ok(c_1,h))\quad J(W,c_1,h,o)}{J(W,c,g,o)}\;\textup{\textsc{WhileTN}}\\[1ex]
\frac{g>0\quad\mathsf{eval}(b,c)=\mathsf{tt}\quad J(B,c,g-1,\err(\lambda,c_1,h))}{J(W,c,g,\err(\lambda,c_1,h))}\;\textup{\textsc{WhileTE}}\\[1ex]
\frac{g>0\quad\mathsf{eval}(b,c)\notin\mathbb B}{J(W,c,g,\err(\mathsf{rte},c,g))}\;\textup{\textsc{WhileErr}}.
\end{gather*}
For either call form $K$, write $B_m$ for the body of method $m$ in the successful-entry rules.
\begin{gather*}
\frac{g>0\quad\mathsf{check}_K(c)=\lambda\in\{\mathsf{rte},\mathsf{neg}\}}
{J(K,c,g,\err(\lambda,c,g))}\;\textup{\textsc{CallErr}}\\[1ex]
\frac{g>0\quad\mathsf{check}_K(c)=(m,c_m)\quad J(B_m,c_m,g-1,\ok((\sigma',\rho'),h))}
{J(K,(\sigma,\rho),g,\ok((\sigma',\rho),h))}\;\textup{\textsc{CallN}}\\[1ex]
\frac{g>0\quad\mathsf{check}_K(c)=(m,c_m)\quad J(B_m,c_m,g-1,\err(\lambda,c',h))}
{J(K,c,g,\err(\lambda,c',h))}\;\textup{\textsc{CallE}}.
\end{gather*}

\begin{lem}[Operational gas bound and local-domain preservation]
If a statement terminates normally, its remaining gas does not
exceed its initial gas, and its  variable domain is unchanged.
More precisely, if
$
J(S,(\sigma,\rho),g,\ok((\sigma',\rho'),h)),
$
then $h\le g$ and
$\operatorname{dom}(\rho')=\operatorname{dom}(\rho)$.
\end{lem}
\begin{proof}
We proceed by induction on the height of a   derivation $\pi$ of
$J(S,(\sigma,\rho),g,\ok((\sigma',\rho'),h))$.
The induction claim is quantified over all statements, initial configurations,
and gas budgets with normal conclusions. Thus the induction hypothesis
applies to every premise with a normal conclusion whose derivation has
strictly smaller height than $\pi$. We distinguish cases according to the
last rule of $\pi$.

\paragraph{Case 1: \textsc{Skip} or \textsc{WhileF}}
In either case, the conclusion has the form $J(S,c,g,\ok(c,g-1))$,
where $g>0$. Hence $h=g-1\leq g$ and $\rho'=\rho$, so
$\operatorname{dom}(\rho')=\operatorname{dom}(\rho)$.

\paragraph{Case 2: \textsc{Assign}.}
Here $S=a$, $g>0$, and $\mathsf{upd}_a(c)=c'$, where
$c=(\sigma,\rho)$ and $c'=(\sigma',\rho')$.
The conclusion gives $h=g-1\leq g$.
If $a$ is a variable assignment $x:=e$, Definition~3.2 gives
$x\in\operatorname{dom}(\rho)$ and $\rho'=\rho[x\mapsto v]$
for some $v\in\mathsf{Val}$. Since the update modifies an existing
binding rather than introducing a new one,
$\operatorname{dom}(\rho')=\operatorname{dom}(\rho)$.
If $a$ is a field assignment $\mathsf{this}.p:=e$, only the global
state is modified, so $\rho'=\rho$. Thus both claims hold.

\paragraph{Case 3: \textsc{SeqN}}
Here $S=S_1;S_2$. By inversion, there exist an intermediate
configuration $c_1=(\sigma_1,\rho_1)$ and a gas budget $k$ such that
the premises are $J(S_1,c,g,\ok(c_1,k))$ and
$J(S_2,c_1,k,\ok((\sigma',\rho'),h))$.
Both premise derivations have strictly smaller height than $\pi$.
The induction hypothesis for the first premise gives $k\leq g$ and
$\operatorname{dom}(\rho_1)=\operatorname{dom}(\rho)$.
The induction hypothesis for the second premise gives $h\leq k$ and
$\operatorname{dom}(\rho')=\operatorname{dom}(\rho_1)$.
Combining these results yields $h\leq k\leq g$ and
$\operatorname{dom}(\rho')=\operatorname{dom}(\rho)$.

\paragraph{Case 4: \textsc{If}.}
By inversion, $g>0$, $\mathsf{eval}(e,c)=b\in\mathbb B$, and the
selected branch has a premise $J(S_b,c,g-1,\ok((\sigma',\rho'),h))$.
Its derivation has strictly smaller height than $\pi$.
The induction hypothesis gives $h\leq g-1$ and
$\operatorname{dom}(\rho')=\operatorname{dom}(\rho)$, since the
branch is evaluated in the original configuration $c$.
Consequently, $h\leq g-1<g$, and the required   equality holds.

\paragraph{Case 5: \textsc{VarN}}
Here $S=\mathsf{var}\ x:=e\ \mathsf{in}\ B$.
By inversion, $g>0$ and there exists a configuration
$c_x=(\sigma,\rho_x)$ satisfying $\mathsf{fresh}_x(c,e,c_x)$.
By freshness, $x\notin\operatorname{dom}(\rho)$ and
$\rho_x=\rho[x\mapsto v]$ for some $v\in\mathsf{Val}$.
Hence $\operatorname{dom}(\rho_x)=\operatorname{dom}(\rho)\cup\{x\}$.

The body premise is $J(B,c_x,g-1,\ok((\sigma',\rho_B),h))$
for some variable environment $\rho_B$. Applying the induction
hypothesis to its strictly smaller derivation gives $h\leq g-1$ and
$\operatorname{dom}(\rho_B)=\operatorname{dom}(\rho_x)$.
By the conclusion of \textsc{VarN}, $\rho'=\rho_B\setminus\{x\}$.
Thus $\operatorname{dom}(\rho')=\operatorname{dom}(\rho_B)\setminus\{x\}$,
which equals $(\operatorname{dom}(\rho)\cup\{x\})\setminus\{x\}$.
Since $x\notin\operatorname{dom}(\rho)$, this is exactly
$\operatorname{dom}(\rho)$. Scope exit does not change the remaining
gas, so $h\leq g-1<g$.

\paragraph{Case 6: \textsc{WhileTN}}
Write $W=\mathsf{while}\ b\ \mathsf{do}\ B$.
By inversion, $g>0$, $\mathsf{eval}(b,c)=\mathsf{tt}$, and there
exist an intermediate configuration $c_1=(\sigma_1,\rho_1)$ and a
budget $k$ such that the premises are $J(B,c,g-1,\ok(c_1,k))$ and
$J(W,c_1,k,\ok((\sigma',\rho'),h))$.
Although the second premise involves the same loop as the conclusion,
its derivation has strictly smaller height than $\pi$. Thus the induction
hypothesis applies to both premises.
For the body premise it gives $k\leq g-1$ and
$\operatorname{dom}(\rho_1)=\operatorname{dom}(\rho)$;
for the continuation premise it gives $h\leq k$ and
$\operatorname{dom}(\rho')=\operatorname{dom}(\rho_1)$.
Consequently, $h\leq k\leq g-1<g$ and
$\operatorname{dom}(\rho')=\operatorname{dom}(\rho)$.

\paragraph{Case 7: \textsc{CallN}}
This case covers both ordinary calls and delegate calls. Let $S=K$.
By inversion, $g>0$, $\mathsf{check}_K(c)=(m,c_m)$, and the method
body premise is $J(B_m,c_m,g-1,\ok((\sigma',\rho_m'),h))$
for some variable environment $\rho_m'$.
The induction hypothesis for the strictly smaller body derivation gives
$h\leq g-1$, hence $h\leq g$.
For local-domain preservation, \textsc{CallN} discards the final
callee environment $\rho_m'$ and restores the original caller
environment $\rho$. Thus the conclusion is
$J(K,(\sigma,\rho),g,\ok((\sigma',\rho),h))$, and $\rho'=\rho$.
In particular, $\operatorname{dom}(\rho')=\operatorname{dom}(\rho)$,
irrespective of the environment constructed by the checked entry operation.

\end{proof}

\begin{thm}[Finite-gas totality, determinacy, and gas preservation]
\label{thm:operational-totality}
 For every  
statement $S$, configuration $c$, and $g\in\mathbb N$, there exists
exactly one   outcome $o\in R^{DC}$ such that
$J(S,c,g,o)$. If $o=\ok(c',h)$ or $o=\err(\lambda,c',h)$,
then $h\le g$.
\end{thm}

\begin{proof}
For a concrete outcome $o$, write $\mathsf{gas}(o)$ for its remaining
 gas, whether $o$ is normal or exceptional. We prove existence,
 uniqueness, and the gas bound simultaneously by well-founded induction
 on $(g,|S|)$, ordered lexicographically with gas as the first component.
 Here $|S|$ is the finite syntax-tree size of $S$.
 The induction claim at $(g,k)$ is that, for every statement $S$ of size
 $k$ and every $c\in C^{DC}$, there is a finite derivation of
 $J(S,c,g,o)$ for some $o\in R^{DC}$ with $\mathsf{gas}(o)\le g$,
 and every derivation of $J(S,c,g,o')$ satisfies $o'=o$.
 The induction hypothesis is available for all strictly smaller pairs
 and all admissible configurations. The lexicographic order on
 $\mathbb N^2$ is well-founded.

If $g=0$, \textsc{Zero} constructs a derivation with outcome
$\err(\mathsf{oog},c,0)$. Every other rule requires positive gas,
so inversion of any competing derivation forces the same outcome.
Its remaining gas is zero. Henceforth assume $g>0$ and distinguish
cases according to the syntax of $S$.

\paragraph{Case 1: $S=\mathsf{skip}$ or $S=\mathsf{throw}$.}
The rules \textsc{Skip} and \textsc{Throw}, respectively, construct
axiom derivations with outcomes $\ok(c,g-1)$ and
$\err(\mathsf{pge},c,g)$. In each case the syntax and positive gas
force the indicated rule to be the last rule of any derivation.
Thus the outcome is unique and its remaining gas is at most $g$.

\paragraph{Case 2: $S=a$, an assignment.}
By Definition~3.2, $\mathsf{upd}_a$ is a partial function on admissible
configurations. If $\mathsf{upd}_a(c)\uparrow$, \textsc{AssignErr}
constructs the outcome $\err(\mathsf{rte},c,g)$. The side condition
of \textsc{Assign} cannot hold, so this is the only possible outcome.
Otherwise there is a unique $c'\in C^{DC}$ with
$\mathsf{upd}_a(c)=c'$. Rule \textsc{Assign} constructs the outcome
$\ok(c',g-1)$. Inversion excludes \textsc{AssignErr}, and the
functionality of the update fixes $c'$ in every competing derivation.
In both alternatives the remaining gas is at most $g$.

\paragraph{Case 3: $S=S_1;S_2$.}
Since $|S_1|<|S|$, the induction hypothesis at $(g,|S_1|)$ supplies
 a finite derivation of $J(S_1,c,g,o_1)$, where $o_1$ is unique and
 $\mathsf{gas}(o_1)\le g$.
If $o_1=\err(\lambda,c_1,h_1)$, applying \textsc{SeqE} to this derivation
constructs a finite derivation of $J(S,c,g,o_1)$. Any competing
sequence derivation must have a first execution premise with input
$(S_1,c,g)$. Its outcome is $o_1$ by the induction hypothesis.
Since $o_1$ is exceptional, only \textsc{SeqE} can apply, and the
conclusion is uniquely determined with remaining gas $h_1\le g$.

If $o_1=\ok(c_1,h_1)$, then $h_1\le g$. Since $|S_2|<|S|$,
we have $(h_1,|S_2|)<(g,|S|)$ even when $h_1=g$.
The induction hypothesis therefore supplies a finite derivation of
$J(S_2,c_1,h_1,o_2)$ with unique outcome $o_2$ and
$\mathsf{gas}(o_2)\le h_1$. Applying \textsc{SeqN} to the two
finite derivations establishes $J(S,c,g,o_2)$.
In any competing derivation, the first premise must again yield $o_1$,
so \textsc{SeqN} is forced and the second premise has exactly the
input $(S_2,c_1,h_1)$. Its outcome is $o_2$ by the second application
of the induction hypothesis. Thus the composite outcome is unique,
and $\mathsf{gas}(o_2)\le h_1\le g$, regardless of whether $o_2$
is normal or exceptional.

\paragraph{Case 4: $S=\mathsf{if}\ e\ \mathsf{then}\ S_t\ \mathsf{else}\ S_f$.}
Expression evaluation uniquely determines $\mathsf{eval}(e,c)$.
If this value does not belong to $\mathbb B$, \textsc{IfErr}
constructs the unique outcome $\err(\mathsf{rte},c,g)$, since the
Boolean side condition of \textsc{If} fails.
Otherwise the Boolean value selects a unique branch $S_b$.
Since $(g-1,|S_b|)<(g,|S|)$, the induction hypothesis gives a finite
 derivation of $J(S_b,c,g-1,o_b)$ with unique outcome $o_b$ and
 $\mathsf{gas}(o_b)\le g-1$. Rule \textsc{If} extends this derivation
 to one of $J(S,c,g,o_b)$. Inversion of any competing derivation
 forces the same Boolean value, the same branch, and the same premise
 input. The induction hypothesis fixes its outcome to $o_b$.
 Consequently the conditional outcome is unique and its gas is at most $g$.

\paragraph{Case 5: $S=\mathsf{var}\ x:=e\ \mathsf{in}\ B$.}
The freshness test and deterministic expression evaluation determine
whether there exists a configuration $c_x$ satisfying
$\mathsf{fresh}_x(c,e,c_x)$. If none exists, \textsc{VarErr}
constructs $\err(\mathsf{rte},c,g)$. Both \textsc{VarN} and
\textsc{VarE} require successful entry, so inversion establishes
uniqueness. The remaining gas is $g$.

Otherwise the entry configuration $c_x$ is unique: writing
$c=(\sigma,\rho)$, it is obtained by extending $\rho$ with the
uniquely evaluated value of $e$ at the fresh variable $x$.
Since $(g-1,|B|)<(g,|S|)$, the induction hypothesis supplies a finite
derivation of $J(B,c_x,g-1,o_B)$ with unique outcome $o_B$ and
$\mathsf{gas}(o_B)\le g-1$.
If $o_B=\ok((\sigma',\rho'),h)$, rule \textsc{VarN} constructs
$\ok((\sigma',\rho'\setminus\{x\}),h)$ as the declaration outcome.
If $o_B$ is exceptional, \textsc{VarE} propagates it unchanged.
In either case the constructed derivation is finite. Any competing
derivation must use the same entry configuration and, by the induction
hypothesis, the same body outcome. Its normal or exceptional form
forces exactly one of \textsc{VarN} and \textsc{VarE}.
The resulting outcome is therefore unique. Neither scope exit nor
exception propagation changes the remaining gas, which is at most $g-1$.

\paragraph{Case 6: $S=W=\mathsf{while}\ b\ \mathsf{do}\ B$.}
Deterministic guard evaluation distinguishes three mutually exclusive
cases. If the guard is non-Boolean, \textsc{WhileErr} constructs
$\err(\mathsf{rte},c,g)$. If it is false, \textsc{WhileF} constructs
$\ok(c,g-1)$. In both cases inversion forces the indicated rule,
so existence, uniqueness, and the gas bound follow immediately.

Suppose the guard is true. Since $(g-1,|B|)<(g,|W|)$, the induction
hypothesis supplies a finite derivation of $J(B,c,g-1,o_B)$ with
unique outcome $o_B$ and $\mathsf{gas}(o_B)\le g-1$.
If $o_B$ is exceptional, \textsc{WhileTE} constructs a finite
loop derivation with that same outcome. Any competing loop derivation
must evaluate the same body at $(c,g-1)$, so its body outcome is
$o_B$ by the induction hypothesis. Hence only \textsc{WhileTE}
can apply, and the remaining gas is at most $g-1$.

If $o_B=\ok(c_1,h_1)$, the gas bound supplied by the induction
hypothesis gives $h_1\le g-1<g$. Consequently
$(h_1,|W|)<(g,|W|)$, despite the unchanged syntax of the loop.
The induction hypothesis at this smaller pair supplies a finite
derivation of $J(W,c_1,h_1,o_W)$ with unique outcome $o_W$ and
$\mathsf{gas}(o_W)\le h_1$. Rule \textsc{WhileTN} combines the body
and continuation derivations into a finite derivation of
$J(W,c,g,o_W)$. Inversion of any competing derivation first fixes
the true guard and then, by the body induction hypothesis, the
normal outcome $\ok(c_1,h_1)$. Thus \textsc{WhileTN} is forced,
and the continuation has the same input $(W,c_1,h_1)$.
The continuation induction hypothesis fixes its outcome to $o_W$.
This proves uniqueness, and $\mathsf{gas}(o_W)\le h_1\le g-1<g$.

\paragraph{Case 7: $S=K$, an ordinary or delegate call.}
Write $c=(\sigma,\rho)$. The checked entry operation is total and
deterministic. If $\mathsf{check}_K(c)=\lambda\in\{\mathsf{rte},\mathsf{neg}\}$,
\textsc{CallErr} constructs the outcome $\err(\lambda,c,g)$.
Inversion excludes both successful-entry rules and fixes the error
label, proving uniqueness and the gas bound.

Otherwise $\mathsf{check}_K(c)=(m,c_m)$ uniquely determines the method
identifier and entry configuration. The method table fixes the body
$B_m$. Since $(g-1,|B_m|)<(g,|K|)$ independently of the size of $B_m$,
the induction hypothesis applies even to recursive or mutually
recursive calls. It supplies a finite derivation of
$J(B_m,c_m,g-1,o_m)$ with unique outcome $o_m$ and
$\mathsf{gas}(o_m)\le g-1$.
If $o_m=\ok((\sigma',\rho'),h)$, \textsc{CallN} constructs the
outcome $\ok((\sigma',\rho),h)$ by restoring the caller environment.
If $o_m$ is exceptional, \textsc{CallE} propagates it unchanged.
Any competing call derivation must use the same checked entry and
method body. Its body premise has the same input and hence the same
outcome by the induction hypothesis. The form of that outcome fixes
the last rule, and restoration or propagation uniquely determines
the conclusion. Both operations preserve the body's remaining gas,
which is at most $g-1$.

\end{proof}

\subsection{Bounded-call correspondence and adequacy}

Let $\pi$ be a finite derivation of an operational judgement
$
T\vdash\langle S,c,g\rangle\Downarrow o.
$
We define the \emph{call depth} of $\pi$, denoted by
$\mathsf{cd}(\pi)$, to measure the maximum nesting depth of
method invocations occurring in the execution represented
by $\pi$.  
Formally, we define $\mathsf{cd}(\pi)$ by structural recursion
on the finite derivation tree $\pi$ as follows.
\begin{itemize}
    \item If the last inference of $\pi$ is an axiom, including
    the zero-gas rule and the rules for failed method entry,
    then
    $
    \mathsf{cd}(\pi)=0.
   $

    \item If the last inference of $\pi$ is an instance of
    \textup{\textsc{CallN}} or \textup{\textsc{CallE}},
    and $\pi_m$ is the subderivation of its method-body
    evaluation premise, then
  $
    \mathsf{cd}(\pi)=1+\mathsf{cd}(\pi_m).
 $

    \item For every other inference rule, let
    $\pi_1,\ldots,\pi_k$ be the immediate subderivations
    corresponding to its operational evaluation premises.
    Define
    $
    \mathsf{cd}(\pi)
    =\max_{1\leq i\leq k}\mathsf{cd}(\pi_i),
   $
    with the convention that $\max\varnothing=0$.
\end{itemize}

\begin{thm}[Bounded-call correspondence]
For every $n\ge0$, statement $S$, configuration $c$, gas $g$ and
  result $o\in R^{DC}$,
$
\den S_{\eta_n}(c,g)=o\ \Longleftrightarrow\ 
\exists \pi\;[\pi:J(S,c,g,o)\ \land\ \mathsf{cd}(\pi)\le n].
$
Moreover, for each method $m$ and $r_M\in R_M^{DC}$, $\eta_{n+1}(m)(c,g)=r_M$ iff there exists a finite derivation of
$B_m$ at $(c,g)$ with call depth at most $n$ whose result projects to
$r_M$.
\end{thm}

 \begin{proof}
Define the two induction predicates by
\[
\begin{aligned}
P_n(S):\quad
&\forall c\in C^{DC}\;\forall g\in G\;
 \forall o\in R^{DC},\\
&\den S_{\eta_n}(c,g)=o
 \Longleftrightarrow
 \exists \pi\,[\pi:J(S,c,g,o)\land\mathsf{cd}(\pi)\le n],\\
Q_{n+1}(m):\quad
&\forall c\in C^{DC}\;\forall g\in G\;
 \forall r_M\in R_M^{DC},\\
&\eta_{n+1}(m)(c,g)=r_M
 \Longleftrightarrow\\
&\exists o\in R^{DC}\;\exists \pi\,
 [\pi:J(B_m,c,g,o)
 \land\mathsf{cd}(\pi)\le n
 \land\project(o)=r_M].
\end{aligned}
\]
Notice that both predicates quantify only over concrete
outcomes. We prove by induction on $n$ that $P_n(S)$
holds for every statement $S$ and that $Q_{n+1}(m)$
holds for every method identifier $m$.

Fix $n\geq 0$. If $n>0$, the outer induction
hypothesis gives $P_{n-1}(S)$ for every statement $S$
and $Q_n(m)$ for every method identifier $m$.
If $n=0$, no outer induction hypothesis is available,
but $\eta_0=\bot_E$ by definition.

We first establish $P_n(S)$ for every statement $S$
by structural induction on $S$. In the while case,
we additionally employ strong induction on the initial
gas budget. Once the statement part has been established,
we derive $Q_{n+1}(m)$ directly from the definition
of the method environment functional $\mathcal F$.

Fix arbitrary $c\in C^{DC}$, $g\in G$, and
$o\in R^{DC}$. If $g=0$, the overriding denotational
clause gives $\den S_{\eta_n}(c,0)=\err(\mathsf{oog},c,0)$.
On the operational side, the zero-gas rule derives
exactly the same outcome and has call depth zero.
Since all other operational rules require positive gas,
this is the only possible operational outcome at zero gas.
Hence the required equivalence holds for every statement
when $g=0$. In the following cases, assume $g>0$.

\medskip
\noindent
\textbf{Case 1: $S=\mathsf{skip}$ or
$S=\mathsf{throw}$.}
For $\mathsf{skip}$, the denotational semantics gives
$\den S_{\eta_n}(c,g)=\ok(c,g-1)$.
The corresponding operational axiom derives
$J(S,c,g,\ok(c,g-1))$ and has call depth zero.
Conversely, inversion of any operational derivation
of $\mathsf{skip}$ at positive gas forces its outcome
to be $\ok(c,g-1)$.

Similarly, for $\mathsf{throw}$, the denotational
semantics gives $\err(\mathsf{pge},c,g)$.
The corresponding operational axiom derives precisely
this outcome and has call depth zero.
Conversely, inversion forces every operational
derivation of $\mathsf{throw}$ at positive gas to
have this outcome. Thus $P_n(S)$ holds in both cases.

\medskip
\noindent
\textbf{Case 2: $S=a$, where $a$ is an assignment.}
Suppose first that $\mathsf{upd}_a(c)\downarrow$.
Since $\mathsf{upd}_a$ is a partial function,
there exists a unique configuration $c'$ such that
$\mathsf{upd}_a(c)=c'$.
The denotational semantics therefore gives
$\den a_{\eta_n}(c,g)=\ok(c',g-1)$.
The successful assignment rule constructs an
operational derivation with the same outcome.
Since this rule is an axiom, the resulting derivation
has call depth zero.

Conversely, if $\pi$ is an operational derivation
of the assignment at $(c,g)$, the definedness of
$\mathsf{upd}_a(c)$ excludes the exceptional assignment
rule. Inversion of the successful assignment rule
then forces its outcome to be $\ok(c',g-1)$.

Suppose instead that $\mathsf{upd}_a(c)\uparrow$.
The denotational semantics gives
$\den a_{\eta_n}(c,g)=\err(\mathsf{rte},c,g)$,
and the exceptional assignment rule derives exactly
this outcome with call depth zero.
Conversely, undefinedness of $\mathsf{upd}_a(c)$
excludes the successful assignment rule, so every
operational derivation must have the same exceptional
outcome. This proves $P_n(a)$.

\medskip
\noindent
\textbf{Case 3: $S=S_1;S_2$.}
The structural induction hypotheses give $P_n(S_1)$
and $P_n(S_2)$.

\emph{Forward direction.}
Suppose that $\den S_{\eta_n}(c,g)=o$.
By the definition of strict sequencing,
$\den{S_1}_{\eta_n}(c,g)$ cannot be $\bot$,
since otherwise the denotation of the sequence
would also be $\bot$. We distinguish two cases
according to the outcome of $S_1$.

If $\den{S_1}_{\eta_n}(c,g)=\err(\lambda,c_1,h)$,
then strict sequencing propagates this exception
unchanged, so $o=\err(\lambda,c_1,h)$.
By $P_n(S_1)$, there exists a derivation $\pi_1$ of
$J(S_1,c,g,o)$ satisfying $\mathsf{cd}(\pi_1)\le n$.
Applying \textup{\textsc{SeqE}} to $\pi_1$ constructs
a derivation $\pi$ of $J(S,c,g,o)$.
Since this inference does not introduce a method
entry, $\mathsf{cd}(\pi)=\mathsf{cd}(\pi_1)\le n$.

If $\den{S_1}_{\eta_n}(c,g)=\ok(c_1,h)$,
then the sequencing clause gives
$\den{S_2}_{\eta_n}(c_1,h)=o$.
Applying $P_n(S_1)$ and $P_n(S_2)$ yields
derivations $\pi_1$ and $\pi_2$ of
$J(S_1,c,g,\ok(c_1,h))$ and $J(S_2,c_1,h,o)$,
respectively, with $\mathsf{cd}(\pi_1)\le n$
and $\mathsf{cd}(\pi_2)\le n$.
Applying \textup{\textsc{SeqN}} constructs a
derivation $\pi$ of $J(S,c,g,o)$.
By the definition of call depth,
$\mathsf{cd}(\pi)=
\max\{\mathsf{cd}(\pi_1),\mathsf{cd}(\pi_2)\}\le n$.

\emph{Backward direction.}
Suppose that $\pi$ is a derivation of $J(S,c,g,o)$
with $\mathsf{cd}(\pi)\le n$.
Since $g>0$, its last rule is either
\textup{\textsc{SeqE}} or \textup{\textsc{SeqN}}.

If the last rule is \textup{\textsc{SeqE}},
inversion supplies a derivation $\pi_1$ of
$J(S_1,c,g,o)$, where $o$ is exceptional.
Moreover, $\mathsf{cd}(\pi_1)=\mathsf{cd}(\pi)\le n$.
By $P_n(S_1)$, we obtain
$\den{S_1}_{\eta_n}(c,g)=o$.
Strict sequencing propagates this exceptional
outcome, yielding $\den S_{\eta_n}(c,g)=o$.

If the last rule is \textup{\textsc{SeqN}},
inversion supplies an intermediate configuration
$c_1$, a remaining budget $h$, and derivations
$\pi_1$ and $\pi_2$ of
$J(S_1,c,g,\ok(c_1,h))$ and $J(S_2,c_1,h,o)$,
respectively.
Since $\mathsf{cd}(\pi)$ is the maximum of the
two premise depths, both are at most $n$.
The structural induction hypotheses therefore give
$\den{S_1}_{\eta_n}(c,g)=\ok(c_1,h)$ and
$\den{S_2}_{\eta_n}(c_1,h)=o$.
By the sequencing clause, $\den S_{\eta_n}(c,g)=o$.
This proves $P_n(S_1;S_2)$.

\medskip
\noindent
\textbf{Case 4:
$S=\mathsf{if}\ e\ \mathsf{then}\ S_t\
\mathsf{else}\ S_f$.}
The structural induction hypotheses give $P_n(S_t)$
and $P_n(S_f)$.

If the guard does not evaluate to a Boolean value,
the denotational semantics returns
$\err(\mathsf{rte},c,g)$.
The corresponding operational error rule derives
exactly this outcome with call depth zero.
Conversely, the failed guard excludes both
successful branch rules, so inversion forces
the same exceptional outcome.

Suppose that the guard evaluates to a Boolean
value, and let $S_i$, where $i\in\{t,f\}$,
be the uniquely selected branch.

\emph{Forward direction.}
If $\den S_{\eta_n}(c,g)=o$, the conditional
clause gives $\den{S_i}_{\eta_n}(c,g-1)=o$.
By $P_n(S_i)$, there exists a derivation $\pi_i$
of $J(S_i,c,g-1,o)$ with $\mathsf{cd}(\pi_i)\le n$.
Applying the corresponding conditional rule
constructs a derivation $\pi$ of $J(S,c,g,o)$.
The conditional inference does not increase call
depth, so $\mathsf{cd}(\pi)=\mathsf{cd}(\pi_i)\le n$.

\emph{Backward direction.}
Suppose that $\pi$ derives $J(S,c,g,o)$ and
$\mathsf{cd}(\pi)\le n$.
Since guard evaluation is deterministic, inversion
forces the rule corresponding to the selected
branch $S_i$.
Its premise derivation $\pi_i$ derives
$J(S_i,c,g-1,o)$ and satisfies
$\mathsf{cd}(\pi_i)=\mathsf{cd}(\pi)\le n$.
Applying $P_n(S_i)$ yields
$\den{S_i}_{\eta_n}(c,g-1)=o$.
The conditional clause then gives
$\den S_{\eta_n}(c,g)=o$.
Thus $P_n(S)$ holds.

\medskip
\noindent
\textbf{Case 5:
$S=\mathsf{var}\ z:=e\ \mathsf{in}\ B$.}
The structural induction hypothesis gives $P_n(B)$.
Write $c=(\sigma,\rho)$.

If $z\in\operatorname{dom}(\rho)$ or expression
evaluation returns $\mathsf{rte}$, the declaration
entry fails. Both semantics then produce
$\err(\mathsf{rte},c,g)$.
The operational error rule has call depth zero,
and inversion excludes all successful declaration
rules. Hence the required equivalence holds.

Otherwise, let $\mathsf{eval}(e,c)=v\in\mathsf{Val}$
and $c_z=(\sigma,\rho[z\mapsto v])$.
The entry configuration $c_z$ is uniquely determined,
and both semantics evaluate the body at $(c_z,g-1)$.

\emph{Forward direction.}
Suppose that $\den S_{\eta_n}(c,g)=o$.
By the declaration clause,
$o=\mathsf{exit}_z(\den B_{\eta_n}(c_z,g-1))$.
Since $\mathsf{exit}_z$ is strict and $o$ is
concrete, the body outcome
$r=\den B_{\eta_n}(c_z,g-1)$ is also concrete.
By $P_n(B)$, there exists a derivation $\pi_B$
of $J(B,c_z,g-1,r)$ satisfying
$\mathsf{cd}(\pi_B)\le n$.

If $r=\ok((\sigma',\rho'),h)$, then
$o=\ok((\sigma',\rho'\setminus\{z\}),h)$.
Applying \textup{\textsc{VarN}} to $\pi_B$
constructs an operational derivation $\pi$ with
exactly this outcome.
If $r=\err(\lambda,c',h)$, then $o=r$,
and \textup{\textsc{VarE}} constructs a derivation
$\pi$ propagating this exception unchanged.
In either case, $\mathsf{cd}(\pi)=
\mathsf{cd}(\pi_B)\le n$.

\emph{Backward direction.}
Suppose that $\pi$ derives $J(S,c,g,o)$ with
$\mathsf{cd}(\pi)\le n$.
Since the declaration entry succeeds, its last
rule is either \textup{\textsc{VarN}} or
\textup{\textsc{VarE}}.
Inversion supplies a concrete body outcome $r$
and a derivation $\pi_B$ of $J(B,c_z,g-1,r)$
such that $o=\mathsf{exit}_z(r)$.
Moreover, $\mathsf{cd}(\pi_B)=\mathsf{cd}(\pi)\le n$.
By $P_n(B)$, we have
$\den B_{\eta_n}(c_z,g-1)=r$.
Consequently, the declaration clause yields
$\den S_{\eta_n}(c,g)=\mathsf{exit}_z(r)=o$.
This proves $P_n(S)$.

\medskip
\noindent
\textbf{Case 6:
$S=W=\mathsf{while}\ b\ \mathsf{do}\ B$.}
The structural induction hypothesis gives $P_n(B)$,
uniformly over all configurations and gas budgets.

To establish $P_n(W)$, we employ a subsidiary
strong induction on $g$. More precisely, at each
budget $g$, we establish the required equivalence
for every configuration $c$ and every concrete
outcome $o$.

The base case $g=0$ follows from the overriding
zero-gas clause and the corresponding operational
axiom, as established above.

Now let $g>0$ and assume that the required
equivalence holds for $W$ at every budget $k<g$,
uniformly over all configurations and concrete
outcomes.

If the guard does not evaluate to a Boolean value,
both semantics return $\err(\mathsf{rte},c,g)$.
If the guard evaluates to false, both semantics
return $\ok(c,g-1)$.
In either case, the corresponding operational rule
is an axiom and therefore has call depth zero.
Conversely, determinacy of guard evaluation and
inversion force the corresponding operational
outcome.

It remains to consider the case in which the
guard evaluates to true.

\emph{Forward direction.}
Suppose that $\den W_{\eta_n}(c,g)=o$.
By the while clause, the body outcome
$r=\den B_{\eta_n}(c,g-1)$ cannot be $\bot$,
since otherwise the loop outcome would be $\bot$.
We distinguish two cases according to $r$.

If $r=\err(\lambda,c_1,h)$, the while clause
propagates the exception unchanged, so $o=r$.
By $P_n(B)$, there exists a derivation $\pi_B$
of $J(B,c,g-1,r)$ satisfying
$\mathsf{cd}(\pi_B)\le n$.
Applying \textup{\textsc{WhileTE}} to $\pi_B$
constructs a derivation $\pi$ of $J(W,c,g,o)$.
Since this inference does not introduce a method
entry, $\mathsf{cd}(\pi)=\mathsf{cd}(\pi_B)\le n$.

Suppose instead that $r=\ok(c_1,h)$.
By Lemma~\ref{lem:gasbound}, applied to the
body denotation under the gas-bounded environment
$\eta_n$, we have $h\le g-1<g$.
The while clause gives
$\den W_{\eta_n}(c_1,h)=o$.

Applying the structural induction hypothesis
$P_n(B)$ yields a derivation $\pi_B$ of
$J(B,c,g-1,\ok(c_1,h))$ satisfying
$\mathsf{cd}(\pi_B)\le n$.
Since $h<g$, the subsidiary strong induction
hypothesis applies to the continuation of the loop
at $(c_1,h)$.
It yields a derivation $\pi_W$ of $J(W,c_1,h,o)$
with $\mathsf{cd}(\pi_W)\le n$.

Applying \textup{\textsc{WhileTN}} to $\pi_B$
and $\pi_W$ constructs a derivation $\pi$ of
$J(W,c,g,o)$.
By the definition of call depth,
$\mathsf{cd}(\pi)=
\max\{\mathsf{cd}(\pi_B),\mathsf{cd}(\pi_W)\}\le n$.

\emph{Backward direction.}
Suppose that $\pi$ derives $J(W,c,g,o)$ and
$\mathsf{cd}(\pi)\le n$.
Since the guard evaluates to true, its last rule
must be either \textup{\textsc{WhileTE}} or
\textup{\textsc{WhileTN}}.

If the last rule is \textup{\textsc{WhileTE}},
inversion supplies a derivation $\pi_B$ of
$J(B,c,g-1,o)$, where $o$ is exceptional.
Since $\mathsf{cd}(\pi_B)=\mathsf{cd}(\pi)\le n$,
the structural induction hypothesis gives
$\den B_{\eta_n}(c,g-1)=o$.
The while clause propagates this exception,
yielding $\den W_{\eta_n}(c,g)=o$.

If the last rule is \textup{\textsc{WhileTN}},
inversion supplies an intermediate configuration
$c_1$, a gas budget $h$, and derivations $\pi_B$
and $\pi_W$ of $J(B,c,g-1,\ok(c_1,h))$
and $J(W,c_1,h,o)$, respectively.
By the definition of call depth, both premise
depths are at most $n$.

Applying $P_n(B)$ to $\pi_B$ yields
$\den B_{\eta_n}(c,g-1)=\ok(c_1,h)$.
By Lemma~\ref{lem:gasbound}, we obtain
$h\le g-1<g$.
Thus the subsidiary strong induction hypothesis
is applicable to $\pi_W$ and gives
$\den W_{\eta_n}(c_1,h)=o$.
By the while clause, we conclude that
$\den W_{\eta_n}(c,g)=o$.

This establishes the required equivalence at
budget $g$. By strong induction on gas, it holds
at every budget, proving $P_n(W)$.
Notice that the argument uses the structural
induction hypothesis only for the body $B$,
and the subsidiary induction hypothesis only
for the same loop at a strictly smaller budget.

\medskip
\noindent
\textbf{Case 7: $S=K$, where $K$ is a method call.}
This case covers both ordinary calls and delegate
calls. Write $c=(\sigma,\rho)$.

If $\mathsf{check}_K(c)=\lambda$ for some
$\lambda\in\{\mathsf{rte},\mathsf{neg}\}$,
the denotational semantics gives
$\den K_{\eta_n}(c,g)=\err(\lambda,c,g)$.
The corresponding operational error rule derives
exactly this outcome with call depth zero.
Conversely, the failed entry check excludes both
successful-entry call rules, so inversion forces
the same exceptional outcome.

Suppose now that $\mathsf{check}_K(c)=(m,c_m)$.
By the call clause, the denotational outcome is
$\den K_{\eta_n}(c,g)=
\mathsf{restore}_\rho(\eta_n(m)(c_m,g-1))$.

\emph{Subcase 7.1: $n=0$.}
Since $\eta_0=\bot_E$, we have
$\eta_0(m)(c_m,g-1)=\bot$.
By strictness of $\mathsf{restore}_\rho$,
$\den K_{\eta_0}(c,g)=\bot$.
Hence the denotational equality in $P_0(K)$
is false for every concrete outcome $o$.

On the operational side, any derivation of the
call must end with either \textup{\textsc{CallN}}
or \textup{\textsc{CallE}}, because the entry
check succeeds.
If $\pi_B$ is its method-body subderivation, then
$\mathsf{cd}(\pi)=1+\mathsf{cd}(\pi_B)\ge 1$.
Thus no operational derivation of the call can
have call depth at most zero.
Both sides of the required equivalence are
therefore false, establishing $P_0(K)$.

\emph{Subcase 7.2: $n>0$.}
The outer induction hypothesis gives $Q_n(m)$
for every method identifier $m$.
In particular, $Q_n(m)$ relates the method
approximation $\eta_n(m)$ to operational
derivations of $B_m$ with call depth at most $n-1$.

\emph{Forward direction.}
Suppose that $\den K_{\eta_n}(c,g)=o$.
Let $r_M=\eta_n(m)(c_m,g-1)$.
Since $o$ is concrete and the restoration
operation is strict, $r_M\ne\bot$.
By $Q_n(m)$, there exist a concrete statement
outcome $r$ and a derivation $\pi_B$ of
$J(B_m,c_m,g-1,r)$ such that
$\mathsf{cd}(\pi_B)\le n-1$ and
$\project(r)=r_M$.

If $r_M=\ok_M(\sigma',h)$, then the definition
of $\project$ implies that
$r=\ok((\sigma',\rho'),h)$ for some variable
environment $\rho'$.
By the definition of restoration,
$o=\ok((\sigma',\rho),h)$.
Applying \textup{\textsc{CallN}} to $\pi_B$
constructs a derivation $\pi$ of $J(K,c,g,o)$.

If $r_M=\err(\lambda,c',h)$, then the definition
of $\project$ implies that
$r=\err(\lambda,c',h)$.
Restoration leaves this exception unchanged,
so $o=r$.
Applying \textup{\textsc{CallE}} to $\pi_B$
constructs a derivation $\pi$ of $J(K,c,g,o)$.

In either case, the successful method entry
increases the call depth by exactly one.
Consequently, $\mathsf{cd}(\pi)=
1+\mathsf{cd}(\pi_B)\le 1+(n-1)=n$.

\emph{Backward direction.}
Suppose that $\pi$ derives $J(K,c,g,o)$ and
$\mathsf{cd}(\pi)\le n$.
Since the entry check succeeds, its last rule
is either \textup{\textsc{CallN}} or
\textup{\textsc{CallE}}.
Inversion supplies a concrete body outcome $r$
and a derivation $\pi_B$ of $J(B_m,c_m,g-1,r)$.
By the definition of call depth,
$\mathsf{cd}(\pi_B)=\mathsf{cd}(\pi)-1\le n-1$.

Let $r_M=\project(r)$.
Since projection maps concrete statement outcomes
to concrete method outcomes, $r_M\ne\bot$.
Applying the outer induction hypothesis $Q_n(m)$
to the body derivation yields
$\eta_n(m)(c_m,g-1)=r_M$.

If the last rule is \textup{\textsc{CallN}},
then $r=\ok((\sigma',\rho'),h)$ for some
$\sigma'$, $\rho'$, and $h$, and the conclusion
outcome is $o=\ok((\sigma',\rho),h)$.
Hence $r_M=\ok_M(\sigma',h)$ and
$\mathsf{restore}_\rho(r_M)=o$.

If the last rule is \textup{\textsc{CallE}},
then $r=\err(\lambda,c',h)$ and $o=r$.
In this case, $r_M=r$ and
$\mathsf{restore}_\rho(r_M)=o$.

In either case, the denotational call clause
gives $\den K_{\eta_n}(c,g)=
\mathsf{restore}_\rho(r_M)=o$.

This proves $P_n(K)$.
Notice that the call case relies only on the
method correspondence at the preceding
approximation level, namely $Q_n(m)$,
rather than on the statement correspondence
currently being established at level $n$.
Thus the argument remains valid for recursive
and mutually recursive method calls.

\medskip
All statement constructors have now been considered.
By structural induction, $P_n(S)$ holds for
every statement $S$.

It remains to establish $Q_{n+1}(m)$ for every
method identifier $m$.
Fix arbitrary $m$, $c\in C^{DC}$, $g\in G$,
and $r_M\in R_M^{DC}$.
By the definitions of the finite approximations
and the method environment functional,
$\eta_{n+1}(m)(c,g)=
\project(\den{B_m}_{\eta_n}(c,g))$.

\emph{Forward direction.}
Suppose that $\eta_{n+1}(m)(c,g)=r_M$.
Since $r_M$ is concrete and $\project$ is strict,
the statement outcome
$o=\den{B_m}_{\eta_n}(c,g)$ must be concrete.
Moreover, $\project(o)=r_M$.
By the statement correspondence $P_n(B_m)$,
which has already been established at the
current approximation level, there exists a
derivation $\pi$ of $J(B_m,c,g,o)$ satisfying
$\mathsf{cd}(\pi)\le n$.
Thus the required operational witness exists.

\emph{Backward direction.}
Suppose that there exist a concrete statement
outcome $o$ and a derivation $\pi$ of
$J(B_m,c,g,o)$ such that $\mathsf{cd}(\pi)\le n$
and $\project(o)=r_M$.
By $P_n(B_m)$, we obtain
$\den{B_m}_{\eta_n}(c,g)=o$.
Consequently, the defining equation for
$\eta_{n+1}$ gives
$\eta_{n+1}(m)(c,g)=\project(o)=r_M$.

This proves $Q_{n+1}(m)$.
The argument does not require $\project$ to be
injective: it requires only the existence of
a concrete body outcome with the prescribed
projection.

We have therefore established both $P_n(S)$
for every statement $S$ and $Q_{n+1}(m)$
for every method identifier $m$.
By induction on $n$, both properties hold at
every approximation level, completing the proof.
\end{proof}

\begin{thm}[Operational adequacy]
For every statement $S$, configuration $c$, budget $g$, and concrete
$o\in R^{DC}$,
$
\den S_{\eta^*}(c,g)=o\quad\Longleftrightarrow\quad
T\vdash\langle S,c,g\rangle\Downarrow o.
$
\end{thm}
\begin{proof}
Fix $S,c,g$ and a concrete outcome $o$. Put
$r_n=\den S_{\eta_n}(c,g)$. Scott continuity gives
$\den S_{\eta^*}(c,g)=\bigsqcup_{n\ge0}r_n$, where $(r_n)$ is ascending.
If this supremum equals $o$, not all $r_n$ can be bottom. For any
nonbottom $r_k$, the inequality $r_k\sqsubseteq o$ and flatness imply
$r_k=o$. Conversely, if $r_k=o$, then $o\sqsubseteq\bigsqcup_n r_n$;
maximality of the concrete element $o$ forces equality.
Thus bounded-call correspondence yields the chain of equivalences
\begin{align*}
\den S_{\eta^*}(c,g)=o
&\iff \exists n\in\mathbb N\;[r_n=o]\ \iff \exists n\in\mathbb N\;\exists \pi\;
[\pi:J(S,c,g,o)\land\mathsf{cd}(\pi)\le n]\\
&\iff T\vdash\langle S,c,g\rangle\Downarrow o.
\end{align*}
For the last equivalence, a finite derivation has a natural-number
call depth, so one may take $n=\mathsf{cd}(\pi)$.

\end{proof}

 \begin{thm}[No bottom at finite gas]
\label{cor:no-bottom-finite-gas}
For every statement $S$, configuration $c$, and gas budget $g$,
$\den S_{\eta^*}(c,g)\ne\bot$.
\end{thm}
\begin{proof}
Theorem~\ref{thm:operational-totality} gives a concrete big-step
outcome; operational adequacy identifies it with the denotation.
\end{proof}

Theorem~\ref{cor:no-bottom-finite-gas} excludes divergence in the gas-bounded semantics, even for unrestricted loops and recursive calls, but does not guarantee normal termination. Thus gas-bounded validity requires total correctness with respect to the permitted normal and exceptional outcomes.

\section{Hoare logic}\label{sec:grhl}

Hoare logic relates preconditions to postconditions of program executions \cite{hoare1969axiomatic}. It has been applied to deterministic \cite{hoare1969axiomatic,Winskel93}, nondeterministic \cite{Dijkstra75,Apt84}, recursive \cite{Hoare71,AptBO09,SunLi26}, probabilistic \cite{Hartog02,rand2015vphl,SunSBLC25}, and quantum programs \cite{Ying11,Unruh19,DengF22,Sun26QHL}; see \cite{apt2019fifty} for a survey. We develop a gas-aware Hoare logic for normal and exceptional outcomes of TinySol relative to a fixed deployment $DC$.

\subsection{Assertion language}

For notational convenience, we write
$T$ for $T^{DC}$ and $\eta^*$ for the
least-fixed-point method environment
associated with $DC$.
We also fix a many-sorted first-order
assertion language $\mathcal A$ and its
  interpretation $\mathfrak A_{T}$.

\begin{defi}[Assertion sorts and their domains]\label{def:assertion-sorts}
The sorts of $\mathcal A$ are
\[
\mathsf{Nat},\quad
\mathsf{Gas},\quad
\mathsf{Val},\quad
\mathsf{Addr},\quad
\mathsf{Var},\quad
\mathsf{Field},\quad
\mathsf{State},\quad
\mathsf{LocEnv},\quad
\mathsf{Conf},\quad
\mathsf{Label}.
\]

\noindent
For each sort $\mathsf{s}$ of $\mathcal A$,
let $D_{\mathsf{s}}$ denote its domain in the
  structure $\mathfrak A_T$.
Using the semantic domains defined in the
preceding sections, we put
$ 
D_{\mathsf{Nat}}     = \mathbb N,\ 
D_{\mathsf{Gas}}     = G,\ 
D_{\mathsf{Val}}    = \mathsf{Val},\ 
D_{\mathsf{Addr}}    = \mathsf{ANames},\ 
D_{\mathsf{Var}}     = \mathsf{VNames}\cup\mathsf{MVar},\ 
D_{\mathsf{Field}}   = \mathsf{FNames}\cup\{\mathsf{balance}\},\ 
D_{\mathsf{State}}   = \Sigma^{DC},\ 
D_{\mathsf{LocEnv}}  = \mathsf{Env}_V,\ 
D_{\mathsf{Conf}}    = C^{DC},\ 
D_{\mathsf{Label}}   = \{\mathsf{rte},\mathsf{neg},
  \mathsf{oog},\mathsf{pge}\}.
$ 

\end{defi}

The signature contains equality at every sort, the usual logical connectives and sorted quantifiers, and the nonlogical symbols specified below. For each element of the sorts $\mathsf{Var}$, $\mathsf{Field}$, $\mathsf{Addr}$ and $\mathsf{Val}$, it contains a distinct constant of that sort, interpreted as that element. We use the same notation for an element and its constant when the sort is clear. The signature is fixed for the deployment, not for an individual triple.

\smallskip
\noindent
\emph{Arithmetic symbols.}
The natural-number sort carries the constants
$0,1$, addition, multiplication, and order:
$
0,1:\mathsf{Nat},\ 
+,\times:\mathsf{Nat}^2\to\mathsf{Nat},
\  <,\leq\ \subseteq\mathsf{Nat}^2.
$
The gas sort has its own $0,1,+,\times,<,\leq$ and the binary function symbol
$\dot{-}:\mathsf{Gas}^2\to\mathsf{Gas}$, together with
a conversion function
$
\mathsf{gasToNat}:\mathsf{Gas}\to\mathsf{Nat}.
$
These symbols have their usual interpretations on $\mathbb N$; $\mathsf{gasToNat}$ is the identity between the two copies of $\mathbb N$. Numerals abbreviate sums of $1$ in the appropriate sort. Gas subtraction is truncated: $a\mathbin{\dot{-}}b=\max\{a-b,0\}$; we write $g-1$ for $g\mathbin{\dot{-}}1$. For integer-valued data, the signature includes $\mathsf{IntVal}(v)$, $\mathsf{IntLe}(v,w)$ and $\mathsf{IntAdd}(v,w,r)$ on $\mathsf{Val}$, interpreted respectively as membership in the integer summand, integer order and the graph of integer addition, false on ill-typed arguments. The functions $\mathsf{addrVal}:\mathsf{Addr}\to\mathsf{Val}$ and $\mathsf{gasVal}:\mathsf{Gas}\to\mathsf{Val}$ embed addresses and nonnegative integers into   $\mathsf{Val}$.

\smallskip
\noindent
\emph{Configuration symbols.}
The language contains
\[
\begin{aligned}
\mathsf{mkConf}
  &: \mathsf{State}\times\mathsf{LocEnv}
       \to\mathsf{Conf},\\
\mathsf{global}
  &: \mathsf{Conf}\to\mathsf{State},\\
\mathsf{local}
  &: \mathsf{Conf}\to\mathsf{LocEnv}.
\end{aligned}
\]
They are interpreted by
$
\mathsf{mkConf}(\sigma,\rho) =(\sigma,\rho),\ 
\mathsf{global}(\sigma,\rho) =\sigma,\ 
\mathsf{local}(\sigma,\rho) =\rho.
$
The language also contains the four constants
$
\mathsf{rte},\mathsf{neg},
\mathsf{oog},\mathsf{pge}:\mathsf{Label}.
$

\smallskip
\noindent
\emph{State-access relations.}
We use the predicates
\[
\begin{aligned}
\mathsf{Local}
  &\subseteq
  \mathsf{Conf}\times\mathsf{Var}
                  \times\mathsf{Val},\\
\mathsf{FieldVal}
  &\subseteq
  \mathsf{State}\times\mathsf{Addr}
       \times\mathsf{Field}\times\mathsf{Val},\\
\mathsf{Bound}
  &\subseteq\mathsf{Conf}\times\mathsf{Var}.
\end{aligned}
\]
Their interpretations are
\[
\begin{aligned}
\mathsf{Local}(c,z,v)
  &\iff \mathsf{local}(c)(z)\downarrow\ \land\ \mathsf{local}(c)(z)=v,\\
\mathsf{FieldVal}(\sigma,X,p,v)
  &\iff \sigma(X)(p)\downarrow\ \land\ \sigma(X)(p)=v,\\
\mathsf{Bound}(c,z)
  &\iff z\in\operatorname{dom}(\mathsf{local}(c)).
\end{aligned}
\]

\smallskip
\noindent
\emph{Rule predicates and coding.} The signature includes the following families of predicates (indexed independently by assignments $a$, expressions $e$, ordinary variable names $z$, calls $K$ and method identifiers $m\in\mathsf{MI}^{DC}$): $\mathsf{Upd}_a$, $\mathsf{Enter}_{z,e}$, $\mathsf{Remove}_z$ and $\mathsf{CallEnter}_K^m$ of type $\mathsf{Conf}^2$, $T_e,F_e,U_e$ of type $\mathsf{Conf}$, and $\mathsf{CallFail}_K$ of type $\mathsf{Conf}\times\mathsf{Label}$. Their interpretations are given in Section~5.2. This possibly infinite family is fixed over all syntax; indices are metasyntactic, not logical variables. The exact outcome relations are not primitive symbols. When the effectiveness assumptions of Section~2.1 hold, we additionally include a function $\mathsf{code}_{\mathsf{s}}:\mathsf{s}\to\mathsf{Nat}$ for each sort, interpreted by a fixed injective coding with decidable image (the identity for $\mathsf{Nat}$ and $\mathsf{Gas}$), using canonical finite-map and tuple encodings for compound domains. In either setting the signature is fixed before forming assertions.

\smallskip
\noindent
\emph{Formulas and satisfaction.}
Terms and formulas are formed by the usual
many-sorted first-order formation rules; $\top$ abbreviates $0=0$ at sort $\mathsf{Nat}$.
An assertion is any well-sorted
$\mathcal A$-formula.  We adopt the usual precedence convention for logical
connectives: $\neg$ binds more tightly than $\land$,
which binds more tightly than $\lor$, which in turn
binds more tightly than $\to$.

 \subsubsection{Precondition  and postcondition}

Reserve three distinguished logical variables $\kappa$, $\gamma$, and $\ell$ of sorts
$\mathsf{Conf}$, $\mathsf{Gas}$, and $\mathsf{Label}$, respectively.
A precondition $P$ is a  
formula of $\mathcal A$ with $\ell\notin\operatorname{FV}(P)$.
The distinguished variables $\kappa$ and $\gamma$,
when occurring free in $P$, represent the
initial configuration and the initial gas
budget, respectively. 
For any terms $t$ and $u$ of sorts
$\mathsf{Conf}$ and $\mathsf{Gas}$, respectively,
we write $P(t,u)$ for the formula obtained
from $P$ by the simultaneous capture-avoiding
substitution of $t$ for $\kappa$ and $u$ for $\gamma$. Put
$
(c,g)\models_\nu P \iff \mathfrak A_T,\nu[\kappa\mapsto c,\gamma\mapsto g]\models P.
$
Equivalently, the extension of a precondition at a fixed valuation is the set
$
 [P]_\nu=\{(c,g)\in C^{DC}\times G:(c,g)\models_\nu P\}.
$
A postcondition is a pair $\mathcal Q=(Q_N,Q_E)$,
where $Q_N $ and $Q_E $ are
formulas of $\mathcal A$ with $\ell\notin\operatorname{FV}(Q_N)$.
The variable $\ell$ is reserved for exceptional outcomes.
The additional logical parameters of $P$ are its free variables other than $\kappa,\gamma$; those of $\mathcal Q$ form the set
$\Gamma_{\mathcal Q}=(\operatorname{FV}(Q_N)\cup\operatorname{FV}(Q_E))\setminus\{\kappa,\gamma,\ell\}$.
Intuitively, $Q_N$ is the \emph{normal postcondition},
which specifies the properties that must hold when
the execution of a statement terminates normally.
In this formula, $\kappa$ represents the final configuration
and $\gamma$ represents the remaining gas budget. 
By contrast, $Q_E$ is the \emph{exceptional postcondition},
which specifies the properties that must hold when
the execution of a statement terminates exceptionally.
In this formula, $\ell$ represents the exception label
indicating the reason for exceptional termination,
$\kappa$ represents the configuration at the point of failure,
and $\gamma$ represents the remaining gas budget at that point.
Thus, the pair $\mathcal Q=(Q_N,Q_E)$ allows us to
specify different requirements for normal and exceptional
outcomes.
For terms $t,u,r$ of sorts $\mathsf{Conf},\mathsf{Gas},\mathsf{Label}$, respectively, $Q_N(t,u)$ and $Q_E(r,t,u)$ denote simultaneous capture-avoiding substitutions for the corresponding distinguished variables.

Write $\mathsf{Post}$ for the set of postcondition pairs just defined. For each valuation $\nu$,
define the satisfaction relation \(\models_\nu\subseteq R^{DC}_\bot\times\mathsf{Post}\) between
semantic outcomes and postconditions by
\[
\begin{aligned}
\ok(c,h)\models_\nu\mathcal Q
&\iff
\mathfrak A_T,\nu[\kappa\mapsto c,\gamma\mapsto h]
\models Q_N,\\
\err(\lambda,c,h)\models_\nu\mathcal Q
&\iff
\mathfrak A_T,
\nu[\ell\mapsto\lambda,\kappa\mapsto c,\gamma\mapsto h]
\models Q_E,\\
\bot&\not\models_\nu\mathcal Q.
\end{aligned}
\]

\begin{exa}[Postconditions]
Consider the following statement-level postconditions.

\begin{enumerate}
\item Let
$
\mathcal Q_1=(\top,\neg\top).
$
This postcondition accepts every normal outcome
and rejects every exceptional outcome. Thus
$
\ok(c,h)\models_\nu\mathcal Q_1,
\ 
\err(\lambda,c,h)\not\models_\nu\mathcal Q_1.
$

\item Let
$
\mathcal Q_2=(\gamma\geq 10,\neg\top).
$
This postcondition requires normal termination
with at least ten units of gas remaining. For
example,
$
\ok(c,12)\models_\nu\mathcal Q_2,
\ 
\ok(c,5)\not\models_\nu\mathcal Q_2.
$

\item Let $
\mathcal Q_3=(\gamma\geq 5,\ell=\mathsf{oog}).
$
This postcondition accepts either normal
termination with at least five units of gas
remaining or exceptional termination caused
by gas exhaustion. In particular,
$
\ok(c,7)\models_\nu\mathcal Q_3,
$ 
$
\err(\mathsf{oog},c,0)
\models_\nu\mathcal Q_3,
$
whereas
$
\err(\mathsf{rte},c,3)
\not\models_\nu\mathcal Q_3.
$
\end{enumerate}
\noindent
In all three cases, the bottom element
$\bot$ does not satisfy the postcondition pair. \hfill $\square$
\end{exa}

  \begin{defi}[Validity of Hoare triples]\label{def:validity}
A Hoare triple $\{P\}S\{\mathcal Q\}$ is valid, written as   $\models \{P\}S\{\mathcal Q\}$,  if for every valuation $\nu,$ and $c \in D_{\mathsf{Conf}} ,$ $g \in  D_{\mathsf{Gas}} $, $(c,g)\models_\nu P$ implies $\den S(c,g)\models_\nu\mathcal Q$.
\end{defi}

\subsection{Proof system}

We now present a proof system for gas-aware Hoare triples.
The rules are guided by the denotational semantics developed
in Section~3. Our proof
system explicitly accounts for both gas consumption and
exceptional termination. In particular, each rule must
ensure that normal outcomes satisfy the normal postcondition
$Q_N$, while exceptional outcomes satisfy the exceptional
postcondition $Q_E$. The remaining gas is treated as an
integral part of the execution outcome and is tracked
throughout the reasoning process.

\subsubsection*{Rules for primitive statements}
 Every statement is subject to the   zero-gas clause (Z). We therefore isolate its proof obligation before giving the individual rules. This obligation concerns the original configuration, since the zero-gas check takes place before any expression evaluation or state transformation.
Write $Z(P,\mathcal Q)$ for $ \forall c : \mathsf{Conf} \ ( P(c,0)\to Q_E(\mathsf{oog},c,0))$.  
Throughout the proof system, auxiliary logical variables in rule schemata are chosen pairwise distinct (unless explicitly shared), distinct from the distinguished variables, and fresh for the free parameters of all assertions in the rule instance. Newly introduced bound variables are likewise chosen fresh, with bound variables renamed as necessary.
Throughout this subsection, universal quantification
in the logical side conditions of inference rules
is left implicit for notational convenience.
For example, a side condition 
$
P(c,g)\wedge g>0\to Q_N(c,g-1)
$
is understood as
$
\forall c : \mathsf{Conf}\ \,\forall g :  \mathsf{Gas}\,
\bigl(P(c,g)\wedge g>0\to Q_N(c,g-1)\bigr).
$
The rules for primitive statements are as follows:

\[
\frac{\models Z(P,\mathcal Q)\qquad \models P(c,g)\land g>0\to Q_N(c,g-1)}{\vdash\{P\}\mathsf{skip}\{\mathcal Q\}}\ (\textsc{Skip})
\]
\[
\frac{\models Z(P,\mathcal Q)\qquad \models P(c,g)\land g>0\to Q_E(\mathsf{pge},c,g)}{\vdash\{P\}\mathsf{throw}\{\mathcal Q\}}\ (\textsc{Throw})
\]
\[
\frac{\begin{gathered}\models Z(P,\mathcal Q)\\
\models P(c,g)\land g>0\land\mathsf{Upd}_a(c,c')\to Q_N(c',g-1)\\
\models P(c,g)\land g>0\land\mathsf{Fail}_a(c)\to Q_E(\mathsf{rte},c,g)
\end{gathered}}{\vdash\{P\}a\{\mathcal Q\}}\ (\textsc{Assign})
\]
Here  
$\mathsf{Upd}_a$ is a binary predicate symbol
of type
$
\mathsf{Conf}\times\mathsf{Conf}
$
in   $\mathcal A$.
Its interpretation is
$
\mathsf{Upd}_a^{\mathfrak A_T}
=
\bigl\{
(c,c')\in C^{DC}\times C^{DC}
\mid
\mathsf{upd}_a(c)\text{ is defined and }
\mathsf{upd}_a(c)=c'
\bigr\}.
$
Furthermore, define the formula
$\mathsf{Fail}_a(c)$ by
$
\mathsf{Fail}_a(c)
:=
\neg\exists d  : \mathsf{Conf} \,\mathsf{Upd}_a(c,d),
$
where $d$ is a fresh variable.

\subsubsection*{Structural rules}
The structural rules are
\[
\frac{\vdash\{P\}S_1\{(R,Q_E)\}\qquad\vdash\{R\}S_2\{(Q_N,Q_E)\}}{\vdash\{P\}S_1;S_2\{\mathcal Q\}}\ (\textsc{Seq})
\]
\[
\frac{\models P\to P'\quad\vdash\{P'\}S\{(Q'_N,Q'_E)\}\quad\models Q'_N\to Q_N\quad\models Q'_E\to Q_E}{\vdash\{P\}S\{\mathcal Q\}}\ (\textsc{Consequence}).
\]
In Seq, the intermediate assertion $R$ describes only a normal result of the first component. An exceptional result bypasses the second component, which explains why the same exceptional postcondition is used in both premises. Consequence permits strengthening the precondition and weakening each of the two postconditions independently.

\subsubsection*{The rule for conditionals}
Consider a conditional statement of the form
$\mathsf{if}\ e\ \mathsf{then}\ S_1\
\mathsf{else}\ S_2$.
For the guard expression $e$, let
$T_e$, $F_e$, and $U_e$ be unary predicates
on configurations, with the following intended
interpretations:
\begin{itemize}
    \item $T_e(c)$ holds if and only if the
    evaluation of $e$ in $c$ 
    yields the Boolean value $\mathsf{tt}$;

    \item $F_e(c)$ holds if and only if the
    evaluation of $e$ in $c$ 
    yields the Boolean value $\mathsf{ff}$;

    \item $U_e(c)$ holds if and only if the
    evaluation of $e$ in $c$ fails or yields
    a non-Boolean value.
\end{itemize}
Given a precondition $P$ for the
conditional statement, we define the preconditions
$P_t$ and $P_f$ for the then-branch and the
else-branch, respectively, by
$
P_t(\kappa,\gamma) :=P(\kappa,\gamma+1)\land T_e(\kappa),\ 
P_f(\kappa,\gamma) :=P(\kappa,\gamma+1)\land F_e(\kappa).
$
The following is the derivation rule for a conditional statement:
\[
\frac{\begin{gathered}\models Z(P,\mathcal Q)\ \  \models P(c,g)\land g>0\land U_e(c)\to Q_E(\mathsf{rte},c,g)\ \  
\vdash\{P_t\}S_t\{\mathcal Q\}\ \ \vdash\{P_f\}S_f\{\mathcal Q\}
\end{gathered}}{\vdash\{P\}\mathsf{if}\ e\ \mathsf{then}\ S_t\ \mathsf{else}\ S_f\{\mathcal Q\}}\ (\textsc{If}).
\]

\subsubsection*{The rule for local declarations}
Consider a local-variable declaration of the form
$
\mathsf{var}\ z:=e\ \mathsf{in}\ B.
$
Let $\mathsf{Enter}_{z,e}$ be a binary predicate
on configurations describing successful entry
into the local scope.
Its interpretation is given by 
$
\mathsf{Enter}_{z,e}(c,d)
\ \Longleftrightarrow\ 
\mathsf{fresh}_z(c,e,d).
$
The failure of the checked-entry operation
is expressed by the predicate
$\mathsf{Fail}_{z,e}$, defined by
$
\mathsf{Fail}_{z,e}(c)
:=
\neg\exists d :  \mathsf{Conf} \,\mathsf{Enter}_{z,e}(c,d).
$
We also introduce a binary predicate
$\mathsf{Remove}_z$ on configurations to
describe the removal of the local binding
of $z$.
Its interpretation is the following: for configurations
$d=(\sigma,\rho)$ and $d'=(\sigma',\rho')$,
$
\mathsf{Remove}_z(d,d')
\ \Longleftrightarrow\ 
\sigma'=\sigma
\ \land\
\rho'=\rho\restriction
\bigl(\operatorname{dom}(\rho)\setminus\{z\}\bigr).
$ 
Given a precondition $P$ and a postcondition
pair $\mathcal Q=(Q_N,Q_E)$, we define the
precondition $P_z$ for the body $B$ by
$
P_z(\kappa,\gamma)
:=
\exists c : \mathsf{Conf}\,
\bigl(
P(c,\gamma+1)\land\mathsf{Enter}_{z,e}(c,\kappa)
\bigr).
$
The normal postcondition for the body $B$
is defined by
$
Q_z^N(\kappa,\gamma)
:=
\exists d' : \mathsf{Conf}\,
\bigl(
\mathsf{Remove}_z(\kappa,d')
\land Q_N(d',\gamma)
\bigr).
$
 The rule  is as follows: 
\[
\frac{\begin{gathered}\models Z(P,\mathcal Q)\ \ \   \models P(c,g)\land g>0\land\mathsf{Fail}_{z,e}(c)\to Q_E(\mathsf{rte},c,g)\ \ \ 
\vdash\{P_z\}B\{(Q_z^N,Q_E)\}
\end{gathered}}{\vdash\{P\}\mathsf{var}\ z:=e\ \mathsf{in}\ B\{\mathcal Q\}}\ (\textsc{Var}).
\]
 
\subsubsection*{The rule for loops}

  For $W=\mathsf{while}\ e\ \mathsf{do}\ B$, put $I_B(\kappa,\gamma)=I(\kappa,\gamma+1)\land T_e(\kappa)$. The loop rule is
\[
\frac{\begin{gathered}\models Z(I,\mathcal Q)\\
\models I(c,g)\land g>0\land U_e(c)\to Q_E(\mathsf{rte},c,g)\\
\models I(c,g)\land g>0\land F_e(c)\to Q_N(c,g-1)\\
\vdash\{I_B\}B\{(I,Q_E)\}
\end{gathered}}{\vdash\{I\}W\{\mathcal Q\}}\ (\textsc{While}).
\]
The invariant is an assertion about the configuration and gas immediately before a guard check. It must hold again at the next such point after a normal body execution. If the guard is false, the loop exits with one less unit of gas, so the normal exit obligation is stated at $g-1$. If the body raises an exception, no further guard check is performed; the body premise already requires the final exceptional postcondition.
The shifted precondition accounts for the gas consumed by the guard.

\subsubsection*{The rule for method calls}

For each $m\in \mathsf{MI}^{DC}$, define the exact outcome relations
\[
\begin{aligned}
N_m(u,j,\sigma ,h)&\iff\eta^*(m)(u,j)=\ok_M(\sigma ,h),\\
E_m(u,j,\lambda,d,h)&\iff\eta^*(m)(u,j)=\err(\lambda,d,h).
\end{aligned}
\]
When these relations are first-order definable, we also use $N_m$ and $E_m$ for their defining formulas. A method summary for $m$ is a pair of assertion formulas $R_m^N(u,j,s,h)$ and $R_m^E(u,j,\lambda,d,h)$, with free variables among the displayed, appropriately sorted arguments. The summary is \emph{sound} if, for all inputs and outcomes, every tuple in $N_m$ belongs to $R_m^N$ and every tuple in $E_m$ belongs to $R_m^E$, where the latter relations are interpreted in $\mathfrak A_T$. Summary applications denote simultaneous capture-avoiding substitution for the displayed arguments. Thus sound summaries may overapproximate the exact outcome relations. When the exact relations are expressible, these conditions are equivalently $\models N_m\to R_m^N$ and $\models E_m\to R_m^E$, with matching arguments and universal closure. Summary soundness is a semantic side condition, established independently of the call rule. When exact relations are definable, it can be discharged in the complete first-order theory.

For either call form $K$, interpret $\mathsf{CallFail}_K(c,\lambda)$ by $\mathsf{check}_K(c)=\lambda$ and $\mathsf{CallEnter}_K^m(c,u)$ by $\mathsf{check}_K(c)=(m,u)$. These are predicate interpretations, not formulas involving the semantic function $\mathsf{check}_K$. Define the restoration term by\[\mathsf{restoreConf}(c,\sigma')=\mathsf{mkConf}(\sigma',\mathsf{local}(c)).\]  Choose a sound summary pair for each method in the finite table. Define the following assertions, with the last two required separately for each method:
\[
\begin{aligned}
A_f&:\ P(c,g)\land g>0\land\mathsf{CallFail}_K(c,\lambda) \to Q_E(\lambda,c,g),\\
A_N^m&:\ P(c,g)\land g>0\land\mathsf{CallEnter}_K^m(c,u) \land R_m^N(u,g-1,\sigma',h) \to Q_N(\mathsf{restoreConf}(c,\sigma'),h),\\
A_E^m&:\  P(c,g)\land g>0\land\mathsf{CallEnter}_K^m(c,u) \land R_m^E(u,g-1,\lambda,d,h)  \to Q_E(\lambda,d,h).
\end{aligned}
\]
The rule is
\[
\frac{\models Z(P,\mathcal Q)\quad\models A_f\quad\{\models A_N^m,\ \models A_E^m\}_{m\in \mathsf{MI}^{DC}}}{\vdash\{P\}K\{\mathcal Q\}}\ (\textsc{Call-Summary}).
\]
The assertions distinguish a failed entry check from an exception raised after entering a method. In the former case the original configuration and gas are observed. In the latter case the method is evaluated with budget $g-1$, and its exceptional snapshot is propagated. The index $m$ identifies the code; $u$ determines its execution context. The rule permits reuse of independently established summaries without requiring exact method behaviour at each call site. If $N_m$ and $E_m$ are expressible, choosing $R_m^N=N_m$ and $R_m^E=E_m$ gives the special case \textsc{Call-Exact}. Recursive method behaviour is still treated semantically through the least fixed point: the calculus does not derive recursive summaries from method bodies. Relative completeness below uses the exact-summary instance and is conditional on expressibility of the exact outcome relations.

\subsection{Soundness}
\begin{thm}[Soundness]\label{thm:grhl-sound}
Every derivable triple is semantically valid.
\end{thm}
\begin{proof}
We proceed by induction on the height of the derivation of $\vdash\{P\}S\{\mathcal Q\}$. The induction hypothesis states that every immediate Hoare premise is semantically valid. Fix an arbitrary valuation $\nu$ and input $(c,g)$ satisfying $(c,g)\models_\nu P$. Thus $\mathfrak A_T,\nu[\kappa\mapsto c,\gamma\mapsto g]\models P$. All auxiliary logical variables introduced below are fresh for the assertions under consideration. We distinguish cases according to the last rule.

\paragraph{Primitive rules.}
For each of Skip, Throw and Assign, we first consider the case $g=0$. The premise $\models Z(P,\mathcal Q)$ implies $\mathfrak A_T,\nu[\kappa\mapsto c]\models P(\kappa,0)\to Q_E(\mathsf{oog},\kappa,0)$. By the assumption $(c,g)\models_\nu P$ and $g=0$, we have $(c,0)\models_\nu P$. This is equivalent to $\mathfrak A_T,\nu[\kappa\mapsto c,\gamma\mapsto 0]\models P$. By the substitution lemma, we obtain $\mathfrak A_T,\nu[\kappa\mapsto c]\models P(\kappa,0)$. Therefore, $\mathfrak A_T,\nu[\kappa\mapsto c]\models Q_E(\mathsf{oog},\kappa,0)$, which implies that $\mathfrak A_T,\nu[\ell\mapsto\mathsf{oog},\kappa\mapsto c,\gamma\mapsto 0]\models Q_E$. On the semantic side, equation~(Z) gives $\den S(c,0)=\err(\mathsf{oog},c,0)$. From $\den S(c,0)\models_\nu\mathcal Q\iff\err(\mathsf{oog},c,0)\models_\nu\mathcal Q\iff\mathfrak A_T,\nu[\ell\mapsto\mathsf{oog},\kappa\mapsto c,\gamma\mapsto 0]\models Q_E$, we obtain $\den S(c,0)\models_\nu\mathcal Q$. The same argument applies to every other rule containing a zero-gas obligation.

Suppose now that $g>0$. For Skip, the positive-gas premise implies $\mathfrak A_T,\nu[\kappa\mapsto c,\gamma\mapsto g]\models P(\kappa,\gamma)\land \gamma>0\to Q_N(\kappa,\gamma-1)$. Since $\mathfrak A_T,\nu[\kappa\mapsto c,\gamma\mapsto g]\models P$ and $g>0$, we obtain $\mathfrak A_T,\nu[\kappa\mapsto c,\gamma\mapsto g]\models Q_N(\kappa,\gamma-1)$. By the substitution lemma, $\mathfrak A_T,\nu[\kappa\mapsto c,\gamma\mapsto g-1]\models Q_N$. On the semantic side, $\den{\mathsf{skip}}(c,g)=\ok(c,g-1)$. Hence $\den{\mathsf{skip}}(c,g)\models_\nu\mathcal Q\iff\ok(c,g-1)\models_\nu\mathcal Q\iff\mathfrak A_T,\nu[\kappa\mapsto c,\gamma\mapsto g-1]\models Q_N$. Thus the conclusion holds.

For Throw, the premise implies $\mathfrak A_T,\nu[\kappa\mapsto c,\gamma\mapsto g]\models P(\kappa,\gamma)\land \gamma>0\to Q_E(\mathsf{pge},\kappa,\gamma)$. Since its antecedent holds, we obtain $\mathfrak A_T,\nu[\kappa\mapsto c,\gamma\mapsto g]\models Q_E(\mathsf{pge},\kappa,\gamma)$. By substitution, $\mathfrak A_T,\nu[\ell\mapsto\mathsf{pge},\kappa\mapsto c,\gamma\mapsto g]\models Q_E$. Since $\den{\mathsf{throw}}(c,g)=\err(\mathsf{pge},c,g)$, the definition of outcome satisfaction gives $\den{\mathsf{throw}}(c,g)\models_\nu\mathcal Q$.

For Assign, suppose first that $\mathsf{upd}_a(c)=d$. Let $w$ be a fresh variable of sort $\mathsf{Conf}$ and put $\mu=\nu[\kappa\mapsto c,\gamma\mapsto g,w\mapsto d]$. By the interpretation of $\mathsf{Upd}_a$, $\mathfrak A_T,\mu\models\mathsf{Upd}_a(\kappa,w)$. The normal-update premise implies $\mathfrak A_T,\mu\models P(\kappa,\gamma)\land \gamma>0\land\mathsf{Upd}_a(\kappa,w)\to Q_N(w,\gamma-1)$. Since $\mathfrak A_T,\mu\models P(\kappa,\gamma)\land \gamma>0\land\mathsf{Upd}_a(\kappa,w)$, we obtain $\mathfrak A_T,\mu\models Q_N(w,\gamma-1)$. By substitution and freshness of $w$, $\mathfrak A_T,\nu[\kappa\mapsto d,\gamma\mapsto g-1]\models Q_N$. Since $\den a(c,g)=\ok(d,g-1)$, we obtain $\den a(c,g)\models_\nu\mathcal Q$.

Suppose instead that $\mathsf{upd}_a(c)\uparrow$. For every $d\in C^{DC}$, $\mathfrak A_T,\nu[\kappa\mapsto c,w\mapsto d]\not\models\mathsf{Upd}_a(\kappa,w)$. Consequently, $\mathfrak A_T,\nu[\kappa\mapsto c]\models\neg\exists w:\mathsf{Conf}\,\mathsf{Upd}_a(\kappa,w)$, that is, $\mathfrak A_T,\nu[\kappa\mapsto c]\models\mathsf{Fail}_a(\kappa)$. The failed-update premise implies $\mathfrak A_T,\nu[\kappa\mapsto c,\gamma\mapsto g]\models P(\kappa,\gamma)\land \gamma>0\land\mathsf{Fail}_a(\kappa)\to Q_E(\mathsf{rte},\kappa,\gamma)$. Its antecedent holds, so $\mathfrak A_T,\nu[\kappa\mapsto c,\gamma\mapsto g]\models Q_E(\mathsf{rte},\kappa,\gamma)$. By substitution, $\mathfrak A_T,\nu[\ell\mapsto\mathsf{rte},\kappa\mapsto c,\gamma\mapsto g]\models Q_E$. Since $\den a(c,g)=\err(\mathsf{rte},c,g)$, we obtain $\den a(c,g)\models_\nu\mathcal Q$.

\paragraph{Seq.}
By the induction hypothesis for the first premise, $(c,g)\models_\nu P\Longrightarrow\den{S_1}(c,g)\models_\nu(R,Q_E)$. Put $o_1=\den{S_1}(c,g)$. Since $o_1\models_\nu(R,Q_E)$ and bottom satisfies no postcondition pair, $o_1\ne\bot$.

If $g=0$, equation~(Z) gives $\den{S_1}(c,0)=\err(\mathsf{oog},c,0)$ and $\den{S_1;S_2}(c,0)=\err(\mathsf{oog},c,0)$. Since $\err(\mathsf{oog},c,0)\models_\nu(R,Q_E)$, we have $\mathfrak A_T,\nu[\ell\mapsto\mathsf{oog},\kappa\mapsto c,\gamma\mapsto 0]\models Q_E$. Therefore $\err(\mathsf{oog},c,0)\models_\nu(Q_N,Q_E)$, and hence $\den{S_1;S_2}(c,0)\models_\nu\mathcal Q$.

Suppose $g>0$. If $o_1=\err(\lambda,d,h)$, then $o_1\models_\nu(R,Q_E)$ implies $\mathfrak A_T,\nu[\ell\mapsto\lambda,\kappa\mapsto d,\gamma\mapsto h]\models Q_E$. By strict sequencing, $\den{S_1;S_2}(c,g)=\err(\lambda,d,h)$. Thus $\den{S_1;S_2}(c,g)\models_\nu\mathcal Q\iff\err(\lambda,d,h)\models_\nu\mathcal Q\iff\mathfrak A_T,\nu[\ell\mapsto\lambda,\kappa\mapsto d,\gamma\mapsto h]\models Q_E$, and the last condition holds.

If $o_1=\ok(d,h)$, then $o_1\models_\nu(R,Q_E)$ implies $\mathfrak A_T,\nu[\kappa\mapsto d,\gamma\mapsto h]\models R$, that is, $(d,h)\models_\nu R$. By the induction hypothesis for the second premise, $(d,h)\models_\nu R\Longrightarrow\den{S_2}(d,h)\models_\nu\mathcal Q$. Hence $\den{S_2}(d,h)\models_\nu\mathcal Q$. Since $\den{S_1;S_2}(c,g)=\den{S_2}(d,h)$, the conclusion follows. This induction hypothesis applies also when $h=0$.

\paragraph{Consequence.}
The premise $\models P\to P'$ implies $\mathfrak A_T,\nu[\kappa\mapsto c,\gamma\mapsto g]\models P\to P'$. Since $\mathfrak A_T,\nu[\kappa\mapsto c,\gamma\mapsto g]\models P$, we obtain $\mathfrak A_T,\nu[\kappa\mapsto c,\gamma\mapsto g]\models P'$, that is, $(c,g)\models_\nu P'$. By the induction hypothesis, $o=\den S(c,g)\models_\nu(Q'_N,Q'_E)$, so $o\ne\bot$.

If $o=\ok(d,h)$, then $\mathfrak A_T,\nu[\kappa\mapsto d,\gamma\mapsto h]\models Q'_N$. The premise $\models Q'_N\to Q_N$ implies $\mathfrak A_T,\nu[\kappa\mapsto d,\gamma\mapsto h]\models Q'_N\to Q_N$. Therefore $\mathfrak A_T,\nu[\kappa\mapsto d,\gamma\mapsto h]\models Q_N$, and hence $o\models_\nu\mathcal Q$.

If $o=\err(\lambda,d,h)$, then $\mathfrak A_T,\nu[\ell\mapsto\lambda,\kappa\mapsto d,\gamma\mapsto h]\models Q'_E$. The premise $\models Q'_E\to Q_E$ implies $\mathfrak A_T,\nu[\ell\mapsto\lambda,\kappa\mapsto d,\gamma\mapsto h]\models Q'_E\to Q_E$. Therefore $\mathfrak A_T,\nu[\ell\mapsto\lambda,\kappa\mapsto d,\gamma\mapsto h]\models Q_E$, and hence $o\models_\nu\mathcal Q$.

\paragraph{If.}
Let $S=\mathsf{if}\ e\ \mathsf{then}\ S_t\ \mathsf{else}\ S_f$. If $g=0$, the conclusion follows by the zero-gas argument above. Suppose $g>0$.

If $\mathsf{eval}(e,c)\notin\mathbb B$, then $\mathfrak A_T,\nu[\kappa\mapsto c]\models U_e(\kappa)$. The invalid-guard premise implies $\mathfrak A_T,\nu[\kappa\mapsto c,\gamma\mapsto g]\models P(\kappa,\gamma)\land \gamma>0\land U_e(\kappa)\to Q_E(\mathsf{rte},\kappa,\gamma)$. Since its antecedent holds, $\mathfrak A_T,\nu[\kappa\mapsto c,\gamma\mapsto g]\models Q_E(\mathsf{rte},\kappa,\gamma)$. By substitution, $\mathfrak A_T,\nu[\ell\mapsto\mathsf{rte},\kappa\mapsto c,\gamma\mapsto g]\models Q_E$. Since $\den S(c,g)=\err(\mathsf{rte},c,g)$, the conclusion follows.

If $\mathsf{eval}(e,c)=\mathsf{tt}$, then $\mathfrak A_T,\nu[\kappa\mapsto c]\models T_e(\kappa)$. Since $\mathfrak A_T,\nu[\kappa\mapsto c,\gamma\mapsto g]\models P$, by substitution and $(g-1)+1=g$, we have $\mathfrak A_T,\nu[\kappa\mapsto c,\gamma\mapsto g-1]\models P(\kappa,\gamma+1)$. Consequently, $\mathfrak A_T,\nu[\kappa\mapsto c,\gamma\mapsto g-1]\models P(\kappa,\gamma+1)\land T_e(\kappa)$. By definition of $P_t$, this is equivalent to $\mathfrak A_T,\nu[\kappa\mapsto c,\gamma\mapsto g-1]\models P_t$, that is, $(c,g-1)\models_\nu P_t$. The induction hypothesis gives $\den{S_t}(c,g-1)\models_\nu\mathcal Q$. Since $\den S(c,g)=\den{S_t}(c,g-1)$, the conclusion follows.

If $\mathsf{eval}(e,c)=\mathsf{ff}$, then $\mathfrak A_T,\nu[\kappa\mapsto c]\models F_e(\kappa)$. As above, $\mathfrak A_T,\nu[\kappa\mapsto c,\gamma\mapsto g-1]\models P(\kappa,\gamma+1)\land F_e(\kappa)$. By definition of $P_f$, this is equivalent to $(c,g-1)\models_\nu P_f$. The induction hypothesis gives $\den{S_f}(c,g-1)\models_\nu\mathcal Q$. Since $\den S(c,g)=\den{S_f}(c,g-1)$, the conclusion follows.

\paragraph{Var.}
Let $V=\mathsf{var}\ z:=e\ \mathsf{in}\ B$. If $g=0$, the conclusion follows by the zero-gas argument above. Suppose $g>0$. If no configuration $d$ satisfies $\mathsf{fresh}_z(c,e,d)$, then for every $d\in C^{DC}$, $\mathfrak A_T,\nu[\kappa\mapsto c,w\mapsto d]\not\models\mathsf{Enter}_{z,e}(\kappa,w)$. Consequently, $\mathfrak A_T,\nu[\kappa\mapsto c]\models\neg\exists w:\mathsf{Conf}\,\mathsf{Enter}_{z,e}(\kappa,w)$, that is, $\mathfrak A_T,\nu[\kappa\mapsto c]\models\mathsf{Fail}_{z,e}(\kappa)$. The failed-entry premise implies $\mathfrak A_T,\nu[\kappa\mapsto c,\gamma\mapsto g]\models P(\kappa,\gamma)\land \gamma>0\land\mathsf{Fail}_{z,e}(\kappa)\to Q_E(\mathsf{rte},\kappa,\gamma)$. Since its antecedent holds, $\mathfrak A_T,\nu[\kappa\mapsto c,\gamma\mapsto g]\models Q_E(\mathsf{rte},\kappa,\gamma)$, and hence $\mathfrak A_T,\nu[\ell\mapsto\mathsf{rte},\kappa\mapsto c,\gamma\mapsto g]\models Q_E$. Since $\den V(c,g)=\err(\mathsf{rte},c,g)$, the conclusion follows.

Suppose instead that $\mathsf{fresh}_z(c,e,d)$ holds. By interpretation of the entry predicate, $\mathfrak A_T,\nu[w\mapsto c,\kappa\mapsto d]\models\mathsf{Enter}_{z,e}(w,\kappa)$. Put $\mu=\nu[w\mapsto c,\kappa\mapsto d,\gamma\mapsto g-1]$. Since $\mathfrak A_T,\nu[\kappa\mapsto c,\gamma\mapsto g]\models P$, by substitution and freshness of $w$, $\mathfrak A_T,\mu\models P(w,\gamma+1)$. Combining the two formulas gives $\mathfrak A_T,\mu\models P(w,\gamma+1)\land\mathsf{Enter}_{z,e}(w,\kappa)$. By existential introduction, $\mathfrak A_T,\nu[\kappa\mapsto d,\gamma\mapsto g-1]\models\exists w:\mathsf{Conf}\,(P(w,\gamma+1)\land\mathsf{Enter}_{z,e}(w,\kappa))$. By definition of $P_z$, this is equivalent to $(d,g-1)\models_\nu P_z$. The induction hypothesis gives $o_B=\den B(d,g-1)\models_\nu(Q_z^N,Q_E)$, so $o_B\ne\bot$.

If $o_B=\err(\lambda,d_1,h)$, then $\mathfrak A_T,\nu[\ell\mapsto\lambda,\kappa\mapsto d_1,\gamma\mapsto h]\models Q_E$. By the exceptional-outcome clause of $\mathsf{exit}_z$, $\den V(c,g)=\err(\lambda,d_1,h)$. Therefore $\den V(c,g)\models_\nu\mathcal Q$ iff $\err(\lambda,d_1,h)\models_\nu\mathcal Q$, which in turn holds iff $\mathfrak A_T,\nu[\ell\mapsto\lambda,\kappa\mapsto d_1,\gamma\mapsto h]\models Q_E$. The last condition holds.

If $o_B=\ok(d_1,h)$, then $\mathfrak A_T,\nu[\kappa\mapsto d_1,\gamma\mapsto h]\models Q_z^N$. By definition of $Q_z^N$, $\mathfrak A_T,\nu[\kappa\mapsto d_1,\gamma\mapsto h]\models\exists w:\mathsf{Conf}\,(\mathsf{Remove}_z(\kappa,w)\land Q_N(w,\gamma))$. Thus there exists $d_2\in C^{DC}$ such that $\mathfrak A_T,\nu[\kappa\mapsto d_1,\gamma\mapsto h,w\mapsto d_2]\models\mathsf{Remove}_z(\kappa,w)\land Q_N(w,\gamma)$. In particular, $\mathfrak A_T,\nu[\kappa\mapsto d_1,w\mapsto d_2]\models\mathsf{Remove}_z(\kappa,w)$ and $\mathfrak A_T,\nu[\kappa\mapsto d_1,\gamma\mapsto h,w\mapsto d_2]\models Q_N(w,\gamma)$. By substitution and freshness of $w$, the latter implies $\mathfrak A_T,\nu[\kappa\mapsto d_2,\gamma\mapsto h]\models Q_N$. Writing $d_1=(\sigma_1,\rho_1)$, the interpretation of $\mathsf{Remove}_z$ gives $d_2=(\sigma_1,\rho_1\restriction(\operatorname{dom}(\rho_1)\setminus\{z\}))$. Thus $\den V(c,g)=\ok(d_2,h)$ by the normal-outcome clause of $\mathsf{exit}_z$. Consequently $\den V(c,g)\models_\nu\mathcal Q\iff\ok(d_2,h)\models_\nu\mathcal Q\iff\mathfrak A_T,\nu[\kappa\mapsto d_2,\gamma\mapsto h]\models Q_N$, proving the conclusion.

\paragraph{While.}
Let $W=\mathsf{while}\ e\ \mathsf{do}\ B$. By the derivation induction hypothesis, for every $d\in C^{DC}$ and $h\in G$, $(d,h)\models_\nu I_B\Longrightarrow\den B(d,h)\models_\nu(I,Q_E)$. Keeping $\nu$ fixed, define
\[
H(n):\quad\forall d\in C^{DC},\ (d,n)\models_\nu I\Longrightarrow\den W(d,n)\models_\nu\mathcal Q.
\]
We establish $H(n)$ for every $n\in G$ by strong induction. For $n=0$, the premise $\models Z(I,\mathcal Q)$ and the zero-gas argument give $H(0)$.

Let $g>0$ and suppose $H(k)$ holds for every $k<g$. Fix an arbitrary $c$ satisfying $(c,g)\models_\nu I$, so $\mathfrak A_T,\nu[\kappa\mapsto c,\gamma\mapsto g]\models I$. If $\mathsf{eval}(e,c)\notin\mathbb B$, then $\mathfrak A_T,\nu[\kappa\mapsto c]\models U_e(\kappa)$. The invalid-guard premise implies $\mathfrak A_T,\nu[\kappa\mapsto c,\gamma\mapsto g]\models I(\kappa,\gamma)\land \gamma>0\land U_e(\kappa)\to Q_E(\mathsf{rte},\kappa,\gamma)$. Its antecedent holds, so $\mathfrak A_T,\nu[\kappa\mapsto c,\gamma\mapsto g]\models Q_E(\mathsf{rte},\kappa,\gamma)$. By substitution, $\mathfrak A_T,\nu[\ell\mapsto\mathsf{rte},\kappa\mapsto c,\gamma\mapsto g]\models Q_E$. Since $\den W(c,g)=\err(\mathsf{rte},c,g)$, we obtain $\den W(c,g)\models_\nu\mathcal Q$.

If $\mathsf{eval}(e,c)=\mathsf{ff}$, then $\mathfrak A_T,\nu[\kappa\mapsto c]\models F_e(\kappa)$. The exit premise implies $\mathfrak A_T,\nu[\kappa\mapsto c,\gamma\mapsto g]\models I(\kappa,\gamma)\land \gamma>0\land F_e(\kappa)\to Q_N(\kappa,\gamma-1)$. Since its antecedent holds, $\mathfrak A_T,\nu[\kappa\mapsto c,\gamma\mapsto g]\models Q_N(\kappa,\gamma-1)$. By substitution, $\mathfrak A_T,\nu[\kappa\mapsto c,\gamma\mapsto g-1]\models Q_N$. Since $\den W(c,g)=\ok(c,g-1)$, the conclusion follows.

Suppose $\mathsf{eval}(e,c)=\mathsf{tt}$. Then $\mathfrak A_T,\nu[\kappa\mapsto c]\models T_e(\kappa)$. Since $\mathfrak A_T,\nu[\kappa\mapsto c,\gamma\mapsto g]\models I$, by substitution and $(g-1)+1=g$, $\mathfrak A_T,\nu[\kappa\mapsto c,\gamma\mapsto g-1]\models I(\kappa,\gamma+1)$. Consequently, $\mathfrak A_T,\nu[\kappa\mapsto c,\gamma\mapsto g-1]\models I(\kappa,\gamma+1)\land T_e(\kappa)$. By definition of $I_B$, this is equivalent to $(c,g-1)\models_\nu I_B$. The derivation induction hypothesis gives $o_B=\den B(c,g-1)\models_\nu(I,Q_E)$, so $o_B\ne\bot$.

If $o_B=\err(\lambda,d,h)$, then $\mathfrak A_T,\nu[\ell\mapsto\lambda,\kappa\mapsto d,\gamma\mapsto h]\models Q_E$. By the exceptional-body clause, $\den W(c,g)=\err(\lambda,d,h)$. Hence $\den W(c,g)\models_\nu\mathcal Q\iff\err(\lambda,d,h)\models_\nu\mathcal Q\iff\mathfrak A_T,\nu[\ell\mapsto\lambda,\kappa\mapsto d,\gamma\mapsto h]\models Q_E$, and the last condition holds.

If $o_B=\ok(d,h)$, then $\mathfrak A_T,\nu[\kappa\mapsto d,\gamma\mapsto h]\models I$, that is, $(d,h)\models_\nu I$. Lemma~\ref{lem:gasbound} gives $h\le g-1<g$. Thus the subsidiary induction hypothesis $H(h)$ is available. Instantiating it at $d$ gives $(d,h)\models_\nu I\Longrightarrow\den W(d,h)\models_\nu\mathcal Q$. Since $(d,h)\models_\nu I$, we obtain $\den W(d,h)\models_\nu\mathcal Q$. By the normal-body clause, $\den W(c,g)=\den W(d,h)$, proving the conclusion. Since $c$ was arbitrary, $H(g)$ holds. Strong induction establishes $H(n)$ for all $n\in G$, proving validity of the loop conclusion.

\paragraph{Call-Summary.}
Let $K$ be either call form. If $g=0$, the conclusion follows by the zero-gas argument. Suppose $g>0$. If $\mathsf{check}_K(c)=\lambda\in\{\mathsf{rte},\mathsf{neg}\}$, then $\mathfrak A_T,\nu[\kappa\mapsto c,\ell\mapsto\lambda]\models\mathsf{CallFail}_K(\kappa,\ell)$. The premise $\models A_f$ implies $\mathfrak A_T,\nu[\kappa\mapsto c,\gamma\mapsto g,\ell\mapsto\lambda]\models P(\kappa,\gamma)\land \gamma>0\land\mathsf{CallFail}_K(\kappa,\ell)\to Q_E$. Since $(c,g)\models_\nu P$, $g>0$ and $\ell\notin\operatorname{FV}(P)$, its antecedent holds. Thus $\mathfrak A_T,\nu[\ell\mapsto\lambda,\kappa\mapsto c,\gamma\mapsto g]\models Q_E$. Since $\den K(c,g)=\err(\lambda,c,g)$, we obtain $\den K(c,g)\models_\nu\mathcal Q$.

Suppose instead that $\mathsf{check}_K(c)=(m,u)$. Let $w$ be fresh of sort $\mathsf{Conf}$. By interpretation of the entry predicate, $\mathfrak A_T,\nu[\kappa\mapsto c,w\mapsto u]\models\mathsf{CallEnter}_K^m(\kappa,w)$. Put $r=\eta^*(m)(u,g-1)$. Since $\mathcal F(\eta^*)=\eta^*$, $r=\mathsf{project}(\den{B_m}_{\eta^*}(u,g-1))$. By Theorem~\ref{cor:no-bottom-finite-gas}, the body denotation is not bottom, and projection preserves concreteness. Hence $r\ne\bot$.

If $r=\ok_M(\sigma',h)$, let $s,j$ be fresh variables of sorts $\mathsf{State}$ and $\mathsf{Gas}$, respectively. By soundness of the chosen summary, $\mathfrak A_T,\nu[w\mapsto u,\gamma\mapsto g,s\mapsto\sigma',j\mapsto h]\models R_m^N(w,\gamma-1,s,j)$. Put $\nu_N=\nu[\kappa\mapsto c,\gamma\mapsto g,w\mapsto u,s\mapsto\sigma',j\mapsto h]$. Since $m\in\mathsf{MI}^{DC}$, the rule supplies $\models A_N^m$. Instantiating this premise gives
\[
\begin{aligned}
\mathfrak A_T,\nu_N\models\;&P(\kappa,\gamma)\land \gamma>0\land\mathsf{CallEnter}_K^m(\kappa,w) \land R_m^N(w,\gamma-1,s,j)\\ &\to Q_N(\mathsf{restoreConf}(\kappa,s),j).
\end{aligned}
\]
Since $(c,g)\models_\nu P$, $g>0$, $\mathsf{check}_K(c)=(m,u)$ and $\eta^*(m)(u,g-1)=\ok_M(\sigma',h)$, the antecedent holds under $\nu_N$. Consequently, $\mathfrak A_T,\nu_N\models Q_N(\mathsf{restoreConf}(\kappa,s),j)$. Let $d=\mathsf{restoreConf}(c,\sigma')$. By substitution and freshness of $w,s,j$, $\mathfrak A_T,\nu[\kappa\mapsto d,\gamma\mapsto h]\models Q_N$. Writing $c=(\sigma,\rho)$, the interpretation of $\mathsf{restoreConf}$ gives $d=(\sigma',\rho)$. By (CALL) and (RESTORE), $\den K(c,g)=\restore_\rho(\ok_M(\sigma',h))=\ok(d,h)$. Thus $\den K(c,g)\models_\nu\mathcal Q\iff\ok(d,h)\models_\nu\mathcal Q\iff\mathfrak A_T,\nu[\kappa\mapsto d,\gamma\mapsto h]\models Q_N$, proving the conclusion.

If $r=\err(\lambda,d,h)$, let $q,j$ be fresh variables of sorts $\mathsf{Conf}$ and $\mathsf{Gas}$, respectively. By soundness of the chosen summary, $\mathfrak A_T,\nu[w\mapsto u,\gamma\mapsto g,\ell\mapsto\lambda,q\mapsto d,j\mapsto h]\models R_m^E(w,\gamma-1,\ell,q,j)$. Put $\nu_E=\nu[\kappa\mapsto c,\gamma\mapsto g,w\mapsto u,\ell\mapsto\lambda,q\mapsto d,j\mapsto h]$. The premise $\models A_E^m$ implies
\[
\begin{aligned}
\mathfrak A_T,\nu_E\models\;&P(\kappa,\gamma)\land \gamma>0\land\mathsf{CallEnter}_K^m(\kappa,w) \land R_m^E(w,\gamma-1,\ell,q,j)\to Q_E(\ell,q,j).
\end{aligned}
\]
Since $(c,g)\models_\nu P$, $g>0$, $\mathsf{check}_K(c)=(m,u)$ and $\eta^*(m)(u,g-1)=\err(\lambda,d,h)$, the antecedent holds under $\nu_E$. Consequently, $\mathfrak A_T,\nu_E\models Q_E(\ell,q,j)$. By substitution and freshness of $w,q,j$, $\mathfrak A_T,\nu[\ell\mapsto\lambda,\kappa\mapsto d,\gamma\mapsto h]\models Q_E$. Writing $c=(\sigma,\rho)$, equations (CALL) and (RESTORE) give $\den K(c,g)=\restore_\rho(\err(\lambda,d,h))=\err(\lambda,d,h)$. Thus $\den K(c,g)\models_\nu\mathcal Q\iff\err(\lambda,d,h)\models_\nu\mathcal Q\iff\mathfrak A_T,\nu[\ell\mapsto\lambda,\kappa\mapsto d,\gamma\mapsto h]\models Q_E$, proving the conclusion.

All inference rules have been considered. In each case, $(c,g)\models_\nu P$ implies $\den S(c,g)\models_\nu\mathcal Q$. Since $\nu,c,g$ were arbitrary, the conclusion is semantically valid. By induction on derivation height, every derivable triple is semantically valid.
\end{proof}

\subsection{Relative completeness}

The semantic weakest precondition of $S$
with respect to $\mathcal Q$ is the predicate
on   configurations and gas budgets
defined by
\[\operatorname{wp}_S(\mathcal Q)(c,g;\nu)
\iff
\llbracket S\rrbracket (c,g)
\models_\nu\mathcal Q.
\tag{WP}
\]
 
\noindent
The definition above is semantic:
$\operatorname{wp}_S(\mathcal Q)$ is a
predicate on $C^{DC}\times G$, parameterized
by $\nu$, rather than necessarily a formula
of the assertion language $\mathcal A$.
When this predicate is definable in
$\mathcal A$, we use the same notation
$\operatorname{wp}_S(\mathcal Q)$ for a
formula expressing it in the fixed
structure $\mathfrak A_T$.

\begin{lem}[Weakest-precondition derivability]\label{lem:grhl-wp}
Assume that all weakest preconditions, the exact method outcome relations, and the auxiliary relations used in the rules are first-order definable in the fixed assertion structure. Definability of weakest preconditions is understood uniformly in all additional logical parameters: a single formula must represent the semantic predicate for every valuation of those parameters, with free variables contained in $\{\kappa,\gamma\}\cup\Gamma_{\mathcal Q}$, where $\Gamma_{\mathcal Q}$ consists of the additional parameters of $\mathcal Q$. Relative to its complete first-order theory, every triple $ \{\operatorname{wp}_S(\mathcal Q)\}S\{\mathcal Q\}$ has a finite derivation.
\end{lem}

\begin{proof}
For each statement $S$, let $\mathcal D(S)$ be
the assertion that, for every well-formed
postcondition pair $\mathcal Q$ and every formula
$P$ uniformly representing
$\operatorname{wp}_S(\mathcal Q)$ under the
stated free-variable convention, the triple
$\vdash\{P\}S\{\mathcal Q\}$ has a finite derivation.
We establish $\mathcal D(S)$ by structural
induction on $S$.

Fix a postcondition   $\mathcal Q=(Q_N,Q_E)$
and a uniformly defining formula $P$ for
$\operatorname{wp}_S(\mathcal Q)$.
By the definition of the semantic weakest
precondition and its uniform definability,
for every valuation $\nu$, every configuration
$c\in C^{DC}$ and every gas budget $g\in G$,
we have
\begin{equation}\label{eq:wp-derivability-characterization}
\begin{aligned}
\mathfrak A_T,\nu[\kappa\mapsto c,\gamma\mapsto g]\models P
&\iff (c,g)\models_\nu P \iff \den S(c,g)\models_\nu\mathcal Q.
\end{aligned}
\end{equation}
Throughout the proof, $\nu$ denotes an arbitrary
valuation of the logical parameters.
All auxiliary logical variables introduced
below are fresh for the assertions under
consideration.

To establish a logical premise of an inference
rule, we prove that its antecedent implies its
consequent under every valuation of its free
variables. The universal closure of the
resulting implication therefore belongs to
the complete first-order theory of
$\mathfrak A_T$.

We first establish the zero-gas obligation,
which is common to all statements.
Let $c\in C^{DC}$ be arbitrary and suppose
that
$\mathfrak A_T,\nu[\kappa\mapsto c]\models P(\kappa,0)$.
We then obtain
$\mathfrak A_T,\nu[\kappa\mapsto c,\gamma\mapsto 0]
\models P$.
By \eqref{eq:wp-derivability-characterization},
this implies
$\den S(c,0)\models_\nu\mathcal Q$.
On the semantic side, equation~(Z) gives
$\den S(c,0)=\err(\mathsf{oog},c,0)$.
Consequently,
$\err(\mathsf{oog},c,0)\models_\nu\mathcal Q$.
We then obtain
$\mathfrak A_T,
\nu[\ell\mapsto\mathsf{oog},\kappa\mapsto c,\gamma\mapsto 0]
\models Q_E$.
This implies
$\mathfrak A_T,\nu[\kappa\mapsto c]
\models Q_E(\mathsf{oog},\kappa,0)$.
We have therefore established
$\mathfrak A_T,\nu[\kappa\mapsto c]
\models P(\kappa,0)\to Q_E(\mathsf{oog},\kappa,0)$.
Since $c$ and $\nu$ were arbitrary, we obtain
$\mathfrak A_T,\nu\models
\forall \kappa:\mathsf{Conf}\,
(P(\kappa,0)\to Q_E(\mathsf{oog},\kappa,0))$
for every $\nu$.
Hence $\models Z(P,\mathcal Q)$.
We use this logical premise below without
repeating its proof.

\paragraph{Primitives.}
Suppose first that $S=\mathsf{skip}$.
Let $c\in C^{DC}$ and $g\in G$ be arbitrary
and suppose that
$\mathfrak A_T,\nu[\kappa\mapsto c,\gamma\mapsto g]
\models P(\kappa,\gamma)\land \gamma>0$.
Then $(c,g)\models_\nu P$ and $g>0$.
By \eqref{eq:wp-derivability-characterization},
we have
$\den{\mathsf{skip}}(c,g)\models_\nu\mathcal Q$.
Since
$\den{\mathsf{skip}}(c,g)=\ok(c,g-1)$,
we obtain $\ok(c,g-1)\models_\nu\mathcal Q$.
By the definition of outcome satisfaction,
$\mathfrak A_T,\nu[\kappa\mapsto c,\gamma\mapsto g-1]
\models Q_N$.
By the substitution lemma, this implies
$\mathfrak A_T,\nu[\kappa\mapsto c,\gamma\mapsto g]
\models Q_N(\kappa,\gamma-1)$.
Consequently,
$\mathfrak A_T,\nu[\kappa\mapsto c,\gamma\mapsto g]
\models P(\kappa,\gamma)\land \gamma>0\to Q_N(\kappa,\gamma-1)$.
Since $c$, $g$ and $\nu$ were arbitrary,
we obtain
$\models P(\kappa,\gamma)\land \gamma>0\to Q_N(\kappa,\gamma-1)$.
Together with $\models Z(P,\mathcal Q)$,
this yields a derivation of
$\vdash\{P\}\mathsf{skip}\{\mathcal Q\}$
by Skip.

Suppose that $S=\mathsf{throw}$.
Let $c\in C^{DC}$ and $g\in G$ be arbitrary
and suppose that
$\mathfrak A_T,\nu[\kappa\mapsto c,\gamma\mapsto g]
\models P(\kappa,\gamma)\land \gamma>0$.
Then $(c,g)\models_\nu P$ and $g>0$.
By \eqref{eq:wp-derivability-characterization},
$\den{\mathsf{throw}}(c,g)\models_\nu\mathcal Q$.
Since
$\den{\mathsf{throw}}(c,g)=\err(\mathsf{pge},c,g)$,
we obtain
$\err(\mathsf{pge},c,g)\models_\nu\mathcal Q$.
Consequently,
$\mathfrak A_T,
\nu[\ell\mapsto\mathsf{pge},\kappa\mapsto c,\gamma\mapsto g]
\models Q_E$.
Therefore,
$\mathfrak A_T,\nu[\kappa\mapsto c,\gamma\mapsto g]
\models Q_E(\mathsf{pge},\kappa,\gamma)$.
Since $c$, $g$ and $\nu$ were arbitrary,
we obtain
$\models P(\kappa,\gamma)\land \gamma>0
\to Q_E(\mathsf{pge},\kappa,\gamma)$.
Together with $\models Z(P,\mathcal Q)$,
this yields a derivation of
$\vdash\{P\}\mathsf{throw}\{\mathcal Q\}$
by Throw.

Suppose that $S=a$, where $a$ is an assignment.
Let $w$ be a fresh logical variable of sort
$\mathsf{Conf}$.
To establish the normal-update premise of
Assign, let $c,d\in C^{DC}$ and $g\in G$
be arbitrary and put
$\mu=\nu[\kappa\mapsto c,\gamma\mapsto g,w\mapsto d]$.
Suppose that
$\mathfrak A_T,\mu\models
P(\kappa,\gamma)\land \gamma>0\land\mathsf{Upd}_a(\kappa,w)$.
Since $w$ is fresh for $P$, we obtain
$\mathfrak A_T,\nu[\kappa\mapsto c,\gamma\mapsto g]
\models P$.
Moreover, $g>0$ and, by the interpretation
of $\mathsf{Upd}_a$, $\mathsf{upd}_a(c)=d$.
The assignment semantics therefore gives
$\den a(c,g)=\ok(d,g-1)$.
By \eqref{eq:wp-derivability-characterization},
$\ok(d,g-1)\models_\nu\mathcal Q$.
Hence
$\mathfrak A_T,\nu[\kappa\mapsto d,\gamma\mapsto g-1]
\models Q_N$.
By the substitution lemma and the freshness
of $w$, this is equivalent to
$\mathfrak A_T,\mu\models Q_N(w,\gamma-1)$.
Consequently,
$\mathfrak A_T,\mu\models
P(\kappa,\gamma)\land \gamma>0\land\mathsf{Upd}_a(\kappa,w)
\to Q_N(w,\gamma-1)$.
Since all valuations were arbitrary, we obtain
$\models P(\kappa,\gamma)\land \gamma>0\land\mathsf{Upd}_a(\kappa,w)
\to Q_N(w,\gamma-1)$.

To establish the failed-update premise,
suppose that
$\mathfrak A_T,\nu[\kappa\mapsto c,\gamma\mapsto g]
\models P(\kappa,\gamma)\land \gamma>0\land\mathsf{Fail}_a(\kappa)$.
By the definition of $\mathsf{Fail}_a$,
we have
$\mathfrak A_T,\nu[\kappa\mapsto c]
\models\neg\exists w:\mathsf{Conf}\,
\mathsf{Upd}_a(\kappa,w)$.
Thus, for every $d\in C^{DC}$,
$\mathfrak A_T,\nu[\kappa\mapsto c,w\mapsto d]
\not\models\mathsf{Upd}_a(\kappa,w)$.
By the interpretation of $\mathsf{Upd}_a$,
there is no $d$ such that
$\mathsf{upd}_a(c)=d$.
Consequently, $\mathsf{upd}_a(c)\uparrow$.
Since $g>0$, the assignment semantics gives
$\den a(c,g)=\err(\mathsf{rte},c,g)$.
By \eqref{eq:wp-derivability-characterization},
$\err(\mathsf{rte},c,g)\models_\nu\mathcal Q$.
Hence
$\mathfrak A_T,
\nu[\ell\mapsto\mathsf{rte},\kappa\mapsto c,\gamma\mapsto g]
\models Q_E$.
By the substitution lemma,
$\mathfrak A_T,\nu[\kappa\mapsto c,\gamma\mapsto g]
\models Q_E(\mathsf{rte},\kappa,\gamma)$.
Since all valuations were arbitrary, we obtain
$\models P(\kappa,\gamma)\land \gamma>0\land\mathsf{Fail}_a(\kappa)
\to Q_E(\mathsf{rte},\kappa,\gamma)$.

Together with $\models Z(P,\mathcal Q)$,
the two implications established above are,
up to renaming of auxiliary logical variables,
exactly the premises of Assign.
Hence $\vdash\{P\}a\{\mathcal Q\}$ has a
finite derivation.

\paragraph{Sequential composition.}
Let $S=S_1;S_2$.
By uniform expressibility, choose formulas
$R=\operatorname{wp}_{S_2}(\mathcal Q)$
and $P_1=\operatorname{wp}_{S_1}(R,Q_E)$.
By the defining equivalences for $R$ and $P_1$,
for every valuation $\nu$, configuration
$d\in C^{DC}$ and gas budget $h\in G$, we have
$\mathfrak A_T,\nu[\kappa\mapsto d,\gamma\mapsto h]
\models R$ if and only if
$\den{S_2}(d,h)\models_\nu\mathcal Q$,
and
$\mathfrak A_T,\nu[\kappa\mapsto d,\gamma\mapsto h]
\models P_1$ if and only if
$\den{S_1}(d,h)\models_\nu(R,Q_E)$.

We establish $\models P\leftrightarrow P_1$.
Let $\nu$, $c$ and $g$ be arbitrary.
If $g=0$, equation~(Z) gives
$\den{S_1;S_2}(c,0)=\den{S_1}(c,0)
=\err(\mathsf{oog},c,0)$.
Consequently,
\[
\begin{aligned}
&\mathfrak A_T,\nu[\kappa\mapsto c,\gamma\mapsto 0]
\models P\\
&\quad\iff
\err(\mathsf{oog},c,0)\models_\nu(Q_N,Q_E)\ \iff
\mathfrak A_T,
\nu[\ell\mapsto\mathsf{oog},\kappa\mapsto c,\gamma\mapsto 0]
\models Q_E\\
&\quad\iff
\err(\mathsf{oog},c,0)\models_\nu(R,Q_E)\ \iff
\mathfrak A_T,\nu[\kappa\mapsto c,\gamma\mapsto 0]
\models P_1.
\end{aligned}
\]

Suppose now that $g>0$ and put
$o_1=\den{S_1}(c,g)$.
By Theorem~\ref{cor:no-bottom-finite-gas}, $o_1\ne\bot$.
If $o_1=\err(\lambda,d,h)$, then
$\den{S_1;S_2}(c,g)=\err(\lambda,d,h)$.
By \eqref{eq:wp-derivability-characterization},
$\mathfrak A_T,\nu[\kappa\mapsto c,\gamma\mapsto g]
\models P$ if and only if
$\err(\lambda,d,h)\models_\nu\mathcal Q$.
By the definition of outcome satisfaction,
this is equivalent to
$\mathfrak A_T,
\nu[\ell\mapsto\lambda,\kappa\mapsto d,\gamma\mapsto h]
\models Q_E$.
Since the postcondition pairs $\mathcal Q$
and $(R,Q_E)$ have the same exceptional
component, this is equivalent to
$\err(\lambda,d,h)\models_\nu(R,Q_E)$.
By the defining equivalence for $P_1$,
we obtain
$\mathfrak A_T,\nu[\kappa\mapsto c,\gamma\mapsto g]
\models P$ if and only if
$\mathfrak A_T,\nu[\kappa\mapsto c,\gamma\mapsto g]
\models P_1$.

If $o_1=\ok(d,h)$, then
$\den{S_1;S_2}(c,g)=\den{S_2}(d,h)$.
Consequently,
\[
\begin{aligned}
&\mathfrak A_T,\nu[\kappa\mapsto c,\gamma\mapsto g]
\models P\\
&\quad\iff
\den{S_1;S_2}(c,g)\models_\nu\mathcal Q\ \iff
\den{S_2}(d,h)\models_\nu\mathcal Q\\
&\quad\iff \mathfrak A_T,\nu[\kappa\mapsto d,\gamma\mapsto h]\models R\\
&\quad\iff
\ok(d,h)\models_\nu(R,Q_E)\ \iff
\den{S_1}(c,g)\models_\nu(R,Q_E)\\
&\quad\iff \mathfrak A_T,\nu[\kappa\mapsto c,\gamma\mapsto g]\models P_1.
\end{aligned}
\]
Thus, in every case,
$\mathfrak A_T,\nu[\kappa\mapsto c,\gamma\mapsto g]
\models P\leftrightarrow P_1$.
Since $\nu$, $c$ and $g$ were arbitrary,
we obtain $\models P\leftrightarrow P_1$,
and hence $\models P\to P_1$.

Since $S_1$ and $S_2$ are proper substatements
of $S$, the induction hypotheses
$\mathcal D(S_1)$ and $\mathcal D(S_2)$
give finite derivations of
$\vdash\{P_1\}S_1\{(R,Q_E)\}$ and
$\vdash\{R\}S_2\{\mathcal Q\}$, respectively.
Using $\models P\to P_1$ and the valid
identity implications $\models R\to R$
and $\models Q_E\to Q_E$, Consequence yields
$\vdash\{P\}S_1\{(R,Q_E)\}$.
Applying Seq to this triple and
$\vdash\{R\}S_2\{\mathcal Q\}$ yields
$\vdash\{P\}S_1;S_2\{\mathcal Q\}$.
The resulting derivation is finite.

\paragraph{Conditional.}
Let $S=\mathsf{if}\ e\ \mathsf{then}\ S_t\
\mathsf{else}\ S_f$.
Define $P_t(\kappa,\gamma)=P(\kappa,\gamma+1)\land T_e(\kappa)$
and $P_f(\kappa,\gamma)=P(\kappa,\gamma+1)\land F_e(\kappa)$
as in If.

To establish the invalid-guard premise,
suppose that
$\mathfrak A_T,\nu[\kappa\mapsto c,\gamma\mapsto g]
\models P(\kappa,\gamma)\land \gamma>0\land U_e(\kappa)$.
Then $(c,g)\models_\nu P$, $g>0$ and,
by the interpretation of $U_e$,
$\mathsf{eval}(e,c)\notin\mathbb B$.
The conditional semantics gives
$\den S(c,g)=\err(\mathsf{rte},c,g)$.
By \eqref{eq:wp-derivability-characterization},
$\err(\mathsf{rte},c,g)\models_\nu\mathcal Q$.
Hence
$\mathfrak A_T,
\nu[\ell\mapsto\mathsf{rte},\kappa\mapsto c,\gamma\mapsto g]
\models Q_E$.
By the substitution lemma,
$\mathfrak A_T,\nu[\kappa\mapsto c,\gamma\mapsto g]
\models Q_E(\mathsf{rte},\kappa,\gamma)$.
Since all valuations were arbitrary,
we obtain
$\models P(\kappa,\gamma)\land \gamma>0\land U_e(\kappa)
\to Q_E(\mathsf{rte},\kappa,\gamma)$.

For the then-branch, choose
$R_t=\operatorname{wp}_{S_t}(\mathcal Q)$.
Let $c\in C^{DC}$ and $h\in G$ be arbitrary
and suppose that
$\mathfrak A_T,\nu[\kappa\mapsto c,\gamma\mapsto h]
\models P_t$.
By the definition of $P_t$, this is equivalent
to
$\mathfrak A_T,\nu[\kappa\mapsto c,\gamma\mapsto h]
\models P(\kappa,\gamma+1)\land T_e(\kappa)$.
In particular,
$\mathfrak A_T,\nu[\kappa\mapsto c,\gamma\mapsto h]
\models P(\kappa,\gamma+1)$.
By the substitution lemma,
$\mathfrak A_T,\nu[\kappa\mapsto c,\gamma\mapsto h+1]
\models P$.
Moreover,
$\mathfrak A_T,\nu[\kappa\mapsto c]\models T_e(\kappa)$,
which implies
$\mathsf{eval}(e,c)=\mathsf{tt}$.
Since $h+1>0$, the conditional semantics
gives $\den S(c,h+1)=\den{S_t}(c,h)$.
By \eqref{eq:wp-derivability-characterization},
$\den S(c,h+1)\models_\nu\mathcal Q$,
and hence $\den{S_t}(c,h)\models_\nu\mathcal Q$.
By the defining equivalence for $R_t$,
we obtain
$\mathfrak A_T,\nu[\kappa\mapsto c,\gamma\mapsto h]
\models R_t$.
Consequently,
$\mathfrak A_T,\nu[\kappa\mapsto c,\gamma\mapsto h]
\models P_t\to R_t$.
Since $c$, $h$ and $\nu$ were arbitrary,
$\models P_t\to R_t$.

For the else-branch, choose
$R_f=\operatorname{wp}_{S_f}(\mathcal Q)$.
Suppose that
$\mathfrak A_T,\nu[\kappa\mapsto c,\gamma\mapsto h]
\models P_f$.
By the definition of $P_f$ and the
substitution lemma, we obtain
$\mathfrak A_T,\nu[\kappa\mapsto c,\gamma\mapsto h+1]
\models P$ and
$\mathfrak A_T,\nu[\kappa\mapsto c]\models F_e(\kappa)$.
The latter implies
$\mathsf{eval}(e,c)=\mathsf{ff}$.
Since $h+1>0$, we have
$\den S(c,h+1)=\den{S_f}(c,h)$.
By \eqref{eq:wp-derivability-characterization},
$\den{S_f}(c,h)\models_\nu\mathcal Q$.
The defining equivalence for $R_f$ yields
$\mathfrak A_T,\nu[\kappa\mapsto c,\gamma\mapsto h]
\models R_f$.
Thus $\models P_f\to R_f$.

By the induction hypotheses for $S_t$ and
$S_f$, the triples
$\vdash\{R_t\}S_t\{\mathcal Q\}$ and
$\vdash\{R_f\}S_f\{\mathcal Q\}$ have
finite derivations.
Applying Consequence with
$\models P_t\to R_t$ and
$\models P_f\to R_f$, respectively, yields
$\vdash\{P_t\}S_t\{\mathcal Q\}$ and
$\vdash\{P_f\}S_f\{\mathcal Q\}$.
Together with the zero-gas and invalid-guard
premises established above, these are exactly
the premises of If.
Hence $\vdash\{P\}S\{\mathcal Q\}$ has a
finite derivation.

\paragraph{Declaration.}
Let $S=\mathsf{var}\ z:=e\ \mathsf{in}\ B$.
Use the formulas $P_z$ and $Q_z^N$ defined
in Var, and choose
$R_B=\operatorname{wp}_B(Q_z^N,Q_E)$.

To establish the failed-entry premise,
suppose that
$\mathfrak A_T,\nu[\kappa\mapsto c,\gamma\mapsto g]
\models P(\kappa,\gamma)\land \gamma>0\land\mathsf{Fail}_{z,e}(\kappa)$.
By the definition of $\mathsf{Fail}_{z,e}$,
we have
$\mathfrak A_T,\nu[\kappa\mapsto c]
\models\neg\exists w:\mathsf{Conf}\,
\mathsf{Enter}_{z,e}(\kappa,w)$.
Consequently, for every $d\in C^{DC}$,
$\mathfrak A_T,\nu[\kappa\mapsto c,w\mapsto d]
\not\models\mathsf{Enter}_{z,e}(\kappa,w)$.
By the interpretation of the entry predicate,
there is no $d$ such that
$\mathsf{fresh}_z(c,e,d)$.
Since $g>0$, the failed-entry equation gives
$\den S(c,g)=\err(\mathsf{rte},c,g)$.
By \eqref{eq:wp-derivability-characterization},
$\err(\mathsf{rte},c,g)\models_\nu\mathcal Q$.
Hence
$\mathfrak A_T,
\nu[\ell\mapsto\mathsf{rte},\kappa\mapsto c,\gamma\mapsto g]
\models Q_E$.
By the substitution lemma,
$\mathfrak A_T,\nu[\kappa\mapsto c,\gamma\mapsto g]
\models Q_E(\mathsf{rte},\kappa,\gamma)$.
Since all valuations were arbitrary, we obtain
$\models P(\kappa,\gamma)\land \gamma>0\land\mathsf{Fail}_{z,e}(\kappa)
\to Q_E(\mathsf{rte},\kappa,\gamma)$.

We next establish $\models P_z\to R_B$.
Let $d\in C^{DC}$ and $h\in G$ be arbitrary
and suppose that
$\mathfrak A_T,\nu[\kappa\mapsto d,\gamma\mapsto h]
\models P_z$.
By the definition of $P_z$, we have
$\mathfrak A_T,\nu[\kappa\mapsto d,\gamma\mapsto h]
\models\exists w:\mathsf{Conf}\,
(P(w,\gamma+1)\land\mathsf{Enter}_{z,e}(w,\kappa))$,
where $w$ is fresh.
By the semantics of existential quantification,
there exists $c\in C^{DC}$ such that
$\mathfrak A_T,
\nu[\kappa\mapsto d,\gamma\mapsto h,w\mapsto c]
\models P(w,\gamma+1)\land\mathsf{Enter}_{z,e}(w,\kappa)$.
By the substitution lemma and the freshness
of $w$, we obtain
$\mathfrak A_T,\nu[\kappa\mapsto c,\gamma\mapsto h+1]
\models P$.
Moreover,
$\mathfrak A_T,\nu[w\mapsto c,\kappa\mapsto d]
\models\mathsf{Enter}_{z,e}(w,\kappa)$,
which implies $\mathsf{fresh}_z(c,e,d)$.
By \eqref{eq:wp-derivability-characterization},
we have
$\den S(c,h+1)\models_\nu\mathcal Q$.

Since $h+1>0$ and $\mathsf{fresh}_z(c,e,d)$,
the successful-entry clause gives
$\den S(c,h+1)=\mathsf{exit}_z(\den B(d,h))$.
Put $o_B=\den B(d,h)$.
By Theorem~\ref{cor:no-bottom-finite-gas}, $o_B\ne\bot$.

Suppose first that $o_B=\err(\lambda,d_1,k)$.
By the exceptional-outcome clause of
$\mathsf{exit}_z$, we have
$\den S(c,h+1)=\err(\lambda,d_1,k)$.
Since $\den S(c,h+1)\models_\nu\mathcal Q$,
we obtain
$\mathfrak A_T,
\nu[\ell\mapsto\lambda,\kappa\mapsto d_1,\gamma\mapsto k]
\models Q_E$.
By the definition of outcome satisfaction,
this is equivalent to
$\err(\lambda,d_1,k)\models_\nu(Q_z^N,Q_E)$.
Consequently,
$\den B(d,h)\models_\nu(Q_z^N,Q_E)$.

Suppose instead that $o_B=\ok(d_1,k)$.
Writing $d_1=(\sigma_1,\rho_1)$, let
$d_2=(\sigma_1,\rho_1\restriction
(\operatorname{dom}(\rho_1)\setminus\{z\}))$.
By the normal-outcome clause of
$\mathsf{exit}_z$, we have
$\den S(c,h+1)=\ok(d_2,k)$.
Since $\den S(c,h+1)\models_\nu\mathcal Q$,
we obtain
$\mathfrak A_T,\nu[\kappa\mapsto d_2,\gamma\mapsto k]
\models Q_N$.

By the interpretation of $\mathsf{Remove}_z$,
we have
$\mathfrak A_T,\nu[\kappa\mapsto d_1,w\mapsto d_2]
\models\mathsf{Remove}_z(\kappa,w)$.
Put
$\mu=\nu[\kappa\mapsto d_1,\gamma\mapsto k,w\mapsto d_2]$.
By the substitution lemma and the freshness
of $w$, we have
$\mathfrak A_T,\mu\models Q_N(w,\gamma)$.
Combining these two formulas yields
$\mathfrak A_T,\mu\models
\mathsf{Remove}_z(\kappa,w)\land Q_N(w,\gamma)$.
By existential introduction, we obtain
$\mathfrak A_T,\nu[\kappa\mapsto d_1,\gamma\mapsto k]
\models\exists w:\mathsf{Conf}\,
(\mathsf{Remove}_z(\kappa,w)\land Q_N(w,\gamma))$.
By the definition of $Q_z^N$, this is
equivalent to
$\mathfrak A_T,\nu[\kappa\mapsto d_1,\gamma\mapsto k]
\models Q_z^N$.
Consequently,
$\ok(d_1,k)\models_\nu(Q_z^N,Q_E)$,
and hence
$\den B(d,h)\models_\nu(Q_z^N,Q_E)$.

In either case, by the defining equivalence
for $R_B$, we obtain
$\mathfrak A_T,\nu[\kappa\mapsto d,\gamma\mapsto h]
\models R_B$.
We have therefore established
$\mathfrak A_T,\nu[\kappa\mapsto d,\gamma\mapsto h]
\models P_z\to R_B$.
Since $d$, $h$ and $\nu$ were arbitrary,
we obtain $\models P_z\to R_B$.

By the induction hypothesis for $B$ with
postcondition pair $(Q_z^N,Q_E)$, the triple
$\vdash\{R_B\}B\{(Q_z^N,Q_E)\}$ has a
finite derivation.
Applying Consequence with $\models P_z\to R_B$
yields $\vdash\{P_z\}B\{(Q_z^N,Q_E)\}$.
Together with the zero-gas and failed-entry
premises, this gives a finite derivation of
$\vdash\{P\}S\{\mathcal Q\}$ by Var.

\paragraph{While.}
Let $S=W=\mathsf{while}\ e\ \mathsf{do}\ B$.
Choose $I=P$ as the loop invariant, so that
$I$ uniformly represents
$\operatorname{wp}_W(\mathcal Q)$.
Put $I_B(\kappa,\gamma)=I(\kappa,\gamma+1)\land T_e(\kappa)$
and choose
$R_B=\operatorname{wp}_B(I,Q_E)$.
The common zero-gas argument gives
$\models Z(I,\mathcal Q)$.

To establish the invalid-guard premise,
suppose that
$\mathfrak A_T,\nu[\kappa\mapsto c,\gamma\mapsto g]
\models I(\kappa,\gamma)\land \gamma>0\land U_e(\kappa)$.
Then $(c,g)\models_\nu I$, $g>0$ and
$\mathsf{eval}(e,c)\notin\mathbb B$.
The invalid-guard equation gives
$\den W(c,g)=\err(\mathsf{rte},c,g)$.
Since $I$ represents
$\operatorname{wp}_W(\mathcal Q)$,
we obtain
$\err(\mathsf{rte},c,g)\models_\nu\mathcal Q$.
Consequently,
$\mathfrak A_T,
\nu[\ell\mapsto\mathsf{rte},\kappa\mapsto c,\gamma\mapsto g]
\models Q_E$.
By the substitution lemma,
$\mathfrak A_T,\nu[\kappa\mapsto c,\gamma\mapsto g]
\models Q_E(\mathsf{rte},\kappa,\gamma)$.
Since all valuations were arbitrary, we obtain
$\models I(\kappa,\gamma)\land \gamma>0\land U_e(\kappa)
\to Q_E(\mathsf{rte},\kappa,\gamma)$.

To establish the normal-exit premise,
suppose that
$\mathfrak A_T,\nu[\kappa\mapsto c,\gamma\mapsto g]
\models I(\kappa,\gamma)\land \gamma>0\land F_e(\kappa)$.
Then $(c,g)\models_\nu I$, $g>0$ and
$\mathsf{eval}(e,c)=\mathsf{ff}$.
The false-guard equation gives
$\den W(c,g)=\ok(c,g-1)$.
By the defining equivalence for $I$,
we obtain $\ok(c,g-1)\models_\nu\mathcal Q$.
Consequently,
$\mathfrak A_T,\nu[\kappa\mapsto c,\gamma\mapsto g-1]
\models Q_N$.
By the substitution lemma,
$\mathfrak A_T,\nu[\kappa\mapsto c,\gamma\mapsto g]
\models Q_N(\kappa,\gamma-1)$.
Since all valuations were arbitrary, we obtain
$\models I(\kappa,\gamma)\land \gamma>0\land F_e(\kappa)
\to Q_N(\kappa,\gamma-1)$.

We next establish $\models I_B\to R_B$.
Let $c\in C^{DC}$ and $h\in G$ be arbitrary
and suppose that
$\mathfrak A_T,\nu[\kappa\mapsto c,\gamma\mapsto h]
\models I_B$.
By the definition of $I_B$, this is equivalent
to
$\mathfrak A_T,\nu[\kappa\mapsto c,\gamma\mapsto h]
\models I(\kappa,\gamma+1)\land T_e(\kappa)$.
By the substitution lemma, we obtain
$\mathfrak A_T,\nu[\kappa\mapsto c,\gamma\mapsto h+1]
\models I$.
Moreover,
$\mathfrak A_T,\nu[\kappa\mapsto c]\models T_e(\kappa)$,
which implies
$\mathsf{eval}(e,c)=\mathsf{tt}$.
By the defining equivalence for $I$, we have
\begin{equation}\label{eq:wp-while-satisfaction}
\den W(c,h+1)\models_\nu\mathcal Q.
\end{equation}

Since $h+1>0$ and
$\mathsf{eval}(e,c)=\mathsf{tt}$,
the loop semantics evaluates the body $B$
at $(c,h)$.
Put $o_B=\den B(c,h)$.
By Theorem~\ref{cor:no-bottom-finite-gas}, $o_B\ne\bot$.

Suppose first that $o_B=\err(\lambda,d,k)$.
By the exceptional-body clause of the loop
semantics,
$\den W(c,h+1)=\err(\lambda,d,k)$.
By \eqref{eq:wp-while-satisfaction},
we obtain
$\err(\lambda,d,k)\models_\nu\mathcal Q$.
Consequently,
$\mathfrak A_T,
\nu[\ell\mapsto\lambda,\kappa\mapsto d,\gamma\mapsto k]
\models Q_E$.
Since $(I,Q_E)$ has the same exceptional
component as $\mathcal Q$, we obtain
$\err(\lambda,d,k)\models_\nu(I,Q_E)$.
Hence $\den B(c,h)\models_\nu(I,Q_E)$.

Suppose instead that $o_B=\ok(d,k)$.
By Lemma~\ref{lem:gasbound},
$k\le h<h+1$.
Thus the continuation is evaluated at a
strictly smaller gas budget, and the
normal-body clause of the loop semantics
gives $\den W(c,h+1)=\den W(d,k)$.
By \eqref{eq:wp-while-satisfaction},
we obtain $\den W(d,k)\models_\nu\mathcal Q$.
Since $I$ uniformly represents
$\operatorname{wp}_W(\mathcal Q)$,
we have
$\den W(d,k)\models_\nu\mathcal Q
\iff (d,k)\models_\nu I
\iff \mathfrak A_T,\nu[\kappa\mapsto d,\gamma\mapsto k]
\models I$.
Consequently,
$\mathfrak A_T,\nu[\kappa\mapsto d,\gamma\mapsto k]
\models I$.
By the definition of normal outcome
satisfaction, this is equivalent to
$\ok(d,k)\models_\nu(I,Q_E)$.
Since $\den B(c,h)=\ok(d,k)$,
we obtain $\den B(c,h)\models_\nu(I,Q_E)$.

In either case,
$\den B(c,h)\models_\nu(I,Q_E)$.
By the defining equivalence for $R_B$,
this implies
$\mathfrak A_T,\nu[\kappa\mapsto c,\gamma\mapsto h]
\models R_B$.
We have therefore established
$\mathfrak A_T,\nu[\kappa\mapsto c,\gamma\mapsto h]
\models I_B\to R_B$.
Since $c$, $h$ and $\nu$ were arbitrary,
we obtain $\models I_B\to R_B$.

By the induction hypothesis for the proper
substatement $B$ with postcondition pair
$(I,Q_E)$, the triple
$\vdash\{R_B\}B\{(I,Q_E)\}$ has a finite
derivation.
Applying Consequence with $\models I_B\to R_B$
yields $\vdash\{I_B\}B\{(I,Q_E)\}$.
Together with the three logical premises
established above, this gives a finite
derivation of $\vdash\{I\}W\{\mathcal Q\}$
by While.
Since $I=P$, this is precisely
$\vdash\{P\}W\{\mathcal Q\}$.

The choice of $I$ is justified by uniform
expressibility, rather than by the induction
hypothesis for $W$.
The only application of the induction
hypothesis concerns the proper substatement
$B$. Hence the derivation construction
is not circular.

\paragraph{Calls.}
Let $S=K$ be either an ordinary call or a
delegate call.
We choose $R_m^N=N_m$ and $R_m^E=E_m$ for every $m\in\mathsf{MI}^{DC}$. These summaries are expressible by hypothesis and sound by definition. We establish the logical premises of the resulting Call-Exact instance of Call-Summary.
The zero-gas premise
$\models Z(P,\mathcal Q)$ has already
been established.

To establish $\models A_f$, let
$c\in C^{DC}$, $g\in G$ and an error label
$\lambda$ be arbitrary.
Put
$\mu=\nu[\kappa\mapsto c,\gamma\mapsto g,\ell\mapsto\lambda]$.
Suppose that
$\mathfrak A_T,\mu\models
P(\kappa,\gamma)\land \gamma>0\land\mathsf{CallFail}_K(\kappa,\ell)$.
Since $\ell\notin\operatorname{FV}(P)$,
we obtain
$\mathfrak A_T,\nu[\kappa\mapsto c,\gamma\mapsto g]
\models P$.
Moreover, $g>0$ and
$\mathfrak A_T,\mu\models
\mathsf{CallFail}_K(\kappa,\ell)$.
By the interpretation of the failure
predicate, $\mathsf{check}_K(c)=\lambda$.
The failed-entry clause of the call
semantics gives
$\den K(c,g)=\err(\lambda,c,g)$.
By \eqref{eq:wp-derivability-characterization},
we obtain
$\err(\lambda,c,g)\models_\nu\mathcal Q$.
Consequently,
$\mathfrak A_T,
\nu[\ell\mapsto\lambda,\kappa\mapsto c,\gamma\mapsto g]
\models Q_E$.
Equivalently, $\mathfrak A_T,\mu\models Q_E$.
Thus
$\mathfrak A_T,\mu\models
P(\kappa,\gamma)\land \gamma>0\land\mathsf{CallFail}_K(\kappa,\ell)
\to Q_E$.
Since all valuations were arbitrary,
we obtain $\models A_f$.

Fix an arbitrary method identifier
$m\in\mathsf{MI}^{DC}$.
Let $w$, $s$ and $j$ be fresh logical
variables of sorts $\mathsf{Conf}$,
$\mathsf{State}$ and $\mathsf{Gas}$,
respectively.
To establish $\models A_N^m$, let
$c,u\in C^{DC}$, $g,h\in G$ and a global
state $\sigma'$ be arbitrary.
Put
$\nu_N=\nu[\kappa\mapsto c,\gamma\mapsto g,w\mapsto u,
s\mapsto\sigma',j\mapsto h]$.
Suppose that
$\mathfrak A_T,\nu_N\models
P(\kappa,\gamma)\land \gamma>0
\land\mathsf{CallEnter}_K^m(\kappa,w)
\land N_m(w,\gamma-1,s,j)$.

Since $w$, $s$ and $j$ are fresh for $P$,
we obtain
$\mathfrak A_T,\nu[\kappa\mapsto c,\gamma\mapsto g]
\models P$.
Moreover, $g>0$.
By the interpretation of the successful-entry
predicate,
$\mathfrak A_T,\nu_N\models
\mathsf{CallEnter}_K^m(\kappa,w)$ implies
$\mathsf{check}_K(c)=(m,u)$.
By the interpretation of the exact normal
outcome relation,
$\mathfrak A_T,\nu_N\models N_m(w,\gamma-1,s,j)$
implies
$\eta^*(m)(u,g-1)=\ok_M(\sigma',h)$.

Write $c=(\sigma,\rho)$. By (CALL) and (RESTORE), the call outcome $\den K(c,g)$ equals $\restore_\rho(\ok_M(\sigma',h))$, which in turn equals $\ok((\sigma',\rho),h)$.
Let $d=(\sigma',\rho)$.
By the interpretation of the restoration
term, $d=\mathsf{restoreConf}(c,\sigma')$.
Thus $\den K(c,g)=\ok(d,h)$.

By \eqref{eq:wp-derivability-characterization},
$\den K(c,g)\models_\nu\mathcal Q$.
Hence $\ok(d,h)\models_\nu\mathcal Q$,
which is equivalent to
$\mathfrak A_T,\nu[\kappa\mapsto d,\gamma\mapsto h]
\models Q_N$.
By the substitution lemma, the interpretation
of $\mathsf{restoreConf}$ and the freshness
of $w$, $s$ and $j$, we obtain
$\mathfrak A_T,\nu_N\models
Q_N(\mathsf{restoreConf}(\kappa,s),j)$.
Consequently,
\[
\begin{aligned}
\mathfrak A_T,\nu_N\models\;&
P(\kappa,\gamma)\land \gamma>0 \land\mathsf{CallEnter}_K^m(\kappa,w) \land N_m(w,\gamma-1,s,j)\\ &\to Q_N(\mathsf{restoreConf}(\kappa,s),j).
\end{aligned}
\]
Since all valuations were arbitrary, this
establishes $\models A_N^m$, up to renaming
of the auxiliary logical variables.

To establish $\models A_E^m$, let $q$ be
a fresh logical variable of sort
$\mathsf{Conf}$.
Let $c,u,d\in C^{DC}$, $g,h\in G$ and
an error label $\lambda$ be arbitrary.
Put
$\nu_E=\nu[\kappa\mapsto c,\gamma\mapsto g,w\mapsto u,
\ell\mapsto\lambda,q\mapsto d,j\mapsto h]$.
Suppose that
$\mathfrak A_T,\nu_E\models
P(\kappa,\gamma)\land \gamma>0
\land\mathsf{CallEnter}_K^m(\kappa,w)
\land E_m(w,\gamma-1,\ell,q,j)$.

Since $w$, $q$ and $j$ are fresh for $P$
and $\ell\notin\operatorname{FV}(P)$,
we obtain
$\mathfrak A_T,\nu[\kappa\mapsto c,\gamma\mapsto g]
\models P$.
Moreover, $g>0$.
By the interpretation of the successful-entry
predicate, we have
$\mathsf{check}_K(c)=(m,u)$.
By the interpretation of the exact exceptional
outcome relation, we obtain
$\eta^*(m)(u,g-1)=\err(\lambda,d,h)$.
Writing $c=(\sigma,\rho)$, equations~(CALL)
and~(RESTORE) give
$\den K(c,g)=\restore_\rho(\err(\lambda,d,h))
=\err(\lambda,d,h)$.

By \eqref{eq:wp-derivability-characterization},
$\den K(c,g)\models_\nu\mathcal Q$.
Consequently,
$\err(\lambda,d,h)\models_\nu\mathcal Q$,
which is equivalent to
$\mathfrak A_T,
\nu[\ell\mapsto\lambda,\kappa\mapsto d,\gamma\mapsto h]
\models Q_E$.
By the substitution lemma and the freshness
of $w$, $q$ and $j$, we obtain
$\mathfrak A_T,\nu_E\models Q_E(\ell,q,j)$.
Consequently,
\[
\begin{aligned}
\mathfrak A_T,\nu_E\models\;&
P(\kappa,\gamma)\land \gamma>0 \land\mathsf{CallEnter}_K^m(\kappa,w) \land E_m(w,\gamma-1,\ell,q,j) \to Q_E(\ell,q,j).
\end{aligned}
\]
Since all valuations were arbitrary, this
establishes $\models A_E^m$.

Since $m$ was an arbitrary element of
$\mathsf{MI}^{DC}$, we have established
$\models A_N^m$ and $\models A_E^m$
for every $m\in\mathsf{MI}^{DC}$.
Together with $\models Z(P,\mathcal Q)$
and $\models A_f$, these are exactly the
premises of Call-Exact.
Applying this instance of Call-Summary yields
$\vdash\{P\}K\{\mathcal Q\}$.
Since $\mathsf{MI}^{DC}$ is finite, this
inference has finitely many premises.

No induction hypothesis concerning a method
body is required in this case.
The exact outcome relations $N_m$ and $E_m$
refer to the already constructed least-fixed-point
environment $\eta^*$, independently of the
derivation being constructed.

\medskip
\noindent\emph{Uniformity and finiteness.}
Every logical implication established above
holds under arbitrary valuations of its free
variables. Consequently, its universal closure
belongs to the complete first-order theory
of $\mathfrak A_T$.

By uniform expressibility, each weakest
precondition used in the construction is
represented by a single formula valid for
every valuation of its additional logical
parameters.
The auxiliary variables introduced in the
proof are fresh, and the transformations
of assertions use capture-avoiding substitution.
In particular, the existentially quantified
variables in $P_z$ and $Q_z^N$ introduce
no additional free logical parameters.
Thus all applications of the induction
hypotheses respect the free-variable
convention of the lemma.

Every application of an induction hypothesis
concerns a proper substatement of $S$ and
therefore supplies a finite derivation.
The subsequent applications of Consequence,
Seq, If, Var and While combine finitely
many finite derivations.
The primitive rules and Call-Summary have
finitely many logical premises.
Hence the derivation constructed in each
case is finite.

All statement forms have been considered.
Therefore $\mathcal D(S)$ holds for every
statement $S$ by structural induction,
which proves the lemma.
\end{proof}

\begin{thm}[Relative completeness]\label{thm:grhl-complete}
Under the expressibility assumptions of Lemma~\ref{lem:grhl-wp}, every semantically valid triple has a finite derivation relative to the complete first-order theory of $\mathfrak A_T$.
\end{thm}
\begin{proof}
Let $\nu$ be any valuation of the additional logical parameters and
let $(c,g)$ satisfy $P$ under $\nu$. Semantic validity implies
$\den S(c,g)\models_\nu\mathcal Q$. By the defining equivalence for
the weakest precondition, $(c,g)\models_\nu\operatorname{wp}_S(\mathcal Q)$.
Since the valuation and input were arbitrary, the universal closure
of $P\to\operatorname{wp}_S(\mathcal Q)$ belongs to the complete
first-order theory of $\mathfrak A_T$. Lemma~\ref{lem:grhl-wp} supplies
a finite derivation of the weakest-precondition triple. An application
of Consequence with this implication and the two identity implications
for $Q_N$ and $Q_E$ gives
\[
\frac{\models P\to\operatorname{wp}_S(\mathcal Q)\qquad
\vdash\{\operatorname{wp}_S(\mathcal Q)\}S\{\mathcal Q\}}
{\vdash\{P\}S\{\mathcal Q\}}.
\]
Here the identity postcondition premises are suppressed. The added
inference has finitely many premises, so the resulting derivation is
finite.  
\end{proof}

\paragraph{Expressibility by arithmetization.} Under the effectiveness assumptions of Section~2.1, use the coding extension of Section~5.1. The compound-domain codes have decidable images: finite maps can be checked for well-sorted, distinct keys and, for states, the fixed address and field domains of $DC$. The primitive operations and finite-map operations are computable on codes. Thus all rule predicates are computable for each fixed syntactic index. The operational evaluator is computable by the well-founded recursion on gas and statement size in Theorem~\ref{thm:operational-totality}. By operational adequacy and the fixed-point equation $\mathcal F(\eta^*)=\eta^*$, the exact statement and method outcome relations are computable on codes (the latter by projection of body outcomes). For any such relation $R\subseteq D_{\mathsf{s}_1}\times\cdots\times D_{\mathsf{s}_r}$, its coded relation (false on invalid codes) is definable by an arithmetic formula $\theta_R$ in standard $\mathbb N$ \cite{Rogers1987}. Consequently $\theta_R(\mathsf{code}_{\mathsf{s}_1}(v_1),\ldots,\mathsf{code}_{\mathsf{s}_r}(v_r))$ defines $R$ in $\mathfrak A_T$. In particular, the notation $N_m,E_m$ in formulas denotes such defining formulas, not additional primitive predicates.

Let $N_S$ and $E_S$ likewise abbreviate formulas defining the exact normal and exceptional statement outcome relations. A formula representing $\operatorname{wp}_S(\mathcal Q)$ is $\exists d,h\,(N_S(\kappa,\gamma,d,h)\land Q_N(d,h))\lor\exists\lambda,d,h\,(E_S(\kappa,\gamma,\lambda,d,h)\land Q_E(\lambda,d,h))$, with fresh, appropriately sorted bound variables. By outcome satisfaction this representation is uniform in the additional logical parameters of $\mathcal Q$, introducing no new free variables and requiring no decidability assumption on $Q_N,Q_E$. Thus all expressibility hypotheses of Lemma~\ref{lem:grhl-wp} hold in the coding extension under the stated effectiveness assumptions.

\subsection{A verification example: recursive payments}\label{subsec:payment-example}

We illustrate the use of non-exact method summaries by verifying a recursive payment followed by a field update. Consider the following deployment, with distinct addresses $A$ and $B$:
\[
\begin{array}{ll}
\mathsf{contract}\ A\ \{ & \mathsf{contract}\ B\ \{\\
\quad \mathsf{field}\ \mathsf{balance}:=10; & \quad \mathsf{field}\ \mathsf{balance}:=0;\\
\quad \mathsf{field}\ \mathsf{done}:=\mathsf{ff}; & \quad \mathsf{send}()\{\mathsf{skip}\}\\
\quad \mathsf{send}()\{\mathsf{skip}\} & \}\\
\quad \mathsf{pay}(n)\ \{ &\\
\qquad \mathsf{if}\ n>0\ \mathsf{then} &\\
\qquad\quad (B.\mathsf{send}()\$1;\ \mathsf{this}.\mathsf{pay}(n-1)\$0) &\\
\qquad \mathsf{else}\ \mathsf{skip}\ \} &\\
\} &
\end{array}
\]

Intuitively, contract $A$ acts as a payer and contract $B$ as a recipient. The method $\mathsf{pay}(n)$ of $A$ transfers $n$ units of currency to $B$ by recursively performing unit transfers. Contract $B$ simply receives the funds without performing any additional computation beyond $\mathsf{skip}$.  
The Boolean field $\mathsf{done}$ of $A$ serves as a completion flag. It is initially false and is intended to be set to true after the successful execution of the payment method.

Here the primitive operations have their usual interpretations on integers. Let $m=(A,\mathsf{pay})$, $K=\mathsf{this}.\mathsf{pay}(n)\$0$ and $J=\mathsf{this}.\mathsf{done}:=\mathsf{tt}$. We verify $K;J$ in an admissible configuration of this deployment, not necessarily the initial one. The following predicates are abbreviations for assertions under the coding and expressibility assumptions of Section~5.4; they describe elementary state and environment operations, rather than exact method outcome relations.

For $a:\mathsf{Gas}$, let $H(c,a)$ hold if $c=(\sigma,\rho)$ satisfies $\rho(n)=a$ (as an integer value), $\rho(\mathsf{this})=A$, $\rho(\mathsf{sender})\in\mathsf{ANames}$, $\rho(\mathsf{value})\in\mathbb Z$, and $\sigma(A)(\mathsf{balance})\ge a$. All these lookups must be defined. Let $D(s,t,a)$ state that $t$ is obtained from state $s$ by decreasing the balance of $A$ by $a$ and increasing that of $B$ by $a$, leaving all other fields unchanged. Let $M(s,t)$ state that $t=s[A.\mathsf{done}\mapsto\mathsf{tt}]$. These predicates are first-order definable by the coding construction under the stated effectiveness assumptions. Write $b(a)=4a+2$ for a sufficient body budget for normal completion under $H(c,a)$.

\paragraph{Establishing a sound summary.}
We first show, independently of the Hoare rules, that if $H(u,a)$ and $j\ge b(a)$, then there exists a state $t$ such that
\[
\eta^*(m)(u,j)=\ok_M(t,j-b(a)),\qquad D(\mathsf{global}(u),t,a).
\]
The proof is by induction on $a$. For $a=0$, since $\rho(n)=a=0$, the guard is false and the method executes $\mathsf{skip}$; these two operations consume two units of gas and preserve the state. For $a>0$, the true guard consumes one unit. The call to $B.\mathsf{send}()$ transfers one unit of currency and consumes two units of gas (one for call entry and one for its body). The caller's local environment is restored. The recursive self-call with amount zero passes the entry checks, since the remaining balance of $A$ is at least $a-1\ge0$. Its entry consumes one more unit of gas, and its entry configuration $u'$ satisfies $H(u',a-1)$. Its body budget is $j-4\ge b(a-1)$. By the induction hypothesis, the recursive invocation transfers another $a-1$ units and leaves $(j-4)-b(a-1)=j-b(a)$ gas. Combining the two transfers gives $D(\mathsf{global}(u),t,a)$. The normal return projections preserve the resulting state and gas, proving the claim.

Consequently the following, generally non-exact, summary pair for $m$ is sound:
\begin{align*}
 R_m^N(u,j,t,h)&:=\forall a\,\bigl(H(u,a)\land j\ge b(a)\to
     D(\mathsf{global}(u),t,a)\land h=j-b(a)\bigr),\\
 R_m^E(u,j,\lambda,d,h)&:=\neg\exists a\,\bigl(H(u,a)\land j\ge b(a)\bigr).
\end{align*}
The quantified variables $a$ have sort $\mathsf{Gas}$. In particular, these summaries impose no outcome restrictions outside the specified input region; in the specified region, the exceptional summary is false. For the other methods choose both summary formulas to be $\top$; the call $K$ cannot enter them.

\paragraph{Derivation of a Hoare triple.}
Let $c_0:\mathsf{Conf}$ and $a,g_0:\mathsf{Gas}$ be logical parameters, and put $L(a)=b(a)+1=4a+3$. The precondition, intermediate assertion and postconditions are as follows (all variables $s$ below are freshly bound and of sort $\mathsf{State}$):
\begin{align*}
 P(\kappa,\gamma)&:=\kappa=c_0\land \gamma=g_0\land H(\kappa,a)\land g_0\ge L(a),\\
 R(\kappa,\gamma)&:=D(\mathsf{global}(c_0),\mathsf{global}(\kappa),a)\land
     \mathsf{local}(\kappa)=\mathsf{local}(c_0)\land \gamma=g_0-L(a)\\
 &\quad\land H(c_0,a)\land g_0\ge L(a),\\
 Q_N(\kappa,\gamma)&:=g_0>L(a)\land \gamma=g_0-L(a)-1\land
     \mathsf{local}(\kappa)=\mathsf{local}(c_0)\\
 &\quad\land\exists s\,\bigl(D(\mathsf{global}(c_0),s,a)\land M(s,\mathsf{global}(\kappa))\bigr),\\
 Q_E(\ell,\kappa,\gamma)&:=\ell=\mathsf{oog}\land \gamma=0\land g_0=L(a)\land R(\kappa,0).
\end{align*}
In the following derivation, each logical side condition is understood with universal closure as in Section~5.2.

For $\{P\}K\{(R,Q_E)\}$, the zero-gas obligation holds vacuously since $g_0\ge L(a)\ge3$. The failed-entry obligation also holds vacuously: $H(c,a)$ ensures that the self-call is valid, including the zero-amount transfer check. If $P(c,g)$ and $\mathsf{CallEnter}_K^m(c,u)$ hold, then $g=g_0$, $\mathsf{global}(u)=\mathsf{global}(c)$, $H(u,a)$ and $g-1\ge b(a)$. The normal-summary premise therefore yields $D(\mathsf{global}(c_0),t,a)$ and $h=g_0-L(a)$. Restoring the caller environment gives $R(\mathsf{restoreConf}(c,t),h)$, since the additional conjuncts involving $c_0,a,g_0$ follow from $P$. The exceptional-summary premise is vacuous since $R_m^E(u,g-1,\lambda,d,h)$ is false. All premises for other methods are vacuous. Hence \textsc{Call-Summary} derives $\vdash\{P\}K\{(R,Q_E)\}$.

For $\{R\}J\{(Q_N,Q_E)\}$, the zero-gas obligation follows because $R(c,0)$ entails $g_0=L(a)$. Under $R(c,g)$, the caller context has $\mathsf{this}=A$, and $\mathsf{done}$ is a declared field. Thus the assignment cannot fail at positive gas. A successful update from $c$ to $c'$ preserves the local environment and satisfies $M(\mathsf{global}(c),\mathsf{global}(c'))$. Also, $g-1=g_0-L(a)-1$ and $g_0>L(a)$. These facts establish the normal-update premise. The resulting derivation is
\[
\frac{\overbrace{\vdash\{P\}K\{(R,Q_E)\}}^{\textsc{Call-Summary}}
\qquad\overbrace{\vdash\{R\}J\{(Q_N,Q_E)\}}^{\textsc{Assign}}}
{\vdash\{P\}K;J\{(Q_N,Q_E)\}}\ (\textsc{Seq}).
\]

Thus $g_0\ge4a+4$ guarantees normal completion with precisely $4a+4$ gas consumed. At the boundary $g_0=4a+3$, the payment completes but the field update encounters an out-of-gas exception. The exceptional postcondition records the transferred funds and the restored caller environment, rather than a rolled-back blockchain state. This example shows how a sound but non-exact summary can be reused in a caller proof to establish both a financial property and a gas bound.

\section{Conclusion and future work}

We have developed a unified semantic and deductive framework for gas-aware recursive smart contracts. Our denotational semantics for TinySol interprets mutually recursive methods as the least fixed point of a Scott-continuous functional.  A bounded-call correspondence theorem relates finite denotational approximations to operational derivations and establishes adequacy with respect to an independently defined big-step semantics. 
On this semantic foundation, we have constructed a Hoare logic with separate normal and exceptional postconditions and a call rule admitting sound method summaries. We have established soundness and relative completeness, the latter using exact summaries. Recursive method behaviour is handled semantically rather than by a recursion rule.

Our source-level gas model abstracts from the EVM gas schedule; exceptional configurations are diagnostic snapshots, not committed blockchain states. Future work includes transaction rollback, exception handling, and finer-grained gas accounting. We also intend to develop gas-indexed proof rules for deriving summaries of mutually recursive methods directly from their bodies, and to investigate automated generation of loop invariants, method summaries, and gas bounds. Finally, we plan to explore applications to out-of-gas safety, financial invariants, and reentrancy safety.

\section*{Acknowledgements}

During the preparation of this work, ChatGPT (OpenAI) was used to assist in writing, revising, and organizing the manuscript. Xin Sun reviewed and edited the AI-assisted content and takes responsibility for it.

\appendix
\section*{Appendix A: Domain-theoretic preliminaries}

We recall some standard notions from
domain theory that are used to interpret
recursive methods. For a comprehensive treatment
of domain theory, we refer the reader to
\cite{AJ94}.

A \emph{partially ordered set} (poset) is a pair
$(D,\sqsubseteq)$, where $\sqsubseteq$ is a
reflexive, antisymmetric, and transitive relation
on $D$.
A nonempty subset $\mathcal U\subseteq D$ is
\emph{directed} if, for every $a,b\in \mathcal U$,
there exists $d\in \mathcal U$ such that
$
a\sqsubseteq d
\ \text{and}\ 
b\sqsubseteq d.
$
An element $u\in D$ is the \emph{least upper bound}
(or \emph{supremum}) of $\mathcal U$, written
$\bigsqcup \mathcal U$, if
$
\forall a\in \mathcal U,\  a\sqsubseteq u,
$
and, for every upper bound $v$ of $\mathcal U$,
$
u\sqsubseteq v.
$

A poset $(D,\sqsubseteq)$ is a
\emph{directed-complete partial order}
(dcpo) if every directed subset of $D$
has a supremum.
A dcpo is \emph{pointed} if it has a least
element $\bot_D$, satisfying
$
\bot_D\sqsubseteq d
\ \text{for every }d\in D.
$
Let $D$ and $E$ be dcpos. A function
$f:D\to E$ is \emph{monotone} if
$
d_1\sqsubseteq d_2
\Longrightarrow
f(d_1)\sqsubseteq f(d_2).
$
It is \emph{Scott-continuous} if it is
monotone and preserves suprema of
directed subsets, that is,
$
f\left(\bigsqcup \mathcal U\right)
=
\bigsqcup_{a\in \mathcal U}f(a)
$
for every directed subset $\mathcal U\subseteq D$.
An element $d\in D$ is a \emph{fixed point}
of $f:D\to D$ if $f(d)=d$.
A fixed point $d^*$ is the
\emph{least fixed point} if
$
d^*\sqsubseteq d
$
for every fixed point $d$ of $f$.
By Kleene's fixed-point theorem, every
Scott-continuous function
$f:D\to D$ on a pointed dcpo has a
least fixed point given by
$
\mu f
=
\bigsqcup_{n\geq 0}f^n(\bot_D),
$
where $f^0(\bot_D)=\bot_D$ and
$f^{n+1}(\bot_D)=f(f^n(\bot_D))$.

 \section*{Appendix B: Many-sorted first-order logic}

We briefly recall many-sorted first-order logic,
which provides the logical foundation for our
assertion language. For a standard introduction
to many-sorted logic, we refer the reader to
\cite{Enderton01}.
A many-sorted first-order signature is a triple
$\Sigma=(\mathcal S,\mathcal F,\mathcal P)$,
where $\mathcal S$ is a set of sorts,
$\mathcal F$ is a collection of typed function
symbols, and $\mathcal P$ is a collection of
typed predicate symbols.
Each function symbol $f$ has a specified type
$
f:s_1\times\cdots\times s_n\to s,
$
where $s_1,\ldots,s_n,s\in\mathcal S$.
Similarly, each predicate symbol $P$ has
an argument type
$
P:s_1\times\cdots\times s_n.
$
Variables are assigned sorts, and terms are
formed inductively according to the types
of function symbols. Atomic formulas are
well-sorted predicate applications or
equalities between terms of the same sort.
Formulas are constructed from atomic formulas
using the usual Boolean connectives and
sorted quantifiers
$
\forall x:s,\  \exists x:s.
$
Thus, quantification is restricted to objects
of the specified sort.

A structure $\mathfrak A$ for $\Sigma$ assigns
a nonempty domain $D_s$ to each sort
$s\in\mathcal S$. Every function symbol
$f:s_1\times\cdots\times s_n\to s$
is interpreted as a total function
$
f^{\mathfrak A}:
D_{s_1}\times\cdots\times D_{s_n}\to D_s,
$
and every predicate symbol
$P:s_1\times\cdots\times s_n$
is interpreted as a relation
$
P^{\mathfrak A}\subseteq
D_{s_1}\times\cdots\times D_{s_n}.
$
A valuation $\nu$ assigns to each variable
an element of its designated domain.
The satisfaction relation
$\mathfrak A,\nu\models\varphi$
is defined by the standard first-order
clauses, with quantifiers ranging over
their corresponding domains. In particular,
\[
\mathfrak A,\nu\models\forall x:s\,\varphi
\quad\Longleftrightarrow\quad
\forall d\in D_s,\;
\mathfrak A,\nu[x\mapsto d]\models\varphi.
\]

\bibliographystyle{alphaurl}
\bibliography{reference}
\end{document}